\documentclass[twocolumn]{article}
\usepackage[T1]{fontenc}

\usepackage{geometry}
\usepackage{setspace}

\usepackage[style = chem-acs, doi = true]{biblatex}
\usepackage{graphicx}
\usepackage{float}
\usepackage{xcolor}
\newfloat{scheme}{htbp}{los}
\floatname{scheme}{Scheme}
\floatname{chart}{Chart}
\newfloat{graph}{htbp}{loh}
\usepackage{soul}
\usepackage[normalem]{ulem}

\usepackage{chemformula} 
\usepackage[version = 4]{mhchem} 
\usepackage{orcidlink}
\usepackage{amsmath}
\usepackage{amssymb}

\definecolor{darkgreen}{rgb}{0,0.4,0}

\usepackage{authblk}
\author[1,2]{{Jennifer Tanadi}\orcidlink{0009-0002-3463-4530}}
\author[2]{{Niall Byrnes}\orcidlink{0000-0002-1554-3820}}
\author[1,2,*]{{Matthew R. Foreman}\orcidlink{0000-0001-5864-9636}}
\affil[1]{School of Electrical and Electronic Engineering, Nanyang Technological University, 50 Nanyang Avenue, Singapore, 639798}
\affil[2]{Institute for Digital Molecular Analytics and Science, 59 Nanyang Drive, Singapore, 636921}

\title{Statistical limits for the estimation of enantiomeric excess in digital chiral assays}

\date{*Email: matthew.foreman@ntu.edu.sg}

\begin{document}

\maketitle
\begin{abstract}
Precise determination of small enantiomeric excesses is of importance across chemistry, biology and medicine, but must frequently be performed with a limited quantity of sample. Established methods are, however, slow, hindered by weak signals or reliant on calibration. Digital assays, which count target molecules partitioned into many wells, have overcome similar limitations in the domain of nucleic acid and protein detection, but their use for measurement of enantiomeric excess, and the precision attainable has not been explored. Here, we propose a digital chiral assay, in which the sign of the imbalance between enantiomers in each well is recorded, for instance by a circular dichroism measurement, whenever the imbalance exceeds a detection threshold. We derive the exact Fisher information about the excess obtainable with an arbitrary threshold, and compare it to an ideal experiment in which the handedness of every molecule is known. At single-molecule resolution, we show that essentially all information can be recovered by dilution, without calibration of the chiral signal. Lower resolution readouts, registering only imbalances of several molecules, are moreover found to retain up to approximately 81\% of the information at small excess, independent of detection limits, if the loading is appropriately selected, whereby single-molecule chiral sensitivity is not needed for near-optimal precision. We further identify the sample loading that maximises the Fisher information per well, and derive estimators that approach the Cram\'er--Rao bound. These results establish the statistical limits and design rules for digital measurements of enantiomeric excess.
\end{abstract}

\section{Introduction}
Quantifying a small enantiomeric excess in a chiral mixture is a key problem in pharmaceutical analysis and biomedical research~\cite{Leung2012,Calcaterra2018}, as enantiomers of the same molecule can undergo sharply different biological interactions. In pharmaceuticals, the efficacy and safety of a drug can hinge on the precise composition of enantiomers present in the sample~\cite{Agranat2002,Caner2004,Nguyen2006}, and regulators accordingly expect the stereoisomeric composition of a chiral drug, such as ibuprofen~\cite{Lee1985,Davies1998,Hancu2022}, to be characterised and controlled~\cite{FDA1992}. The synthesis of chiral drugs and agrochemicals commonly employs asymmetric catalysis~\cite{Leung2012}, and the screening of candidate catalysts, such as small molecules or enzymes, requires small excesses to be detected, since a promising candidate may initially produce only a slight imbalance, which can subsequently be amplified, for instance by asymmetric autocatalysis~\cite{Soai1995}. Enantiomer composition can, moreover, serve as a biomarker of disease. The enantiomers of 2-hydroxyglutarate must, for instance, be quantified separately in the diagnosis of certain metabolic disorders and in cancer~\cite{Struys2004,Struys2013}, whilst elevated levels of $D$-serine, normally present only in trace amounts, are associated with the progression of chronic kidney disease and Alzheimer's disease~\cite{Kimura2016,Piubelli2021}.

Trace excesses can also be informative in forensic and environmental analysis, as well as in fundamental studies. Street amphetamine, for example, is racemic, whereas the body eliminates the $S$-enantiomer faster than the $R$-enantiomer, such that the excess of $R$-amphetamine in blood grows with time after intake. An $R/S$ ratio above 1.09, corresponding to an excess of only about 4\%, has been proposed to indicate that acute effects of the drug have passed~\cite{Losacker2021}. In sewage, a racemic composition of 3,4-methylenedioxymethamphetamine (MDMA) likewise indicates direct disposal of unused drug, whereas an enrichment of the $R$-enantiomer reflects stereoselective human metabolism and hence consumption~\cite{KasprzykHordern2010,Emke2014,Castrignano2018}. Questions concerning the origin of biological homochirality, moreover, involve small departures from a racemic composition, such as the excesses of several per cent found in meteoritic amino acids~\cite{Cronin1997,Glavin2009}.

Enantiomeric excess is commonly determined by chiral chromatography, in which the enantiomers are first separated using a chiral selector, or by nuclear magnetic resonance spectroscopy~\cite{Scriba2024,Penasa2025}.
Such methods are nonetheless serial and time consuming~\cite{Leung2012}, whereas chiroptical techniques permit considerably faster determination by virtue of the quick data collection and parallel analysis capabilities~\cite{Leung2012,Wolf2013}. Chirality can, for instance, be detected by measuring circular dichroism, i.e., the difference in absorption of left- and right-circularly polarised light passing through a chiral mixture of molecules~\cite{Penasa2025}. Enantiomeric excess quantification is, however, difficult because this absorption difference is often very weak in the optical domain, the dissymmetry factors of small organic molecules typically lying between $10^{-5}$ and $10^{-3}$~\cite{NagataMori2020}, and becomes smaller as the mixture approaches a racemate.  The precision attainable accordingly depends on the strength of the chiral signal. Vibrational circular dichroism, which relies on weak magnetic dipole and electric quadrupole transitions, reaches an accuracy of about 1\% in commercial instruments~\cite{Comby2018} and a prediction error of around 2\% in recent work~\cite{Jackson2026-nu}, whereas photoelectron circular dichroism in the gas phase offers a higher sensitivity and can determine enantiomeric excess to better than 1\%~\cite{Kastner2016,Comby2018}. Nanostructures such as plasmonic nanoparticles~\cite{Maoz2013,Harkonen2024-pt}, nanostructure arrays~\cite{liuLabelFreeUltrasensitiveDetection2021,tanTraceAmountDetectionChiral2024}, metasurfaces~\cite{solomonEnantiospecificOpticalEnhancement2019,mohammadiAccessibleSuperchiralNearFields2019} and hybrid metal-dielectric arrays~\cite{Jia2025-tq} can moreover be harnessed to amplify the otherwise weak chiroptical signals of molecules. Quantifying the excess from a circular dichroism signal nevertheless requires calibration, or equivalently knowledge of the total concentration, optical path length and molecular response~\cite{Penasa2025,Chen2003-im}. Dividing the circular dichroism signal by the absorbance, which gives the dissymmetry factor of the mixture, removes the dependence on concentration and path length~\cite{Horvath1997}, although the dissymmetry factor of the pure enantiomer must then be known to determine the excess.

Digital assays have become established methods for the detection and quantification of biomolecules~\cite{Basu2017-hw,Basu2017-II,Duffy2023}. In a digital assay, a sample is introduced into a sensing area divided into a large number of partitions, termed wells, and binary occupancy data are obtained for each, from which the concentration of the target molecules can be inferred assuming Poisson statistics~\cite{Basu2017-hw,Trouchet2025-yg}. The sample is conventionally diluted such that the mean occupancy of the wells falls within a useful measurement range, with each well typically containing at most a few target molecules~\cite{Trouchet2025-yg}. 
Digital polymerase chain reaction (PCR) and digital enzyme-linked immunosorbent assay (ELISA) use chemical amplification to generate a detectable fluorescence signal from a single target molecule~\cite{Trouchet2025-yg,Rissin2010-ss}. Wells containing target molecules thereby become distinguishable from empty ones, such that counting fluorescent wells enables absolute quantification without relying on a calibration curve of signal intensity~\cite{Basu2017-hw,Trouchet2025-yg}.
We here propose the use of a digital assay to quantify the enantiomeric excess of a solution of unknown enantiomer composition, an approach we will henceforth refer to as a digital chiral assay. A circular dichroism measurement of each well reports whether the chiral imbalance of the well, namely the difference between the numbers of left- and right-handed molecules present, is positive, negative or unresolved, whilst the polarisation-averaged absorbance from the same measurement provides an achiral occupancy readout. The excess is then estimated from the frequencies of these outcomes.

In this paper, we perform a statistical analysis of the proposed digital chiral assay. We derive the Fisher information that the assay contains with regards to enantiomeric excess, from which the variance of any unbiased estimator of the excess can be lower bounded. As a benchmark, we consider the information obtained in an idealised experiment in which the handedness of every molecule is identified. The fraction of the benchmark information retained by the assay, termed the information efficiency, is examined as a function of the excess, the resolution of the chiral readout and the mean number of molecules per well, referred to as the loading. Expressions are also given for the loadings which maximise the information obtained per molecule and per well, as relevant when the quantity of sample or the number of wells, respectively, is limited. Closed-form estimators of the excess are derived in the dilute limit and at both optimal loadings, and their performance assessed against the Fisher informatic bound using Monte Carlo simulations. Finally, the viability of practical implementation is discussed, together with possible extensions of the framework to alternative readouts.

\begin{figure*}[t!]
    \centering
    \includegraphics[width=0.9\linewidth]{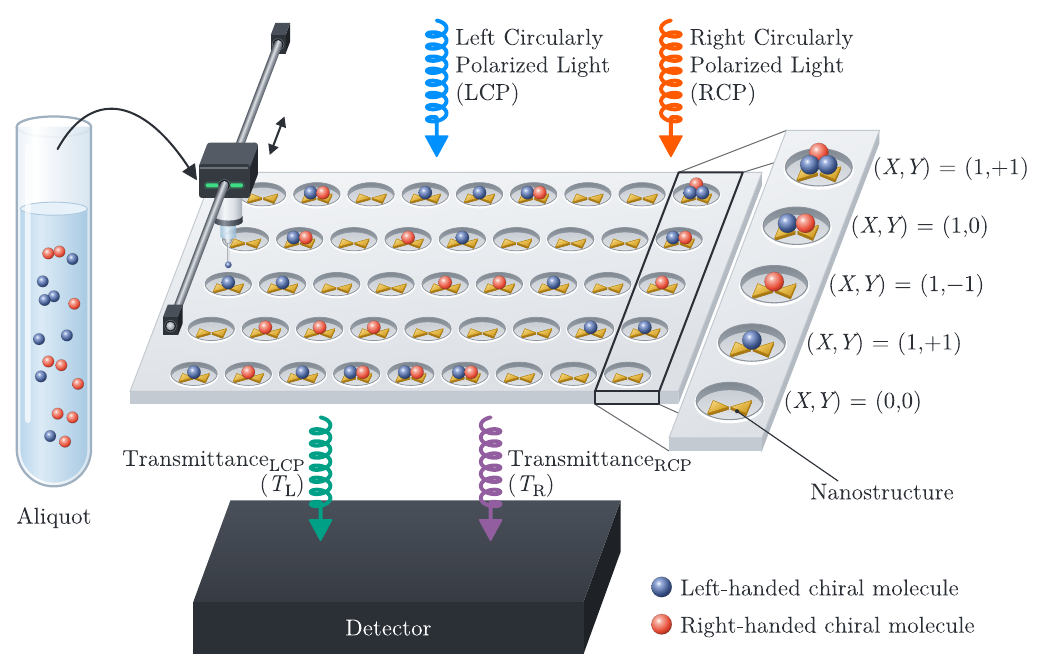}
    \caption{\textbf{Schematic of a digital chiral assay.} An aliquot containing left-handed (blue) and right-handed (red) molecules is pipetted into the wells of a multi-well plate. Each well is sequentially illuminated with left- and right-circularly polarised light (LCP and RCP), and the transmittances $T_{\mathrm{L}}$ and $T_{\mathrm{R}}$ recorded by the detector yield the corresponding absorbances, the sum and difference of which are thresholded to give the achiral occupancy readout $X$ and the chiral readout $Y$ respectively. The enlarged column shows example wells and their outcomes $(X,Y)$ for a readout with single-molecule resolution, namely an empty well, $(0,0)$, a well containing equal numbers of the two enantiomers, $(1,0)$, and wells with an excess of left-handed molecules, $(1,+1)$, or of right-handed molecules, $(1,-1)$. A nanostructure within each well, which may be used to enhance the circular dichroism signal, is also shown.}
    \label{fig:fig1_schematic}
\end{figure*}

\section{Digital chiral assay model and readout}
Our proposed digital chiral assay retains the partitioning step of a conventional digital assay, however, we target quantification of two enantiomers of the same chiral molecule, labelled $L$ and $R$. 
Both enantiomers are present in a stock solution of volume $V_0$ at unknown concentrations.
A small aliquot of volume $V\ll V_0$ is taken from the stock and divided equally amongst $n_w$ wells, each of volume $V_w$. Dilution may be performed before partitioning to lower the mean occupancy. Each well is then illuminated with left- and right-circularly polarised light, and the transmitted light is recorded, as illustrated schematically in Figure~\ref{fig:fig1_schematic}.

Let $N_i^L$ and $N_i^R$ denote the number of left- and right-handed molecules in well $i$, where $1\leq i \leq n_w$. We define the sum and difference of the molecules per well as 
\begin{align}
    S_i = N_i^L + N_i^R \qquad\text{and} \qquad D_i = N_i^L - N_i^R
\end{align}
respectively. The transmitted intensities of left- and right-circularly polarised light yield the absorbances $A_i^{\mathrm{L}}$ and $A_i^{\mathrm{R}}$ of well $i$, the difference of which, known as the circular dichroism (CD), constitutes the chiral signal. The same pair of absorbance measurements also provides an achiral occupancy signal through their sum, without requiring an additional measurement. We assume that the enantiomers share a mean absorption cross-section of $\sigma_0$ and a differential cross-section of $\Delta\sigma$, whereby
\begin{align}
    A_i^{\mathrm{L}}+A_i^{\mathrm{R}} &= 2\kappa\sigma_0S_i \label{eq:achiralchannel}\\
    \mathrm{CD}_i = A_i^{\mathrm{L}}-A_i^{\mathrm{R}} &= \kappa\Delta\sigma D_i, \label{eq:chiralchannel}
\end{align}
where $\kappa$ is a constant of proportionality determined by the experimental setup. 

We consider two readout schemes, specifically either using the chiral channel (i.e. the measured CD values of Eq.~\eqref{eq:chiralchannel}) on its own, or together with the achiral channel (Eq.~\eqref{eq:achiralchannel}). Notably, the two channels have different sensitivity requirements. A single molecule produces an absorbance-sum signal of $2\kappa\sigma_0$, whereas a one-molecule imbalance produces a CD signal of magnitude $\kappa|\Delta\sigma|$. The chiral signal is therefore harder to resolve by a factor of $2/|g|$, where $g=\Delta\sigma/\sigma_0$ is the molecular dissymmetry factor. For small organic molecules, this factor lies between approximately $2\times10^{3}$ and $2\times10^{5}$, such that the occupancy of a well is considerably easier to detect than the chiral imbalance. In what follows, we therefore assume single-molecule occupancy sensitivity for the achiral channel, while allowing a coarser resolution for the chiral channel.  In practice, resolving small molecular-count imbalances is likely to require enhancement of the CD signal, potentially by integrating nanostructures into each well as depicted in Figure~\ref{fig:fig1_schematic}.

Readout of each channel is obtained by thresholding the corresponding signal. The achiral readout is thus a binary variable recording whether a well is occupied, given by
\begin{align}
    X_i= \begin{cases} 0,&S_i=0,\\
    1,&S_i>0. \end{cases}
\end{align}
For the chiral channel, the threshold is assumed to be such that only imbalances of at least $a$ molecules in magnitude are resolved. Accordingly, the chiral readout is a ternary variable given by
\begin{align}
    Y_i^{(a)}= \begin{cases} +1,&D_i\geq a,\\
    0,&|D_i| < a,\\
    -1,&D_i\leq-a, \end{cases}
\end{align}
where the sign convention is chosen such that an excess of left-handed molecules produces a positive readout. This reduces to a single-molecule resolution readout at \(a=1\). For clarity, the superscript $(a)$ is omitted hereafter.  Thresholding can notably provide robustness against well-to-well readout heterogeneity, arising for instance from variations in the illumination, well geometry or detector response. Both thresholds are taken to be sharp, such that every well is classified without error. The effect of readout noise, under which wells may be misclassified, is considered in Supplementary Section~S9 and discussed further below.

The molecules of each enantiomer are assumed to be randomly and independently distributed amongst the wells, such that the $N_i^L$ and $N_i^R$ follow independent Poisson distributions with means $\lambda_{L,R}=c_{L,R}V_w$, where $c_L$ and $c_R$ are the number concentrations of the two enantiomers in the solution as partitioned. The sum $\lambda_S=\lambda_L+\lambda_R$, termed the loading, gives the mean number of molecules per well, whilst their difference $\lambda_D=\lambda_L-\lambda_R$ gives the mean imbalance. The enantiomeric excess of the stock solution is then $e=\lambda_D/\lambda_S$, and the expected total number of molecules in an aliquot is $N=n_w\lambda_S$. Consequently, the sum $S_i$ has a Poisson distribution of mean $\lambda_S$, such that a well is empty with probability $e^{-\lambda_S}$, whilst the imbalance $D_i$ is Skellam distributed~\cite{Skellam1946-ai}, taking the value $k$ with a probability $P(k)$ as given in Supplementary Section~S1.4. The chiral outcomes ($Y_i=\pm1,0$) accordingly occur with probabilities $p_+=\sum_{k\geq a}P(k)$, $p_-=\sum_{k\leq -a}P(k)$ and $p_0=1-p_+-p_-$. A joint readout of both channels therefore has four outcome classes, illustrated in Figure~\ref{fig:fig1_schematic}, namely $(X,Y)=(0,0)$, $(1,0)$, $(1,+1)$ and $(1,-1)$, which occur with probabilities $p_{00}=e^{-\lambda_S}$, $p_{10}=p_0-e^{-\lambda_S}$, $p_+$ and $p_-$ respectively. The $(0,0)$ and $(1,0)$ classes can only be distinguished by the achiral readout, the latter comprising occupied wells whose imbalance lies below the detection threshold.

\section{Precision bound and information efficiency}
The precision to which the enantiomeric excess can be estimated from a digital chiral assay can be quantified through its Fisher information, which measures how sensitive the probability distribution governing the observed data is to changes in unknown parameters~\cite{Fisher1925-mq}. In particular, the inverse of the Fisher information matrix sets the Cram\'er--Rao lower bound (CRLB) on the covariance matrix of any unbiased estimator~\cite{Rao1992-bn}, such that the more information a readout yields about $e$, the more precisely the excess can, in principle, be estimated.

Of all possible assay readouts, the maximum information about $e$ is attained in an ideal experiment in which the handedness of every molecule is determined without error. In such an idealised experiment, the totals $\sum_i N_i^L$ and $\sum_i N_i^R$ in the aliquot are sufficient statistics for $\lambda_L$ and $\lambda_R$ by the Fisher--Neyman theorem~\cite{Fisher1922-fw}, and are independent and Poisson distributed, with means $n_w\lambda_L$ and $n_w\lambda_R$. The Fisher information of $e$ in this ideal experiment, which we term the complete-data information, then follows from the Fisher information matrix of these two totals with respect to $\lambda_L$ and $\lambda_R$, after transforming to the parameters $(\lambda_S,e)$ through $\lambda_{L,R}=\lambda_S(1\pm e)/2$ (see Supplementary Section~S4.1). 
We use the complete-data information as a benchmark for the proposed assay. The variance of any unbiased estimator $\hat e$ of the excess, whether obtained from the ideal experiment or from the assay, is then bounded by the inverse of the complete-data information, giving
\begin{align}\label{eq:varcdi}
\operatorname{Var}(\hat e) =\sigma_e^2\geq\frac{1-e^2}{n_w\lambda_S}.
\end{align}
The bound in Eq.~\eqref{eq:varcdi} coincides with the variance of the estimate of $e$ obtained from $N=n_w\lambda_S$ independent Bernoulli trials, each with probability $(1+e)/2$ that a molecule is left-handed. We note that the equivalence also holds at the level of the probability distributions, since, conditional on the total number of molecules in the aliquot, the number of left-handed molecules is binomially distributed with success probability $(1+e)/2$.

In practice, only a fraction of the complete-data information is recovered by the proposed assay, since the readout of each well captures the sign but not the magnitude of the imbalance. Moreover, imbalances below the detection resolution, $a$, are lost altogether. The information retained about the excess also depends on whether the loading is known. If the loading is known independently, the per-well information about the excess is the corresponding diagonal element of the per-well Fisher information matrix, which for the chiral readout takes the form
\begin{align}\label{eq:Ieemain}
I_{ee} = \frac{\lambda_S^2}{4}\left[\frac{\rho_+^2}{p_+} + \frac{\rho_-^2}{p_-} + \frac{(\rho_+ - \rho_-)^2}{p_0}\right],
\end{align}
where $\rho_+=P(a-1)+P(a)$ and $\rho_-=P(1-a)+P(-a)$ (see Supplementary Section~S3). More usually, the loading is unknown and must be estimated together with the excess, in which case the per-well information about the excess is reduced to the effective information
\begin{align}\label{eq:Ibarmain}
\bar I_{ee} = I_{ee} - \frac{I_{Se}^2}{\widetilde I_{SS}},
\end{align}
given by the Schur complement of the loading element of the per-well Fisher information matrix~\cite{Ouellette1981-zw}, where $\widetilde I_{SS}$ is the information about the loading at fixed excess and $I_{Se}$ is the off-diagonal element (Supplementary Section~S3.5). The effective information cannot exceed $I_{ee}$, and equals it only when $I_{Se}=0$, such as for zero excess. We term the fraction of the complete-data information retained per well the information efficiency, which for an unknown loading reads
\begin{align}\label{eq:cdigen}
    \eta(\lambda_S,e) = \frac{\bar I_{ee}}{\lambda_S/(1-e^2)},
\end{align}
and for a known loading follows on replacing $\bar I_{ee}$ by $I_{ee}$. In both cases, $0\leq\eta\leq1$ by the data processing inequality~\cite{zamir1998proof}.

Combining the achiral readout, $X_i$, with $Y_i$ distinguishes empty wells from balanced occupied wells, but provides no additional information about the excess for a racemic sample. More generally, the amount of extra information approaches zero when empty wells are rare (Supplementary Section~S3.4). At $a=1$ and $e=0.05$, for instance, the CRLB of the joint readout lies at most approximately 3\% below that of the chiral readout for $0.01\leq\lambda_S\leq10$.

\begin{figure*}[t!]
    \centering
    \includegraphics[width=1\linewidth]{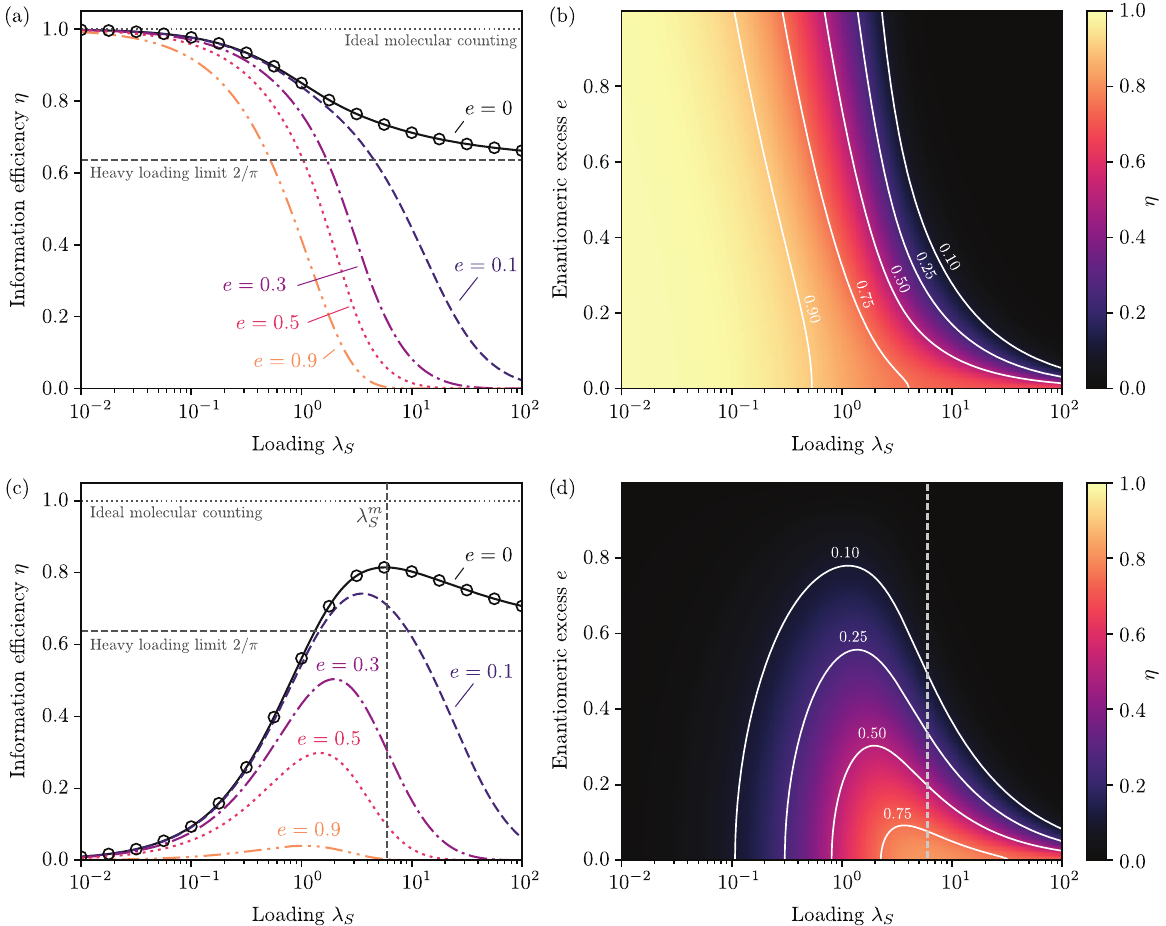}
    \caption{\textbf{Information efficiency of the chiral readout.} Values of $\eta$ from Eq.~\eqref{eq:cdigen} for an unknown loading, at single-molecule resolution, $a=1$ (a,b), and at $a=2$ (c,d). Panels (a) and (c) show $\eta$ against loading for the excesses indicated, together with Eq.~\eqref{eq:etaezero} at discrete loadings (open circles), the complete-data limit $\eta=1$ (dotted line) and the heavy-loading limit $2/\pi$ at zero excess (dashed line). Panels (b) and (d) map $\eta$ against loading and excess. Vertical dashed lines in (c) and (d) mark the loading $\lambda_S^{\mathrm{m}}=2.67(a-\tfrac12)^2$ at which $\eta$ is maximal at zero excess in the normal approximation. }
    \label{fig:fig2_efficiency}
\end{figure*}

Figure~\ref{fig:fig2_efficiency} plots $\eta$, calculated from Eq.~\eqref{eq:cdigen}, for the thresholds $a=1$ (top row) and $a=2$ (bottom row) as the loading and excess are varied. At $e=0$, the effective information $\bar I_{ee}$ coincides with $I_{ee}$, such that Eq.~\eqref{eq:Ieemain} yields the closed-form efficiency (see Supplementary Section~S4.3)
\begin{align}\label{eq:etaezero}
\eta(\lambda_S,0) = \frac{\lambda_S[P(a-1)+P(a)]^2}{1-p_0}.
\end{align}
Circular data markers in Figure~\ref{fig:fig2_efficiency}(a) and (c) show the predictions of Eq.~\eqref{eq:etaezero} at discrete loadings, which are seen to agree well with Eq.~\eqref{eq:cdigen} at zero excess.

In the dilute limit, $\lambda_S\ll1$, most wells are empty and occupied wells rarely contain more than one molecule. The efficiency of Eq.~\eqref{eq:cdigen} then takes the form 
\begin{align}\label{eq:etadilute}
\eta(\lambda_S,e) \sim \frac{a\,2^{2-a}}{(a-1)!}\, \lambda_S^{a-1}\, \frac{(1-e^2)^{a-1}}{(1+e)^a+(1-e)^a}
\end{align}
at fixed threshold and excess (see Supplementary Section~S4.4), such that $\eta\to1$ as $\lambda_S\to0$ for $a=1$. Nearly every occupied well holds a single molecule in this case, whereby the readout resolves the handedness of each molecule, and becomes equivalent to the ideal experiment. Dilution nevertheless requires more wells, since $n_w=N/\lambda_S$ for a given number of molecules. At zero excess, for instance, $\eta\approx 0.995$ at $\lambda_S=0.02$ requires fifty wells per molecule, whereas $\eta\approx 0.976$ at $\lambda_S=0.1$ requires ten (Figure~\ref{fig:fig2_efficiency}(a)).

For thresholds $a\geq2$, the efficiency of Eq.~\eqref{eq:etadilute} falls as $\lambda_S^{a-1}$ in the dilute limit, since the imbalance in a sparsely occupied well infrequently reaches the threshold, such that very few occupied wells yield a signed outcome, i.e. $Y_i = \pm 1$. At $a=2$ and zero excess, for instance, $\eta$ falls from approximately $0.094$ at $\lambda_S=0.1$ to $0.010$ at $\lambda_S=0.01$, whereas for $a=1$ it rises from $0.976$ to $0.998$ over the same range (Figure~\ref{fig:fig2_efficiency}(a,c)). Within the dilute regime, further dilution of the aliquot thus raises the efficiency only when the readout resolves single molecules. The maps in Figure~\ref{fig:fig2_efficiency}(b) and (d) show the same contrast across all excesses, with the efficiency at $a=1$ greatest in the dilute limit and decreasing with both loading and excess, whereas at $a=2$ the efficiency peaks at intermediate loading, reaching a maximum of $\eta\approx 0.815$ at $e=0$ and $\lambda_S\approx 5.74$, notably below the complete-data limit.

At heavy loading, $\lambda_S\gg a^2$, the efficiency at zero excess takes the form
\begin{align}
\eta(\lambda_S,0) = \frac{2}{\pi} \left[ 1+\frac{2a-1}{\sqrt{2\pi\lambda_S}} +O\!\left(\frac{a^2}{\lambda_S}\right) \right],
\end{align}
in which the coefficient $2a-1$ counts the integer imbalances, $|D_i|<a$, that make up the balanced ($Y_i=0$) class, each occurring with a probability of approximately $1/\sqrt{2\pi\lambda_S}$ (Supplementary Section~S4.4). As the loading grows, the balanced class becomes narrow compared with the spread of imbalances, and the ternary readout can be approximated by a binary sign readout, recording only the sign of the imbalance. Consequently, it can be shown that the efficiency tends to $2/\pi$ as $\lambda_S\to\infty$ for any threshold, at a rate set by the threshold, consistent with the asymptotic efficiency of a binary sign test for normally distributed data~\cite{Hodges1956}. The horizontal dashed lines shown in Figure~\ref{fig:fig2_efficiency}(a) and (c) mark this heavy loading limit. Notably, the zero-excess curves asymptotically approach this limit at large loading for both thresholds.

\begin{figure*}[t!]
    \centering
    \includegraphics[width=1\linewidth]{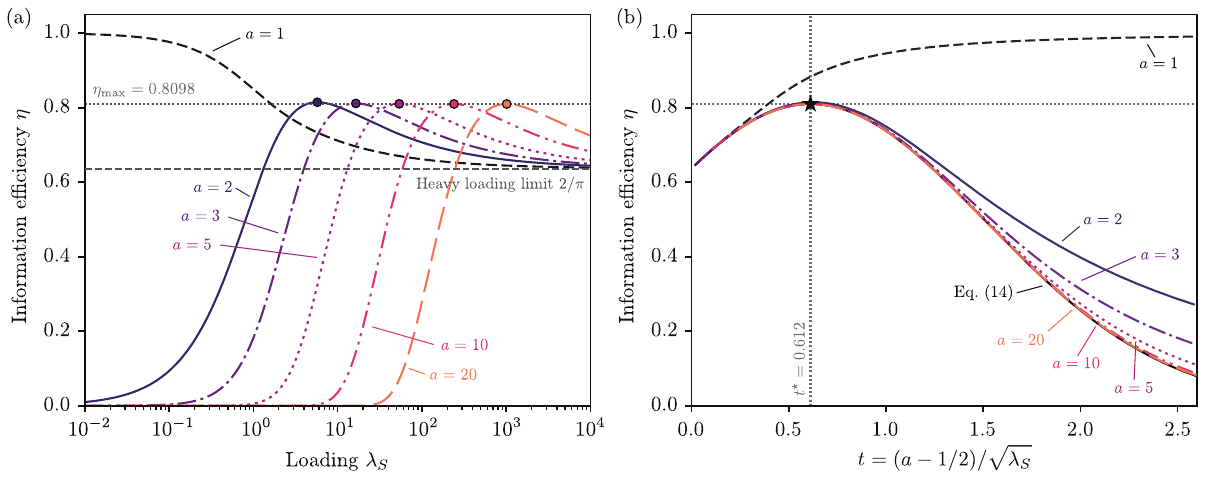}
\caption{\textbf{Efficiency at different thresholds.} Exact efficiency at zero excess, from Eq.~\eqref{eq:etaezero}, for thresholds $a=1$, 2, 3, 5, 10 and 20, plotted against (a) the loading and (b) $t=(a-1/2)/\sqrt{\lambda_S}$. Circular markers in (a) show the maximum for each $a\geq 2$, the horizontal dotted lines mark $\eta_{\max}\approx 0.8098$, and the horizontal dashed line in (a) marks the heavy-loading limit $2/\pi$. The solid black curve in (b) is the normal approximation of Eq.~\eqref{eq:normaleta}, where the star marker indicates the maximum at $t^\star\approx 0.612$ (vertical dotted line).}
    \label{fig:fig3_readout}
\end{figure*}
\section{Maximising information per molecule}
The total information about the enantiomeric excess $e$ obtained from an assay of $n_w$ wells when the loading is unknown is $n_w\bar I_{ee}=N\eta/(1-e^2)$, such that the most favourable operating conditions depend on whether the expected number of molecules, $N$, or the number of wells, $n_w$, is limited. For a sample of limited quantity, $N$ is fixed and the information is greatest when the efficiency, $\eta$, i.e., the fraction of the complete-data information retained per molecule, is maximised. In this section we consider the conditions under which this maximum can be achieved, before discussing the alternative case of a limited number of wells in the following section.

Maximising the information efficiency $\eta$ requires different approaches, depending on the detection threshold. While dilution is the appropriate strategy at single-molecule resolution, at coarse resolutions ($a>1$) the efficiency is greatest at loadings outside the dilute regime.
With sufficiently large loading, $\lambda_S\gg 1$, the molecular imbalance $D_i$ in a well is approximately normally distributed with mean $\lambda_D$ and variance $\lambda_S$~\cite{Tomy2022-uf}. A positive readout requires the integer imbalance to satisfy $D_i\geq a$, which, with a continuity correction, corresponds to the threshold $a_c=a-\tfrac{1}{2}$ on the continuous distribution. At zero excess, $\lambda_D=0$ and the two signed outcomes of the chiral readout have equal probabilities of
\begin{align}
    p_+=p_-=1-\Phi(t), \qquad t=\frac{a_c}{\sqrt{\lambda_S}},
\end{align}
where $\Phi$ is the standard normal cumulative distribution function and $t$ expresses the threshold relative to the standard deviation of the imbalance. With the approximation $\rho_\pm\approx2\phi(t)/\sqrt{\lambda_S}$, in which $\phi$ denotes the standard normal probability density, the efficiency at zero excess follows from Eq.~\eqref{eq:Ieemain} as
\begin{align}\label{eq:normaleta}
    \eta(t)=\frac{2\phi^2(t)}{1-\Phi(t)},
\end{align}
in which the loading and threshold enter only through $t$ (see Supplementary Sections~S6.1 and S6.4). Equation~\eqref{eq:normaleta} reduces to the heavy-loading limit $2/\pi$ as $t\to 0$ and tends to zero as $t\to \infty$. Between these limits the efficiency reaches a single maximum, $\eta_{\max}\approx 0.8098$, at $t^\star\approx 0.6120$, analogous to the optimal grouping of a normal variable into three classes~\cite{Cox1957}.  
For $t\ll1$, the balanced window contains only a small fraction of the wells, such that almost every well reads positive or negative. The readout then reduces to the sign readout described above, which we refer to as the binary readout regime. 

Figure~\ref{fig:fig3_readout}(a) shows the exact efficiency at zero excess, computed from Eq.~\eqref{eq:etaezero}, against loading for thresholds ranging from $a=1$ to $a=20$. For every $a\geq 2$ the efficiency exhibits a maximum, shown by the circle markers, close to $\eta_{\max}$ (dotted horizontal line), before approaching $2/\pi$ at heavy loading (dashed horizontal line). When plotted against $t$, as shown in Figure~\ref{fig:fig3_readout}(b), the same efficiencies converge to the curve described by Eq.~\eqref{eq:normaleta} as the detection threshold $a$ increases, confirming that the efficiency is governed by the threshold relative to the spread of imbalances. The exception is $a=1$, for which the efficiency approaches unity in the dilute limit, where the normal approximation fails.

For any threshold $a\geq 2$, the maximum $\eta_{\max}$ is reached, to within the accuracy of the normal approximation, by choosing the loading such that $t=t^\star$, which we term the matched loading, specifically
\begin{align}\label{eq:etaoptimalloading}
\lambda_S^{\mathrm{m}} = \frac{(a-\tfrac12)^2}{(t^\star)^2} \approx2.67\left(a-\frac12\right)^2.
\end{align}
The matched loading grows with the square of the threshold, such that a coarser readout reaches approximately the same maximum efficiency at a larger loading, and requires correspondingly fewer wells for a given expected number of molecules $N$, viz.
\begin{align}
    n_w=\frac{N}{\lambda_S^{\mathrm{m}}} \approx \frac{N}{2.67(a-\tfrac12)^2}.
\end{align}
Conversely, for a given loading, the efficiency is greatest for the threshold
\begin{align}
    a^{\mathrm{m}} \approx \frac{1}{2}+0.6120\sqrt{\lambda_S},
\end{align}
or in practice the nearest integer (Supplementary Section~S6.4). The readout of a detector with a resolution of $a$ molecules can thus be deliberately coarsened during data processing, which raises the information per molecule whenever $a^{\mathrm{m}}$ exceeds $a$. At a loading of $\lambda_S=100$, for instance, processing the readout with $a=7$ instead of $a=1$ lowers the smallest attainable standard deviation of $\hat e$ by 9.6\% for the same number of wells.

Finally, we note that the values of $\eta_{\max}$ and $t^\star$ given above follow from Eq.~\eqref{eq:normaleta}, which was derived assuming zero excess. A nonzero excess shifts the mean imbalance per well from zero to $\lambda_D=e\lambda_S$. Equation~\eqref{eq:normaleta}, and the corresponding matched loading, nevertheless remains a good approximation when this shift is small compared with the standard deviation, $\sqrt{\lambda_S}$, or equivalently when
\begin{align}
    e\ll\frac{0.6120}{a-\tfrac12}
\end{align}
at the matched loading (Supplementary Section~S6.4). Coarser resolution accordingly restricts the result to smaller excesses. Subject to this condition, a readout that resolves only imbalances of $a$ molecules or more attains approximately 81\% of the complete-data information at the matched loading, without requiring single-molecule CD sensitivity.

\section{Maximising information per well}
For a fixed number of wells, as set for instance by instrumental constraints, the total information obtained from a digital chiral assay is proportional to the information per well, which scales as the product $\lambda_S\eta$. Increasing the loading raises the number of molecules per well but, at heavy loading, lowers the efficiency. Attaining maximal information per well therefore necessitates a balance between the two effects. 
To determine the optimal loading, we first assume that the loading is known independently, such that the per-well information is $I_{ee}$, and that the loading is large enough for the normal approximation of the previous section to apply. The case of unknown loading is considered further below.

\begin{figure*}[t]
    \centering
    \includegraphics[width=1\linewidth]{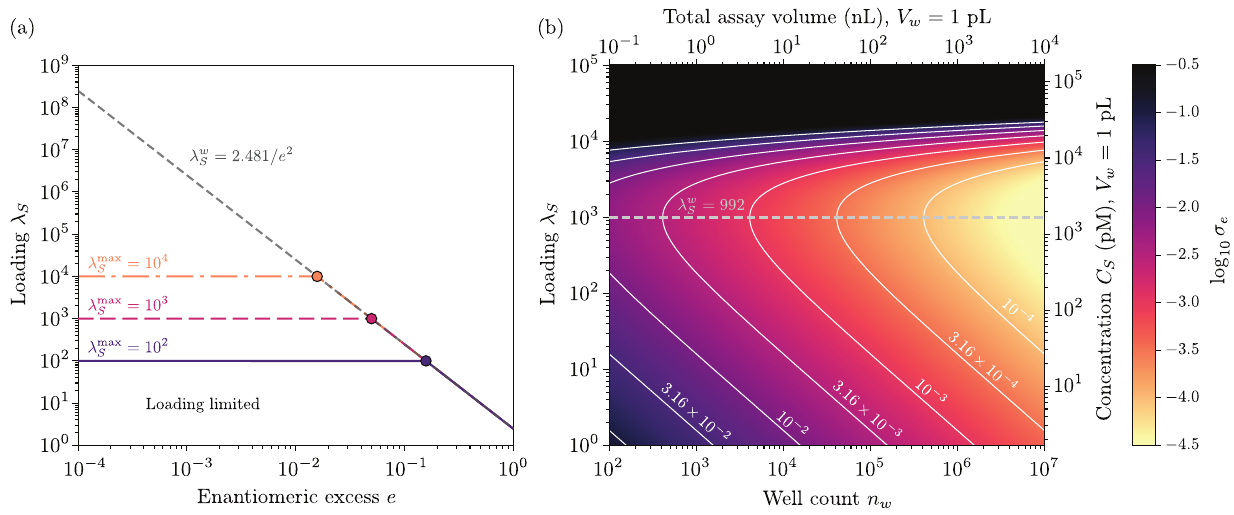}
\caption{\textbf{Optimal loading and assay design chart.} Both panels follow from Eq.~\eqref{eq:Ieemaxwell}, for a known loading in the binary readout regime, $t\ll1$. (a) Optimal loading $\lambda_S^{\mathrm{w}}\approx2.481/e^2$ of Eq.~\eqref{eq:designrulesmaxwell} versus the excess (grey dashed line). Coloured lines show the optimum for loadings no larger than $\lambda_S^{\max}=10^2$, $10^3$ and $10^4$, where circles mark the corresponding values of $e_{\min}=\varepsilon^\star/\sqrt{\lambda_S^{\max}}$. (b) Smallest attainable standard deviation of $\hat e$, $\sigma_e=(n_wI_{ee})^{-1/2}$, against well count and loading at $e=0.05$. White contours of equal $\sigma_e$ are plotted at half-decade intervals. The dashed line at $\lambda_S^{\mathrm{w}}\approx992$ indicates the optimal loading. Secondary axes give the total assay volume (top) and the molar concentration (right) for wells of volume $V_w=1$~pL.}
    \label{fig:fig4_design}
\end{figure*}

In the binary readout regime, $t\ll1$, the per-well information takes the form 
\begin{align}\label{eq:Ieemaxwell}
    I_{ee}=\lambda_S \gamma(\varepsilon), \qquad \gamma(\varepsilon)= \frac{\phi^2(\varepsilon)} {\Phi(\varepsilon)[1-\Phi(\varepsilon)]},
\end{align}
where $\varepsilon=e\sqrt{\lambda_S}$ is the shift of the mean imbalance, $\lambda_D$, in units of the standard deviation, $\sqrt{\lambda_S}$. The fraction of positive wells, approximately $\Phi(\varepsilon)$, then depends on the excess and the loading only through $\varepsilon$, from which the excess follows directly when the loading is known. For $e\neq0$, substituting $\lambda_S=\varepsilon^2/e^2$ gives
\begin{align}\label{eq:Ieemaxwellh}
    I_{ee}=\frac{h(\varepsilon)}{e^2}, \qquad h(\varepsilon)=\varepsilon^2\gamma(\varepsilon),
\end{align}
such that, at fixed excess, maximising $I_{ee}$ with respect to the loading is equivalent to maximising $h$ over $\varepsilon$. The maximum is easily found to be at $\varepsilon^\star\approx 1.575$ (see Supplementary Section~S6.5), independently of the detection threshold $a$, which yields the optimal loading
\begin{align}\label{eq:designrulesmaxwell}
    \lambda_S^{\mathrm{w}}=\frac{(\varepsilon^\star)^2}{e^2}\approx\frac{2.481}{e^2}.
\end{align}

The per-well optimum is determined by the excess, through $\varepsilon^\star$, whereas the matched loading, $\lambda_S^\mathrm{m}$, of the previous section is set by the threshold. The two values therefore generally differ. Evaluating the efficiency at $\lambda_S^{\mathrm{w}}$ gives 
\begin{align}
    \eta^{\mathrm{w}} = \frac{I_{ee}^{\max}}{\lambda_S^{\mathrm{w}}/(1-e^2)} = (1-e^2)\frac{h(\varepsilon^\star)}{(\varepsilon^\star)^2} \approx0.2453(1-e^2),
\end{align}
where $I_{ee}^{\max}=h(\varepsilon^\star)/e^2$ and the superscript $\mathrm{w}$ denotes evaluation at $\lambda_S^{\mathrm{w}}$. At this optimum, approximately 6\% of wells contain more molecules of the less abundant enantiomer. A heavier loading would reduce this fraction, leaving an insufficient number of wells to constrain the excess, while a lighter loading would give fewer molecules in each well. At trace excess, $\eta^{\mathrm{w}}$ is approximately 39\% of the heavy-loading limit $2/\pi$, such that less information is obtained per molecule than at the matched loading, which is offset by the larger number of molecules interrogated in each well.

Figure~\ref{fig:fig4_design}(a) plots the optimal loading of Eq.~\eqref{eq:designrulesmaxwell} against the excess. In practice the loading cannot exceed the largest value measurable by the instrument, $\lambda_S^{\max}$, which is set by the dynamic range of the readout. Consequently, $\lambda_S^{\mathrm{w}}$ is attainable only for excesses above $e_{\min}=\varepsilon^\star/\sqrt{\lambda_S^{\max}}\approx 1.575/\sqrt{\lambda_S^{\max}}$. 
Above $e_{\min}$, the CRLB, $\sigma_e\geq(n_wI_{ee})^{-1/2}$, evaluated at $I_{ee}^{\max}$, implies that the smallest achievable relative standard deviation is $\sigma_e/e \approx 1.282/\sqrt{n_w}$ (Supplementary Section~S6.5). In contrast, below $e_{\min}$ the assay is limited to the loading $\lambda_S^{\max}$, as depicted in Figure~\ref{fig:fig4_design}(a) for three example values of $\lambda_S^{\max}$.
At this loading, $\varepsilon=e\sqrt{\lambda_S^{\max}}$ is smaller than $\varepsilon^\star$, and the per-well information of Eq.~\eqref{eq:Ieemaxwell} approaches $2\lambda_S^{\max}/\pi$ in the limit $e\to0$. The smallest attainable value of $\sigma_e$ correspondingly tends to the constant $\sqrt{\pi/(2n_w\lambda_S^{\max})}$, whereas above $e_{\min}$ it is proportional to the excess.

Figure~\ref{fig:fig4_design}(b) maps the smallest attainable value of $\sigma_e$ against the well count and loading for $e=0.05$. At a fixed well count, $\sigma_e$ decreases with increasing loading up to $\lambda_S^{\mathrm{w}}\simeq 992$ (horizontal dashed line), beyond which the signs of the wells become increasingly alike and less informative about the excess. The minimum is however broad, with $\sigma_e$ remaining within 1\% of its smallest value for $\lambda_S/\lambda_S^{\mathrm{w}}\in[0.82,1.20]$ and within 10\% for $\lambda_S/\lambda_S^{\mathrm{w}}\in[0.51,1.71]$. Equation~\eqref{eq:designrulesmaxwell} gives the optimal loading in terms of the excess, such that setting the loading to $\lambda_S^{\mathrm{w}}$ requires a prior estimate of the excess. By virtue of the breadth of the minimum, a rough estimate, obtained for instance from a preliminary assay, nevertheless suffices to keep $\sigma_e$ close to its smallest value. Contours of equal $\sigma_e$ show how a larger number of wells can compensate for operation away from $\lambda_S^{\mathrm{w}}$. The secondary axes of Figure~\ref{fig:fig4_design}(b) express the well count as a total assay volume, $n_wV_w$, and the loading as a molar concentration,
\begin{align}\label{eq:concdesignrule}
C_S=\frac{c_L+c_R}{N_A}= \frac{\lambda_S}{N_AV_w},
\end{align}
where $N_A$ is Avogadro's constant and the well volume $V_w$ is expressed in litres. A loading of one molecule per well corresponds to approximately 1.66~pM in 1~pL wells, or 1.66~fM in 1~nL wells, such that the optimal loading at $e=0.05$, $\lambda_S^{\mathrm{w}}\approx992$, requires a concentration of 1.6~nM in 1~pL wells.

The design rule of Eq.~\eqref{eq:designrulesmaxwell} holds under the assumptions used to derive Eq.~\eqref{eq:Ieemaxwell}, namely the normal approximation, which requires $\lambda_S\gg1$, and the binary readout regime, $t\ll 1$. At the optimal loading, $t=a_c|e|/\varepsilon^\star$, since $\sqrt{\lambda_S^{\mathrm{w}}}=\varepsilon^\star/|e|$, and the binary readout condition then constrains the threshold together with the excess according to
\begin{align}
    a_c|e|\ll\varepsilon^\star\approx1.575.
\end{align}
A coarser threshold thus narrows the range of excesses over which the per-well optimum applies.

For the case when the assay loading is unknown, and within the normal approximation, the per-well information $\bar I_{ee}$ appearing in Eq.~\eqref{eq:Ibarmain} takes the closed form
\begin{align}\label{eq:chiralchannelIeff}
    \bar I_{ee} = \frac{a_c^2}{\lambda_S^2} \frac{\phi^2(t_+)\phi^2(t_-)}{p_+p_-p_0\,\widetilde I_{SS}} = \frac{t^2}{\lambda_S} \frac{\phi^2(t_+)\phi^2(t_-)}{p_+p_-p_0\,\widetilde I_{SS}},
\end{align}
where $t_\pm=\pm t-\varepsilon$ (Supplementary Section~S6.5). 
The three outcome classes of the chiral readout provide two independent fractions, for instance those of positive and balanced wells, which together determine both the excess and the loading. In the binary readout regime, however, the balanced class contains almost no wells, and the fraction of positive wells fixes only $\varepsilon$, such that an unknown loading leaves the excess determined only up to a scale factor set by the loading. For example, $e=0.05$ at $\lambda_S=1000$ and $e=0.1$ at $\lambda_S=250$ yield the same fraction of positive wells, approximately 94\%. By virtue of the $t^2$ prefactor in Eq.~\eqref{eq:chiralchannelIeff}, $\bar I_{ee}$ accordingly tends to zero as $t\to0$ for non-zero excess, such that a binary readout yields no information about the excess if the loading is unknown. Almost no wells are empty at heavy loading, such that the achiral readout offers little additional information about the loading (Supplementary Section~S3.2). At zero excess, however, the distribution of imbalances is symmetric about zero at any loading, such that varying the loading alters the fractions of positive and negative wells equally, whereas varying the excess alters them in opposite directions. The effects of the two parameters can then be distinguished, such that $I_{Se}=0$ and $\bar I_{ee}=I_{ee}$, and no information is lost. By contrast, the known-loading optimum $\lambda_S^{\mathrm{w}}$ places the shift at $\varepsilon^\star\approx1.575$, far from zero, and lies in the binary readout regime by construction. If the assay is nevertheless operated at $\lambda_S^{\mathrm{w}}$ with the loading unknown, the exact value of $\bar I_{ee}$ for $e=0.05$ is only 0.6\% of the known-loading value for $a=1$, and 4.1\% for $a=5$, and including the achiral readout raises these fractions by under 0.1\% (Supplementary Section~S6.5). The design rule of Eq.~\eqref{eq:designrulesmaxwell} is therefore useful only if the loading is known independently.

\section{Estimators}
The Fisher information, and hence the corresponding CRLBs, discussed in the preceding sections limit the variance of any unbiased estimator of the excess, without specifying an estimator capable of achieving these bounds. In the present model, the measured outcomes for different wells are independent and identically distributed, whereby the maximum likelihood estimator (MLE) based on the exact outcome probabilities attains the CRLB as the number of wells grows~\cite{kay1993fundamentals}. Generally, however, the MLE requires numerical solution of the likelihood equations. Closed-form estimators can instead be derived from approximate outcome probabilities, such as those of the dilute or heavy loading limits considered above, which we now consider in turn. Such estimators require no iterative solution, show explicitly which experimental quantities must be known, and provide starting values for numerical maximisation of the exact likelihood. An approximate likelihood, however, generally yields a biased estimate, whereby we here assess estimator quality through the mean squared error (MSE), given by
\begin{align}
    \operatorname{MSE}(\hat e) = \operatorname{Var}(\hat e) + \left[\operatorname{E}(\hat e)-e\right]^2,
\end{align}
where the second term is the squared bias. 

\begin{figure*}[t!]
    \centering
    \includegraphics[width=1\linewidth]{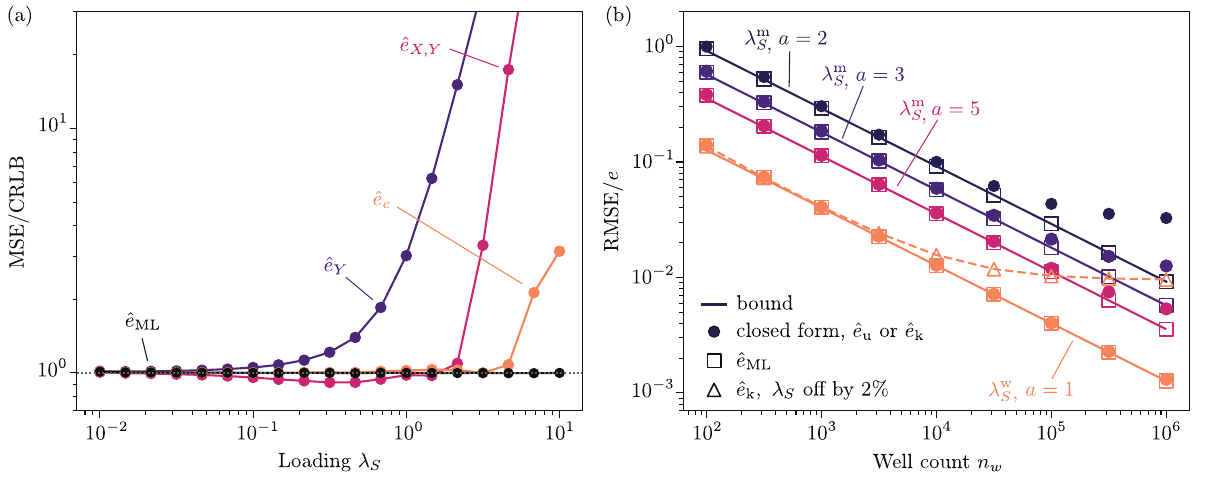}
    \caption{\textbf{Estimator performance.} Each data point is obtained from $10^6$ simulated assays at $e=0.05$. (a) Mean squared error (MSE) divided by the CRLB against loading at $a=1$ and $n_w=10^4$, for the closed-form estimators of Eqs.~\eqref{eq:eyhatdilute}, \eqref{eq:exyhatdilute} and \eqref{eq:ecorrected}, and for the MLE of the exact law for the joint readout, $\hat e_{\mathrm{ML}}$. The MSE of $\hat e_Y$ is divided by the CRLB of the chiral readout, and those of the other estimators by the CRLB of the joint readout, both for an unknown loading. The dotted line marks equality of the MSE and the CRLB. (b) Root mean squared error (RMSE), relative to the excess, against the number of wells, at the matched loading $\lambda_S^{\mathrm m}$ for $a=2$, 3 and 5, for an unknown loading, and at the per-well optimum $\lambda_S^{\mathrm w}\approx992$ for $a=1$, for a known loading. Filled circles show $\hat e_{\mathrm u}$ of Eq.~\eqref{eq:eumain} at $\lambda_S^{\mathrm m}$ and $\hat e_{\mathrm k}$ of Eq.~\eqref{eq:ekmain} at $\lambda_S^{\mathrm w}$, open squares show the corresponding MLE of the exact law, $\hat e_{\mathrm{ML}}$, and open triangles show $\hat e_{\mathrm k}$ evaluated using a loading 2\% above the true value. Solid lines show the square root of the corresponding CRLB, relative to the excess.}
    \label{fig:fig5_estimators}
\end{figure*}

We consider first the dilute limit, $\lambda_S\ll1$, in which a signed outcome arises almost exclusively from a well holding exactly $a$ molecules of one enantiomer and none of the other. Accordingly, $p_\pm\approx\lambda_{L,R}^a/a!$, and the likelihood of the chiral readout can be maximised in closed form with respect to $\lambda_L$ and $\lambda_R$ (see Supplementary Section~S5.3). Substituting the resulting estimates into $e=(\lambda_L-\lambda_R)/(\lambda_L+\lambda_R)$ then gives, by the invariance of maximum likelihood estimation~\cite{Zehna1966-vl}, the MLE of the excess within the dilute approximation,
\begin{align}\label{eq:eyhatdilute}
    \hat e_Y = \frac{N_+^{1/a}-N_-^{1/a}}{N_+^{1/a}+N_-^{1/a}},
\end{align}
where $N_+$ and $N_-$ denote the numbers of wells for which $Y_i=+1$ and $Y_i=-1$ respectively, which we term the signed well counts. The estimate is defined provided $N_++N_->0$, and reduces at $a=1$ to the ratio of the difference and the sum of the signed well counts. Notably, Eq.~\eqref{eq:eyhatdilute} involves only the signed well counts $N_\pm$ and the threshold $a$, such that the estimate does not require knowledge of the concentration, well volume or optical path length. At $a=1$ the estimate depends only on the signed well counts, such that, in contrast with bulk circular dichroism, no calibration is required. For $a\geq2$, the threshold must also be known in units of molecules, which requires the CD signal produced by a single molecule, $\kappa|\Delta\sigma|$, to be known.

If the readouts $X_i$ and $Y_i$ are exploited jointly, the likelihood can again be maximised in closed form at $a=1$ (Supplementary Section~S5.4), giving
\begin{align}\label{eq:exyhatdilute}
    \hat e_{X,Y} = \frac{N_+-N_-}{2N_{10}+N_++N_-},
\end{align}
where $N_{10}$ is the number of balanced occupied wells, and the factor of two arises because an occupied well with $D_i=0$ holds at least one molecule of each enantiomer. For $a\geq2$, the likelihood equations of this joint readout admit no closed-form solution.

The estimators of Eqs.~\eqref{eq:eyhatdilute} and \eqref{eq:exyhatdilute} are obtained by maximising the likelihood of the dilute approximation in place of that of the exact Skellam law, such that the limits of the estimates as $n_w\to\infty$ are not necessarily equal to the true excess. To first order in the loading, these limits are given by (Supplementary Section~S5.5)
\begin{align}
    \hat e_Y &\to e\left[1+\frac{\lambda_S(1-e^2)}{2a(a+1)}\right]+O(\lambda_S^2), \label{eq:eyiftyexp}\\
    \hat e_{X,Y} &\to e\left[1-\frac{\lambda_S(1-e^2)}{4}\right]+O(\lambda_S^2), \label{eq:exyiftyexp}
\end{align}
such that $\hat e_Y$ overestimates and $\hat e_{X,Y}$ underestimates the magnitude of the excess, by a fraction proportional to the loading. Dividing $\hat e_Y$ by the bracket in Eq.~\eqref{eq:eyiftyexp} removes the leading bias, but requires an estimate of the loading. This estimate can be found from the number of empty wells, $N_{00}$, through $\hat\lambda_S=-\ln(N_{00}/n_w)$, as in a conventional digital assay (Supplementary Section~S5.4). The corrected estimator thus takes the form
\begin{align}\label{eq:ecorrected}
    \hat e_c = \frac{\hat e_Y}{1+\hat\lambda_S\left(1-\hat e_Y^{\,2}\right)/[2a(a+1)]},
\end{align}
which uses the joint readout and requires at least one empty well (Supplementary Section~S5.5).

Figure~\ref{fig:fig5_estimators}(a) compares the three closed-form estimators, $\hat e_Y$, $\hat e_{X,Y}$ and $\hat e_c$, with the MLE of the exact Skellam law for the joint readout, denoted $\hat e_{\mathrm{ML}}$, at $a=1$, $e=0.05$ and $n_w=10^4$. The MSE of each estimator is plotted relative to the CRLB of the corresponding readout for an unknown loading such that an unbiased estimator attaining the bound gives a ratio of unity. Each data point was obtained by Monte Carlo simulation of $10^6$ assays, in each of which the numbers of wells in the four outcome classes were drawn from the multinomial distribution of $n_w$ trials defined by the exact outcome probabilities. The MSE of $\hat e_{\mathrm{ML}}$ agrees well with the CRLB at every loading, confirming that the bound is attainable for $10^4$ wells. For $\hat e_Y$, the MSE exceeds the bound by 5\% at $\lambda_S=0.1$ with the disparity increasing with loading. The MSE for the joint readout estimator, $\hat e_{X,Y}$, is seen to fall below the CRLB by up to 9\% for $\lambda_S\lesssim 1$, before rising steeply beyond $\lambda_S\approx2$, above which the bias of $\hat e_{X,Y}$ changes sign and grows (Supplementary Section~S5.5). An MSE below the (unbiased) CRLB is possible because $\hat e_{X,Y}$ is biased, and the Cram\'er--Rao bound for a biased estimator~\cite{kay1993fundamentals} lies below the CRLB when the bias decreases with the excess, as follows from Eq.~\eqref{eq:exyiftyexp} at small excess. The corrected estimator $\hat e_c$ remains close to the CRLB up to $\lambda_S\approx 3$, beyond which the higher-order (uncorrected) contributions to the bias cause the MSE to rise.

Neither of the optimal loadings ($\lambda_S^\mathrm{m}$ for $a\geq 2$ or $\lambda_S^\mathrm{w}$) derived above lie within the dilute regime, such that the dilute estimators are strongly biased at both operating points. Closed-form estimators better suited to both optima follow instead from the normal approximation used to derive Eq.~\eqref{eq:normaleta}, in which the positive and negative outcomes occur with probabilities $p_+=1-\Phi(t_+)$ and $p_-=\Phi(t_-)$ (Supplementary Section~S6.1). The detection boundaries, $t_\pm=\pm t-\varepsilon$, can be estimated by inverting these probabilities at the empirically observed fractions of positive and negative wells, $N_\pm/n_w$, giving
\begin{align}\label{eq:thatmain}
    \hat t_+=\Phi^{-1}\!\left(1-\frac{N_+}{n_w}\right), \qquad \hat t_-=\Phi^{-1}\!\left(\frac{N_-}{n_w}\right),
\end{align}
where $\Phi^{-1}$ denotes the inverse of $\Phi$. When the loading is not known, the excess can then be estimated by (Supplementary Section~S6.6)
\begin{align}\label{eq:eumain}
    \hat e_{\mathrm u}=\frac{\hat t_-^{\,2}-\hat t_+^{\,2}}{4a_c},
\end{align}
which is defined provided at least one well is registered under each of the three outcome classes. If the loading is, however, known independently, the excess can be found using (Supplementary Section~S6.6)
\begin{align}\label{eq:ekmain}
    \hat e_{\mathrm k}=-\frac{\hat t_++\hat t_-}{2\sqrt{\lambda_S}}.
\end{align}

Figure~\ref{fig:fig5_estimators}(b) shows the root mean squared error (RMSE) of $\hat e_{\mathrm u}$, $\hat e_{\mathrm k}$ (circular markers) and $\hat e_{\mathrm{ML}}$ (square markers), relative to the excess, against the number of wells for $e=0.05$, together with the square root of the corresponding CRLB (solid lines). At the matched loadings for $a=2$, 3 and 5, the balanced class is large enough for the loading and the excess to be estimated together from the chiral readout (see the discussion following Eq.~\eqref{eq:chiralchannelIeff}), such that the loading need not be known and $\hat e_{\mathrm u}$ can be used. Up to $10^4$ wells, the RMSE of $\hat e_{\mathrm u}$ is found to lie within 10\% of the square root of the CRLB. A small residual error of the normal approximation nevertheless biases $\hat e_{\mathrm u}$. This bias is smaller for coarser thresholds owing to the larger matched loading, but critically does not decrease with the number of wells. In contrast, the CRLB falls as $1/n_w$, such that at large well counts the bias dominates the error and the RMSE of $\hat e_{\mathrm u}$ plateaus. This bias can be removed by maximising the exact likelihood, which for an unknown loading amounts to solving $p_\pm(\lambda_S,e)=N_\pm/n_w$ numerically. The resulting MLE $\hat e_{\mathrm{ML}}$ attains the CRLB for $n_w\geq 10^3$, and exceeds it slightly at $10^2$ wells (Supplementary Table~S1).

If the number of wells, as opposed to the available quantity of sample, limits the assay, the per-well optimum of Eq.~\eqref{eq:designrulesmaxwell} is the appropriate operating point, but presupposes a known loading, and the excess is then estimated using $\hat e_{\mathrm k}$. This optimum lies in the binary readout regime, where $\hat e_{\mathrm k}$ approaches the MLE of the binary readout (see Supplementary Section~S6.6). The RMSE of $\hat e_{\mathrm k}$ at $a=1$ accordingly lies close to the square root of the CRLB across all well counts in Figure~\ref{fig:fig5_estimators}(b). For coarser thresholds (not shown), the balanced class widens and the error of $\hat e_{\mathrm k}$ rises slightly above the bound (Supplementary Table~S1). The MLE for a known loading, computed numerically, attains the bound at every threshold for $n_w\geq10^3$.

The precision of $\hat e_{\mathrm k}$ is further limited by the accuracy to which the loading is known, since the loading enters the estimate through the factor $\lambda_S^{-1/2}$ in Eq.~\eqref{eq:ekmain}. A relative loading error of $\delta$ specifically biases the estimate by approximately $-\delta/2$ in relative terms, independently of the number of wells (Supplementary Section~S6.6), whereas the smallest attainable relative standard deviation at the per-well optimum falls as $1.282/\sqrt{n_w}$. The bias therefore dominates once $|\delta|$ exceeds approximately $2.6/\sqrt{n_w}$, such that the required accuracy on the loading tightens as the number of wells grows. This behaviour is illustrated in Figure~\ref{fig:fig5_estimators}(b) assuming a loading overestimated by 2\%, for which the RMSE of $\hat e_\mathrm{k}$ is seen to level off beyond approximately $10^4$ wells.

To summarise, each of the regimes considered above admits a closed-form estimator that approaches the CRLB, but the estimators differ in which quantities must be known in advance. In the dilute regime at single-molecule resolution, $\hat e_c$ remains within approximately 3\% of the CRLB up to $\lambda_S\approx3$ for $10^4$ wells, and requires no prior knowledge of the loading or of the molecular response. At the matched loading, $\hat e_{\mathrm u}$ remains close to the bound up to $10^4$ wells and requires the threshold to be known in terms of absolute molecule numbers, whereas the loading need not be known. Beyond $10^4$ wells, numerical maximisation of the exact likelihood, starting from $\hat e_{\mathrm u}$, removes the residual bias. For operation at the per-well optimum, $\hat e_{\mathrm k}$ requires the loading, whereas the threshold need not be known, and at large numbers of wells the precision is limited by the accuracy with which the loading is known.
The CRLBs derived can accordingly be attained in practice, by closed-form estimators up to approximately $10^4$ wells (for $e=0.05$), and beyond by numerical maximisation of the exact likelihood, for which these estimators can be used to provide initial guesses.

\section{Discussion}
Determining the enantiomeric excess by counting wells confers several practical advantages over bulk circular dichroism. At single-molecule resolution, the excess can be estimated from the signed well counts, such that no calibration is required. For a coarser readout, the threshold must be expressed in molecules, which requires knowledge of the CD of a single molecule. This CD is, however, simply the product of the absorbance of a single molecule, measured directly by the achiral readout, and the dissymmetry factor of the pure enantiomer, which absorbance-normalised bulk measurements also require~\cite{Horvath1997}. The achiral readout, moreover, can yield the total concentration of the analyte from the fraction of empty wells, without a calibration curve, alongside the excess. Critically, thresholding can improve the robustness of the readout to well-to-well signal variations.
A further advantage of the digital chiral assay is that the attainable precision is set by counting statistics, and thus improves with the number of wells independently of the strength of the chiral signal. At $a=1$ and $\lambda_S=0.1$, for instance, an excess near zero can be determined with a standard deviation of approximately 1\% from $10^5$ wells, holding approximately $10^4$ molecules, or 17~zmol, in total, and of 0.3\% from $10^6$ wells. Such well counts are comfortably within the range of current commercial digital assays~\cite{Basu2017-hw}. In comparison, bulk measurements combining circular dichroism with absorbance have reached an accuracy of 0.1\% for phenylglycine~\cite{Horvath1997}, albeit at millimolar concentrations. 

Implementation of a digital chiral assay requires the CD produced by an imbalance of $a$ molecules to exceed the detection limit of the instrument, $A_{\mathrm{det}}$, expressed as a differential absorbance. If the molecular CD is enhanced by a factor $E_{\mathrm{CD}}$, for instance by a nanostructure within each well, Eq.~\eqref{eq:chiralchannel} gives this condition as
\begin{align}\label{eq:cdrequirement}
    E_{\mathrm{CD}}\,a\,\kappa\sigma_0|g| > A_{\mathrm{det}},
\end{align}
where $g=\Delta\sigma/\sigma_0$ is the dissymmetry factor. The instrumental quantities $\kappa$ and $A_{\mathrm{det}}$ can be eliminated by comparison with the achiral readout. Specifically, for an instrument that just resolves the absorption of a single molecule, $A_{\mathrm{det}}=2\kappa\sigma_0$ by Eq.~\eqref{eq:achiralchannel}, and Eq.~\eqref{eq:cdrequirement} reduces to $E_{\mathrm{CD}}>2/(a|g|)$. Dissymmetry factors of $10^{-5}$ to $10^{-3}$, typical of small organic molecules~\cite{NagataMori2020}, accordingly require an enhancement of between approximately $200$ and $20000$ for $a=10$. A coarser readout lowers this requirement in inverse proportion to the threshold, without lowering the efficiency at the matched loading, provided the excess satisfies $e\ll0.612/(a-\tfrac12)$. Moreover, the required enhancement scales for instruments of different sensitivity. To place these requirements in context, we note that single-molecule sensitivity in absorption has been demonstrated both in transmission, through relative intensity changes of a few $10^{-6}$ at a signal-to-noise ratio of approximately 10~\cite{Celebrano2011}, and by photothermal contrast~\cite{Gaiduk2010}. Photothermal signal-to-noise ratios have since been raised by more than two orders of magnitude using near-critical xenon, albeit in a medium unsuited to biological samples~\cite{Adhikari2020}. The benchmark above is thus within reach of current techniques for strongly absorbing molecules. For CD measurements, plasmonic amplification has allowed the signal of approximately $4\times10^3$ J-aggregated chiral molecules adsorbed on a single gold nanorod to be detected~\cite{Lin2023}, which corresponds to a threshold $a$ of order $10^3$ in our framework. The matched loading then applies only to excesses well below $10^{-3}$. A photothermal attempt to enhance the CD of a small chiral molecule with a single nanoparticle, by contrast, showed no clear enhancement~\cite{Adhikari2024-yw}.

In our treatment thus far, we have assumed that every well is correctly classified. Practically, however, measurement noise can give rise to classification errors. 
If additive, normally distributed noise is present on the measured absorbances, the variance of the measured imbalance increases from $\lambda_S$ to $\lambda_S + \sigma_n^2$, where $\sigma_n$ is the standard deviation of the resulting noise on the CD, expressed in units of the CD of a single molecule. At heavy loading and zero excess, the efficiency in the presence of noise, $\tilde\eta$, then follows from Eq.~\eqref{eq:normaleta} as (see Supplementary Section~S9.3 for details)
\begin{align}
\tilde\eta = \frac{\lambda_S}{\lambda_S + \sigma_n^2}\,\eta\!\left(\frac{a_c}{\sqrt{\lambda_S + \sigma_n^2}}\right).
\label{eq:etanoisymain}
\end{align}
The $\lambda_S/(\lambda_S + \sigma_n^2)$ prefactor represents the fraction of the variance of the measured imbalance arising from fluctuations in the number of molecules. Notably, without noise, the threshold and the loading enter the efficiency through the ratio $t = a_c/\sqrt{\lambda_S}$ as discussed above, such that $\eta_{\max}$ can be reached by adjusting either parameter. This parametric equivalence is, however, lost in the presence of noise. At a fixed loading, a larger detection threshold of $a_c = t^\star\sqrt{\lambda_S + \sigma_n^2}$ gives a maximum efficiency of $\eta_{\max}\lambda_S/(\lambda_S + \sigma_n^2)$, which tends to $\eta_{\max}$ as the loading grows (although only for correspondingly smaller excess). 
Alternatively, for a fixed threshold the best loading gives a lower maximum efficiency (and hence less information per molecule), where the reduction depends on $\sigma_n/a_c$. The largest attainable information per well is, in contrast, unaffected by noise, but occurs at a loading that is approximately $\sigma_n^2$ larger than the noise-free case.

In the dilute regime, the effects of noise are particularly acute, since empty wells greatly outnumber occupied ones, such that even a small probability of a spurious signed outcome from an empty well, i.e. ($X_i=0,Y_i=\pm 1$) can overwhelm the genuine signed outcomes. The problem is further compounded by any offset of the CD baseline. Fortunately, noise on the achiral readout is $|g|/2$-fold smaller than the chiral readout meaning empty wells can be recognised reliably. The chiral readout $Y_i$ of a well can therefore be conditioned on the achiral channel $X_i$, without any loss of information. In the examples of Supplementary Section~S9.5, disregarding the chiral readout of unoccupied wells reduces the bias of the closed-form estimators roughly tenfold. We therefore recommend gating for assays operated in the dilute regime.

The Poisson model adopted to describe the particle distribution among the wells assumes that molecules are distributed randomly and independently. This assumption would, however, be violated by aggregation of the analyte before partitioning. The concentration at which aggregation begins depends on the analyte and the solution conditions. Amyloid-$\beta$(1--42) (A$\beta$42), for instance, forms early oligomers above approximately 90~nM~\cite{Novo2018} and fibrils above approximately 0.9~$\mu$M~\cite{Inayathullah2011}. Moreover, equimolar mixtures of the $L$- and $D$-enantiomers have been reported to fibrillise faster than isolated enantiomers~\cite{Dutta2017}, such that near-racemic samples warrant particular care. By Eq.~\eqref{eq:concdesignrule}, the concentration corresponding to a given loading scales inversely with the well volume, such that the per-well optimum at $e=10^{-3}$ corresponds to approximately 4~$\mu$M in 1~pL wells, above the critical concentrations for A$\beta$42 aggregation. In contrast, for 1~nL wells, the per-well optimum drops below the critical concentrations to approximately 4~nM. Larger wells may therefore be preferable if analyte aggregation is possible, at the cost of a larger total assay volume, $n_wV_w$.

Although in our analysis we assumed absorption measurements, the statistical framework developed does not rely on this measurement modality. If the two enantiomers were instead labelled with fluorophores of different colour, for instance through enantioselective binding, each well would yield two occupancy readouts, one for each enantiomer. Consequently, the assay would reduce to two conventional digital assays performed in parallel. This principle is, for example, used in duplex digital PCR to estimate the ratio of the concentrations of two targets~\cite{Dube2008}. Under the Poisson model the two readouts are independent, such that $\lambda_L$ and $\lambda_R$ follow separately from the fractions of empty wells observed for each fluorophore, from which an estimate of the excess can be found. A Fisher information analysis gives an efficiency of $(\lambda_S/2)/(e^{\lambda_S/2}-1)$ at zero excess (Supplementary Section~S8), which tends to unity in the dilute limit, as for a chiral readout of single-molecule resolution. At heavy loading, however, the information efficiency drops to zero, since most wells contain both enantiomers, in contrast to the chiral readout limit of $2/\pi$. Per-well information correspondingly peaks at approximately 1.6 molecules of each enantiomer per well, as for a conventional digital assay~\cite{Basu2017-hw}. A two-colour assay thus removes the CD enhancement requirement, at the cost of enantioselective labelling and operation close to the dilute regime. Incomplete labelling, if equally probable for the two enantiomers, effectively reduces the loadings of both enantiomers by the same factor and leaves the estimate of the excess unbiased, since independent labelling of each molecule thins both Poisson populations equally (Supplementary Section~S8). A difference between the labelling efficiencies of the two enantiomers, however, would directly bias the estimate of the excess.

Finally, the ternary chiral readout considered here could also be extended to several thresholds, recording, for instance, imbalances of $\pm a$ and $\pm 2a$ as distinct outcomes, as in multilevel readouts of conventional digital assays \cite{Jacky2021}. Each additional threshold would refine the outcome classes, and so could not reduce the information obtained~\cite{zamir1998proof}, generally leading to a greater precision in the estimate of the excess. For a normally distributed variable, the information retained by an optimal division into groups rises from approximately 81\% for three groups to 92\% for five~\cite{Cox1957}. A chiral readout with two thresholds of each sign could therefore give up to approximately 92\% of the complete-data information at heavy loading and small excess. Analysis of this multilevel readout is, however, left for future studies.

\section{Conclusion}
In this work, we have proposed a digital chiral assay for estimation of the enantiomeric excess of a sample and developed the associated statistical framework. Each well in the assay reports whether the imbalance between the two enantiomers it contains is positive, negative or below a detection threshold. We have quantified the Fisher information of a digital chiral assay relative to an ideal experiment that records the handedness of every molecule. At single-molecule resolution, dilution of the sample recovers essentially all of the complete-data information. A readout that resolves only imbalances of $a$ molecules or more retains approximately 81\% of this information at small excess, independently of the detection threshold, provided the loading is matched to the threshold according to $\lambda_S^{\mathrm{m}}\approx 2.67(a-\tfrac12)^2$, such that single-molecule CD sensitivity is not required. Alternatively, if the number of wells is limited, the maximum information per well is obtained when $\lambda_S^{\mathrm{w}}\approx 2.481/e^2$, provided the loading is known independently. We have further derived closed-form estimators for the enantiomeric excess that approach the CRLB in each of these regimes.

Implementation of the proposed digital chiral assay is limited chiefly by the sensitivity of the chiral readout. Relative to an instrument that can measure the absorption of a single molecule, resolving an imbalance of $a$ molecules requires the molecular CD to be enhanced by a factor exceeding $2/(a|g|)$, which is large for the dissymmetry factors typical of organic molecules. Nevertheless, the required enhancement falls in inverse proportion to the threshold, such that coarser readouts operated at the matched loading relax this requirement without loss of efficiency, albeit over a narrower range of excess. The statistical framework presented can be extended to alternative readout strategies, including multilevel thresholding or two-colour fluorescence-based assays, and provides quantitative design rules for digital measurements of enantiomeric excess.

\section*{Acknowledgements}
J.T. acknowledges financial support from an NTU PhD Research Scholarship. N.B. and M.R.F. acknowledge financial support from the Institute for Digital Molecular Analytics and Science (IDMxS) under the Singapore Ministry of Education Research Centres of Excellence scheme (EDUN-IDMxS C-33-18-279-V12).

\section*{Author contributions}
J.T.: Formal analysis, Investigation, Software, Validation, Visualization, Writing -- original draft, Writing -- review \& editing. 
N.B.: Formal analysis, Investigation, Methodology, Supervision, Validation, Writing -- review \& editing.
M.R.F.: Conceptualization, Formal analysis, Funding acquisition, Investigation,  Methodology, Project administration, Resources, Software,  Supervision, Validation, Visualization, Writing -- original draft, Writing -- review \& editing.


\printbibliography

\end{document}


\maketitle

\noindent This document collects the mathematical derivations underlying the main text. Section~\ref{sec:model} establishes the model and notation, Section~\ref{sec:derivs} derives a set of closed-form identities for the derivatives of the outcome probabilities, and Section~\ref{sec:fisher} assembles the Fisher information matrices. Section~\ref{sec:efficiency} introduces the complete data bound against which assay performance is measured, whilst Sections~\ref{sec:dilute} and \ref{sec:dense} treat the dilute and heavily loaded limits respectively. Section~\ref{sec:dense} additionally contains derivations of the two optimal loadings discussed in the main text and closed-form estimators of the excess in the normal regime. Section~\ref{sec:subsample} addresses subsampling. Section~\ref{sec:twocolour} applies the same framework to a readout based on enantioselective fluorescent labelling. The effect of additive readout noise is considered in Section~\ref{sec:noise}.

\tableofcontents

\section{Model and notation}
\label{sec:model}

\subsection{Partitioning and well occupancy}

Consider a stock solution of volume $V_0$ containing the two enantiomers of a chiral molecule at unknown concentrations.  An aliquot of volume $V \ll V_0$ is withdrawn, diluted if necessary, and distributed across a digital assay of $\nw$ nominally identical wells, each of volume $V_w$. Let $N_i^{L}$ and $N_i^{R}$ denote the numbers of left and right handed molecules in well $i$, where $1 \leq i \leq \nw$, and define the per well sum and difference as
\begin{align}
    S_i = N_i^L + N_i^R, \qquad D_i = N_i^L - N_i^R.
\end{align}

The molecules of each enantiomer are distributed at random and independently among the wells, so that the well counts follow independent Poisson laws \cite{Kalinina1997-wl}, i.e.,
\begin{align}
    P(N_i^{L,R} = k) = \frac{\lambda_{L,R}^k e^{-\lambda_{L,R}}}{k!}.
    \label{eq:poisson}
\end{align}
The rates $\lambda_{L,R}$ are the mean well occupancies, and are related to the number concentrations of the two enantiomers in the partitioned solution by $c_{L,R} = \lambda_{L,R}/V_w$, which coincide with those of the stock if the aliquot is not diluted. 

We define the sum and difference rates together with the enantiomeric excess,
\begin{align}
    \lS = \lL + \lR, \qquad \lD = \lL - \lR, \qquad e = \frac{\lD}{\lS},
    \label{eq:SDe}
\end{align}
so that $\lL = \lS(1+e)/2$ and $\lR = \lS(1-e)/2$, with $e \in [-1,1]$. The mean number of molecules distributed across the assay is $N = \nw \lS$. In what follows we shall often refer to $\lS$ as the ``loading", which denotes the expected number of molecules in a single well, which an experimenter sets by dilution. A dilute assay is one for which $\lS \ll 1$, so that most wells are empty and only a few of the occupied wells hold more than one molecule.

In the estimation problem under consideration, we consider the parameter pairs $(\lL,\lR)$, $(\lS,\lD)$ and $(\lS,e)$, which are used interchangeably below. The enantiomeric excess $e$ is the quantity of primary interest throughout, whilst the total rate $\lS$ is generally treated as a nuisance parameter, a distinction developed in Section~\ref{sec:nuisance}. The object of inference is the stock, and the composition of the particular aliquot withdrawn is a random realisation. Section~\ref{sec:subsample} treats the case in which the aliquot is deliberately diluted by a known factor before partitioning.

\subsection{Skellam distribution}
\label{sec:skellam}

The sum $S_i$ of two independent Poisson variables is Poisson distributed, with mean $\lS$. The difference $D_i$ follows the Skellam distribution \cite{Skellam1946-dz}, which we derive for completeness. Writing the convolution and taking $k \geq 0$ without loss of generality,
\begin{align}
    P(D_i = k)
    = \sum_{m \geq 0} P(N_i^L = m+k)\,P(N_i^R = m)
    = e^{-\lS} \lL^{\,k} \sum_{m\geq0} \frac{(\lL \lR)^m}{m!\,(m+k)!}.
    \label{eq:convolution}
\end{align}
The modified Bessel function of the first kind admits the series representation \cite{AbramowitzandStegun}
\begin{align}
    I_k(z) = \sum_{m\geq0} \frac{1}{m!\,(m+k)!}\left(\frac{z}{2}\right)^{2m+k},
    \label{eq:besselseries}
\end{align}
so that, on setting
\begin{align}
    z = 2\sqrt{\lL \lR} = \sqrt{\lS^2 - \lD^2} = \lS\sqrt{1-e^2},
    \label{eq:zdef}
\end{align}
the sum in Eq.~\eqref{eq:convolution} evaluates to $(\lL\lR)^{-k/2} I_k(z)$. Using $I_{-k} = I_k$, we obtain
\begin{align}
    P(D_i = k) = e^{-\lS} \left(\frac{\lL}{\lR}\right)^{k/2} I_{|k|}(z),
    \label{eq:skellam}
\end{align}
where $k \in \mathbb{Z}$. Normalisation of Eq.~\eqref{eq:skellam} follows from the generating function $\exp[\tfrac{z}{2}(t + t^{-1})] = \sum_{k\in\mathbb{Z}} I_k(z)\,t^k$ evaluated at $t = \sqrt{\lL/\lR}$, for which $\tfrac{z}{2}(t+t^{-1}) = \sqrt{\lL\lR}\,(\sqrt{\lL/\lR} + \sqrt{\lR/\lL}) = \lS$, whence $\sum_k P(D_i = k) = e^{-\lS}e^{\lS} = 1$.

\subsection{Measured variables}
\label{sec:measured}

Each well is interrogated by a circular dichroism measurement. Left and right circularly polarised light is incident on the $i$th well and the transmitted intensities are recorded, from which the absorbances $A_i^{\mathrm{lcp}}$ and $A_i^{\mathrm{rcp}}$ are derived. The two enantiomers are assumed to have a fixed mean (achiral) absorption cross-section $\sigma_0$, and differential (chiral) cross-sections of equal magnitude $\Delta\sigma$ but opposite sign, so that a left handed molecule has a total cross-section of $\sigma_0 \pm \tfrac{1}{2}\Delta\sigma$ for left and right circular polarisation respectively. Similarly, a right handed molecule has total absorption cross-section of  $\sigma_0 \mp \tfrac{1}{2}\Delta\sigma$. Summing over the contents of well $i$ gives
\begin{align}
    A_i^{\mathrm{lcp}} &= \kappa\left[\left(\sigma_0+\tfrac{1}{2}\Delta\sigma\right)N_i^L
                                    + \left(\sigma_0-\tfrac{1}{2}\Delta\sigma\right)N_i^R\right],\label{eq:absorbance0}\\
    A_i^{\mathrm{rcp}} &= \kappa\left[\left(\sigma_0-\tfrac{1}{2}\Delta\sigma\right)N_i^L
                                    + \left(\sigma_0+\tfrac{1}{2}\Delta\sigma\right)N_i^R\right],
    \label{eq:absorbance}
\end{align}
where $\kappa$ is a constant of proportionality fixed by the experimental details and taken to be the same for every molecule in the well. This neglects any variation of the illumination, or of a near-field enhancement, across the well. The sum and difference of Eqs.~\eqref{eq:absorbance0} and \eqref{eq:absorbance} separate the two molecular quantities viz.
\begin{align}
    A_i^{\mathrm{lcp}} + A_i^{\mathrm{rcp}} = 2\kappa\sigma_0 S_i,
    \qquad
    A_i^{\mathrm{lcp}} - A_i^{\mathrm{rcp}} = \kappa\,\Delta\sigma\, D_i,
    \label{eq:sumdiff}
\end{align}
so that the polarisation averaged absorbance measures the total occupancy of the well, whilst the differential absorbance, which is the circular dichroism signal, measures the chiral imbalance. A single pair of acquisitions yields both quantities.

Thresholding the two combinations of Eq.~\eqref{eq:sumdiff}, the sum and the difference of the absorbances, yields two per well observables. Specifically, if each threshold is placed below, in magnitude, the signal generated by a single molecule, the observables take the form
\begin{align}
    X_i = \begin{cases} 0, & S_i = 0,\\ 1, & S_i > 0,\end{cases}
    \qquad\text{and}\qquad
    Y_i = \begin{cases} +1, & D_i > 0,\\ 0, & D_i = 0,\\ -1, & D_i < 0.\end{cases}
    \label{eq:XY}
\end{align}
We refer to $X_i$ and $Y_i$ as the achiral and chiral readouts of well $i$, and to the pair $(X_i,Y_i)$ as the joint readout. Practically, thresholds placed in this manner separate the outcomes reliably only when the signal of a single molecule exceeds the noise on the absorbance. Occupancy of a well, as measured by $X_i$, is thus registered once $2\kappa\sigma_0$ exceeds the noise, whereas a chiral imbalance of one molecule, as measured by $Y_i$, is registered only once $\kappa\Delta\sigma$ exceeds the same noise. Accordingly, the chiral channel is harder to distinguish from the noise by a factor of $ 2\sigma_0/\Delta\sigma = 2/|g|$, where $|g| = \Delta\sigma/\sigma_0$ denotes the magnitude of the absorption dissymmetry factor. Dissymmetry factors of small chiral organic molecules, such as many pharmaceuticals and metabolites, are typically of order $10^{-5}$ to $10^{-3}$ \cite{NagataMori2020}, so that any detector capable of resolving the chiral channel resolves the achiral channel with a margin of several orders of magnitude. The achiral channel is therefore assumed throughout to register the occupancy of every well without error, i.e., to possess single-molecule sensitivity as in Eq.~\eqref{eq:XY}, even if the chiral channel resolves coarser imbalances, as considered in Section~\ref{sec:threshold}. 
Single-molecule resolution in the chiral channel is, moreover, not essential, since a readout resolving only imbalances of $a$ or more molecules retains about 80\% of the available information near zero excess when the loading is matched to the threshold, as shown in Section~\ref{sec:normthresh}.

\subsection{Marginal and joint probability distributions of observables}\label{sec:marginal}
The achiral observable $X_i$ depends on the contents of well $i$ solely through the total occupancy $S_i$, and takes the value zero only when the well holds no molecules. Evaluation of Eq.~\eqref{eq:poisson} at $k = 0$ for each enantiomer, together with the independence of $N_i^L$ and $N_i^R$, gives the probability of an empty well as $e^{-\lL}e^{-\lR} = e^{-\lS}$, so that the marginal distribution of $X_i$ takes the form
\begin{align}
    P(X_i = x) = \begin{cases} e^{-\lS}, & x = 0,\\ 1 - e^{-\lS}, & x = 1.\end{cases}
    \label{eq:PX}
\end{align}
The marginal distribution of $Y_i$ follows in a similar manner from the Skellam distribution of Eq.~\eqref{eq:skellam}. Writing $p_0 = P(Y_i = 0)$ and $p_\pm = P(Y_i = \pm 1)$, and summing Eq.~\eqref{eq:skellam} over the values of $D_i$ assigned to each outcome, gives
\begin{align}
    p_0 &= e^{-\lS} I_0(z),
    \label{eq:p0}\\
    p_+ &= e^{-\lS} \sum_{k\geq1} \left(\frac{\lL}{\lR}\right)^{k/2} I_k(z),
    \label{eq:pp}\\
    p_- &= e^{-\lS} \sum_{k\geq1} \left(\frac{\lR}{\lL}\right)^{k/2} I_k(z),
    \label{eq:pm}
\end{align}
with $p_- + p_0 + p_+ = 1$. Note that $p_-$ is obtained from $p_+$ upon interchange of $\lL$ and $\lR$. We refer to the outcomes $Y_i = +1$, $-1$ and $0$, and the wells returning them, as the positive, negative and balanced classes respectively, and to the positive and negative classes together as the signed classes.

An empty well necessarily has $D_i = 0$, so the outcome $(X_i, Y_i) = (0, \pm1)$ cannot physically occur. The joint mass function for the two observables can thus be expressed as
\begin{align}
    P(X_i = x, Y_i = y) = \begin{cases}
        e^{-\lS}, & (x,y) = (0,0),\\
        0, & (x,y) = (0,\pm1),\\
        p_0 - e^{-\lS}, & (x,y) = (1,0),\\
        p_{\pm}, & (x,y) = (1,\pm1).
    \end{cases}
    \label{eq:joint}
\end{align}
The $(1,0)$ outcome corresponds to a well that is occupied yet exactly balanced, containing equal numbers of the two enantiomers. In this case, measurement of $Y_i$ cannot distinguish between a filled or empty well, whereas the achiral readout, $X_i$, can. This observation underlies the analysis of Section~\ref{sec:gain}. Throughout what follows we further let
\begin{align}
    p_{00} \equiv e^{-\lS}, \qquad p_{10} \equiv p_0 - p_{00},
    \label{eq:cd}
\end{align}
denote the probabilities of the outcomes $(0,0)$ and $(1,0)$ respectively.

\section{Derivatives of the outcome probabilities}
\label{sec:derivs}

Evaluation of the Fisher information requires the derivatives of $p_0$ and $p_\pm$ with respect to $\lR$ and $\lL$. Direct term by term differentiation of Eqs.~\eqref{eq:pp} and \eqref{eq:pm} however produces unwieldy expressions involving several infinite sums. Instead, we employ a change of representation which helps reduce the calculation to two elementary recurrences, and yields closed forms in which the infinite sums are avoided.

\subsection{Reparametrisation of the Skellam distribution}

For integer $k \geq 0$ we define
\begin{align}
    G_k(u,v) = \sum_{m\geq0} \frac{u^{m+k} v^m}{m!\,(m+k)!}.
    \label{eq:Gdef}
\end{align}
Comparison with Eq.~\eqref{eq:besselseries} at $z = 2\sqrt{uv}$ shows that
\begin{align}
    G_k(u,v) = \left(\frac{u}{v}\right)^{k/2} I_k\!\left(2\sqrt{uv}\right),
\end{align}
so that, writing $u = \lL$ and $v = \lR$, Eqs.~\eqref{eq:p0} to \eqref{eq:pm} become
\begin{align}
    p_0 = e^{-\lS} G_0(\lL,\lR), \qquad
    p_+ = e^{-\lS} G_+, \qquad
    p_- = e^{-\lS} G_-,
    \label{eq:pviaG}
\end{align}
in which the sums over the two signed classes, $Y_i = +1$ and $Y_i = -1$, are denoted by
\begin{align}
    G_+ = \sum_{k\geq1} G_k(\lL,\lR),
    \qquad
    G_- = \sum_{k\geq1} G_k(\lR,\lL).
    \label{eq:Gpm}
\end{align}

\begin{lemma}[Recurrences]
\label{lem:recurrence}
For all $k \geq 1$,
\begin{align}
    \frac{\partial G_k}{\partial u} = G_{k-1}, \qquad
    \frac{\partial G_k}{\partial v} = G_{k+1}.
    \label{eq:recur}
\end{align}
Additionally, $\partial G_0/\partial u = G_1(v,u)$ and $\partial G_0 / \partial v = G_1(u,v)$.
\end{lemma}

\begin{proof}
Differentiating Eq.~\eqref{eq:Gdef} with respect to $u$ gives
\begin{align}
    \frac{\partial G_k}{\partial u}
    = \sum_{m\geq0} \frac{(m+k)\,u^{m+k-1} v^m}{m!\,(m+k)!}
    = \sum_{m\geq0} \frac{u^{m+k-1} v^m}{m!\,(m+k-1)!}
    = G_{k-1}(u,v),
\end{align}
valid for $k \geq 1$. Differentiating with respect to $v$, the $m=0$ term vanishes, and relabelling $m \to m+1$ yields
\begin{align}
    \frac{\partial G_k}{\partial v}
    = \sum_{m\geq1} \frac{u^{m+k} v^{m-1}}{(m-1)!\,(m+k)!}
    = \sum_{m\geq0} \frac{u^{m+k+1} v^{m}}{m!\,(m+k+1)!}
    = G_{k+1}(u,v).
\end{align}
The same manipulation applied to $G_0$, for which the $m=0$ term is constant in $u$, gives $\partial G_0/\partial u = \sum_{m\geq0} u^m v^{m+1}/[m!(m+1)!] = G_1(v,u)$, and the final relation follows by the symmetry $G_0(u,v) = G_0(v,u)$.
\end{proof}

\subsection{Derivative identities}

It will be useful for us to define the auxiliary quantities
\begin{align}
    \omega = \frac{2 e^{-\lS} I_1(z)}{z},
    \qquad
    \alpha = e^{-\lS}\sqrt{\frac{\lR}{\lL}}\, I_1(z) = \omega\lR,
    \qquad
    \beta = e^{-\lS}\sqrt{\frac{\lL}{\lR}}\, I_1(z) = \omega\lL,
    \label{eq:alphabeta}
\end{align}
where the second equalities follow on substitution of $z = 2\sqrt{\lL\lR}$. The function $\omega$ depends on $\lL$ and $\lR$ only through the symmetric combinations $\lS$ and $z$, and satisfies $\omega\to1$ as $\lS\to0$.

\begin{proposition}[Closed-form derivatives]
\label{prop:derivs}
With $\alpha$ and $\beta$ as defined in Eq.~\eqref{eq:alphabeta}, the derivatives of the three outcome probabilities are
\begin{align}
    \frac{\partial p_+}{\partial \lL} = p_0, \qquad
    \frac{\partial p_-}{\partial \lL} = -\alpha, \qquad
    \frac{\partial p_0}{\partial \lL} = \alpha - p_0,
    \label{eq:dL}\\[4pt]
    \frac{\partial p_+}{\partial \lR} = -\beta, \qquad
    \frac{\partial p_-}{\partial \lR} = p_0, \qquad
    \frac{\partial p_0}{\partial \lR} = \beta - p_0.
    \label{eq:dR}
\end{align}
\end{proposition}

\begin{proof}
Recall from \eqref{eq:Gpm} that $G_+ = \sum_{k\geq1} G_k(\lL,\lR)$, where $G_k(u,v)$ is given by Eq.~\eqref{eq:Gdef}, so that $p_+ = e^{-\lS} G_+$ and $p_0 = e^{-\lS}G_0$. Differentiating with respect to $\lL$, and using the first recurrence of Lemma~\ref{lem:recurrence},
\begin{align}
    \frac{\partial p_+}{\partial \lL}
    = -e^{-\lS} G_+ + e^{-\lS}\sum_{k\geq1} G_{k-1}
    = -p_+ + e^{-\lS}\left(G_0 + G_+\right)
    = -p_+ + p_0 + p_+ = p_0,
\end{align}
which establishes the first identity. Differentiating instead with respect to $\lR$, and using the second recurrence,
\begin{align}
    \frac{\partial p_+}{\partial \lR}
    = -p_+ + e^{-\lS}\sum_{k\geq1} G_{k+1}
    = -p_+ + e^{-\lS}\left(G_+ - G_1\right)
    = -e^{-\lS} G_1(\lL,\lR) = -\beta,
\end{align}
where the last step follows since $G_1(\lL,\lR) = \sqrt{\lL/\lR}\,I_1(z)$. The corresponding results for $p_-$ follow from the interchange symmetry $p_-(\lL,\lR) = p_+(\lR,\lL)$, which gives $\partial p_-/\partial \lR = p_0$ and $\partial p_- / \partial \lL = -e^{-\lS}G_1(\lR,\lL) = -\alpha$. For $p_0$, the final relation of Lemma~\ref{lem:recurrence} gives
\begin{align}
    \frac{\partial p_0}{\partial \lL} = -p_0 + e^{-\lS} G_1(\lR,\lL) = \alpha - p_0,
\end{align}
and likewise $\partial p_0/\partial \lR = \beta - p_0$. Consistency with $p_-+p_0+p_+=1$ is immediate, in that the three derivatives in Eq.~\eqref{eq:dL} sum to zero, as do those in Eq.~\eqref{eq:dR}.
\end{proof}

The identities of Proposition~\ref{prop:derivs} provide us with a physical interpretation. The relation $\partial p_+ / \partial \lL = p_0$ states that an incremental addition of left handed material converts wells from the balanced class into the positive class at precisely the rate at which balanced wells occur, since this is the only route by which the positive class can be populated to first order.

From Eq.~\eqref{eq:alphabeta} it follows that 
\begin{align}
    \alpha + \beta = \omega \lS, \qquad \beta - \alpha = \omega \lD.
    \label{eq:abcomb}
\end{align}
which allow us to express the same derivative identities compactly in terms of the sum and difference coordinates of Eq.~\eqref{eq:SDe}

\begin{corollary}[Derivatives in sum and difference coordinates]
\label{cor:dSD}
The derivatives of the three outcome probabilities with respect to $\lS$ and $\lD$ are
\begin{alignat}{3}
    \frac{\partial p_+}{\partial \lS} &= \tfrac{1}{2}\left(p_0 - \omega\lL\right), &\qquad
    \frac{\partial p_+}{\partial \lD} &= \tfrac{1}{2}\left(p_0 + \omega\lL\right), \label{eq:dSDa}\\
    \frac{\partial p_-}{\partial \lS} &= \tfrac{1}{2}\left(p_0 - \omega\lR\right), &\qquad
    \frac{\partial p_-}{\partial \lD} &= -\tfrac{1}{2}\left(p_0 + \omega\lR\right), \label{eq:dSDb}\\
    \frac{\partial p_0}{\partial \lS} &= \tfrac{1}{2}\omega\lS - p_0, &\qquad
    \frac{\partial p_0}{\partial \lD} &= -\tfrac{1}{2}\omega\lD. \label{eq:dSDc}
\end{alignat}
\end{corollary}

\begin{proof}
The coordinate change of Eq.~\eqref{eq:SDe} is linear, so that
\begin{align}
    \frac{\partial}{\partial \lS} = \frac{1}{2}\left(\frac{\partial}{\partial \lL} + \frac{\partial}{\partial \lR}\right),
    \qquad
    \frac{\partial}{\partial \lD} = \frac{1}{2}\left(\frac{\partial}{\partial \lL} - \frac{\partial}{\partial \lR}\right).
\end{align}
Applying these operators to Eqs.~\eqref{eq:dL} and \eqref{eq:dR} of Proposition~\ref{prop:derivs}, and simplifying the resulting sums and differences of $\alpha$ and $\beta$ through Eq.~\eqref{eq:abcomb}, gives the stated results.
\end{proof}

\noindent The final relation of Eq.~\eqref{eq:dSDc} is of particular significance for what follows, in that $\partial p_0/\partial \lD$ vanishes identically at $\lD = 0$. The balanced class is, to first order, insensitive to a small chiral imbalance, a statement whose consequences are developed in Section~\ref{sec:gain}.

\subsection{Generalisation to a finite readout threshold}
\label{sec:threshold}

Equation~\eqref{eq:XY} takes the threshold on the differential absorbance of Eq.~\eqref{eq:sumdiff} to lie below the signal generated by a single molecule. That placement is one choice among many, and a threshold set higher, whether through limited instrumental sensitivity or through deliberate design, registers an imbalance only once it reaches a corresponding number, $a$, of molecules. The corresponding coarsened observable is 
\begin{align}
    Y_i^{(a)} = \begin{cases}
        +1, & D_i \geq a,\\
        0, & |D_i| < a,\\
        -1, & D_i \leq -a,
    \end{cases}
    \label{eq:Ya}
\end{align}
which reduces to Eq.~\eqref{eq:XY} at $a=1$. The interval $|D_i| < a$, throughout which an imbalance goes unrecorded, is referred to as the unresolved interval. As discussed in Section~\ref{sec:model}, we assume the achiral readout $X_i$ retains single-molecule resolution for any choice of $a$. In terms of the Skellam mass function $P(k) = P(D_i =k)$ of Eq.~\eqref{eq:skellam}, the outcome probabilities for $Y_i^{(a)}$ are $p_+ = \sum_{k\geq a}P(k)$, $p_- = \sum_{k\leq -a}P(k)$ and $p_0 = 1 - p_+ - p_-$.

\begin{lemma}[Shift identities for the mass function]
\label{lem:shift}
For every integer $k$,
\begin{align}
    \frac{\partial P(k)}{\partial \lL} = P(k-1) - P(k),
    \qquad
    \frac{\partial P(k)}{\partial \lR} = P(k+1) - P(k).
    \label{eq:shift}
\end{align}
\end{lemma}

\begin{proof}
Comparison of Eq.~\eqref{eq:skellam} with the series of Eq.~\eqref{eq:Gdef} identifies the mass function as
\begin{align}
    P(k) = e^{-\lS}G_k(\lL,\lR) \quad (k \geq 0),
    \qquad
    P(-m) = e^{-\lS}G_m(\lR,\lL) \quad (m \geq 1),
    \label{eq:PviaG}
\end{align}
so that every value of $P$ carries the common factor $e^{-\lS}$. Differentiation with respect to $\lL$ therefore produces two terms,
\begin{align}
    \frac{\partial P}{\partial \lL} = -P + e^{-\lS}\frac{\partial G}{\partial \lL},
    \label{eq:shiftcommon}
\end{align}
in which $G$ denotes whichever series represents $P$ in Eq.~\eqref{eq:PviaG}. The first term of Eq.~\eqref{eq:shiftcommon} is common to every $k$, and the three cases below differ only in which recurrence of Lemma~\ref{lem:recurrence} applies to the second.

For $k \geq 1$ the first argument of $G_k$ is $\lL$, so that $\partial_{\lL}G_k = G_{k-1}$ and
\begin{align}
    \frac{\partial P(k)}{\partial \lL}
    = -P(k) + e^{-\lS}G_{k-1}(\lL,\lR) = P(k-1) - P(k).
\end{align}
For $k = 0$ the final relation of Lemma~\ref{lem:recurrence} gives $\partial_{\lL}G_0 = G_1(\lR,\lL)$, whence
\begin{align}
    \frac{\partial P(0)}{\partial \lL}
    = -P(0) + e^{-\lS}G_1(\lR,\lL) = P(-1) - P(0).
\end{align}
For $k = -m$ with $m \geq 1$ the rate $\lL$ now appears as the \emph{second} argument of $G_m(\lR,\lL)$, so that the second recurrence in Lemma~\eqref{lem:recurrence} applies and $\partial_{\lL}G_m(\lR,\lL) = G_{m+1}(\lR,\lL)$, giving
\begin{align}
    \frac{\partial P(-m)}{\partial \lL}
    = -P(-m) + e^{-\lS}G_{m+1}(\lR,\lL) = P(-m-1) - P(-m).
\end{align}
The three cases exhaust the integers, which establishes the first relation of Eq.~\eqref{eq:shift}. The second relation of Eq.~\eqref{eq:shift} follows from the interchange symmetry $P(k;\lL,\lR) = P(-k;\lR,\lL)$, under which the roles of the two rates $(\lL,\lR)$ are exchanged and the shift accordingly reverses direction.
\end{proof}

\begin{proposition}[Derivatives at a finite threshold]
\label{prop:derivsA}
For every $a \geq 1$,
\begin{align}
    \frac{\partial p_+}{\partial \lL} = P(a-1),\quad
    \frac{\partial p_+}{\partial \lR} = -P(a),\quad
    \frac{\partial p_-}{\partial \lL} = -P(-a),\quad
    \frac{\partial p_-}{\partial \lR} = P(1-a),
    \label{eq:derivsA}
\end{align}
with $\partial p_0/\partial\lambda_i = -\partial p_+/\partial\lambda_i - \partial p_-/\partial\lambda_i$.
\end{proposition}

\begin{proof}
Summing the first relation of Eq.~\eqref{eq:shift} over $k \geq a$ gives a telescoping series,
\begin{align}
    \frac{\partial p_+}{\partial \lL} = \sum_{k\geq a}\left[P(k-1)-P(k)\right] = P(a-1),
\end{align}
the remainder vanishing because $P(k)\to0$ as $k\to\infty$. Summing the second relation over the same range gives $\sum_{k\geq a}[P(k+1)-P(k)] = -P(a)$. The two results for $p_-$ follow identically on summing over $k \leq -a$, where the surviving boundary terms are $-P(-a)$ and $P(1-a)$ respectively.
\end{proof}

\noindent Setting $a=1$ recovers Proposition~\ref{prop:derivs}, in that $P(0)=p_0$, $P(1)=\beta$ and $P(-1)=\alpha$ by Eqs.~\eqref{eq:alphabeta} and \eqref{eq:skellam}.

\begin{corollary}[Threshold derivatives in sum and difference coordinates]
\label{cor:dSDA}
For every $a \geq 1$,
\begin{alignat}{3}
    \frac{\partial p_+}{\partial \lS} &= \tfrac{1}{2}\left[P(a-1) - P(a)\right], &\qquad
    \frac{\partial p_+}{\partial \lD} &= \tfrac{1}{2}\left[P(a-1) + P(a)\right], \label{eq:dSDaA}\\
    \frac{\partial p_-}{\partial \lS} &= \tfrac{1}{2}\left[P(1-a) - P(-a)\right], &\qquad
    \frac{\partial p_-}{\partial \lD} &= -\tfrac{1}{2}\left[P(-a) + P(1-a)\right], \label{eq:dSDbA}\\
    \frac{\partial p_0}{\partial \lS} &= -\frac{\partial p_+}{\partial \lS} - \frac{\partial p_-}{\partial \lS}, &\qquad
    \frac{\partial p_0}{\partial \lD} &= -\frac{\partial p_+}{\partial \lD} - \frac{\partial p_-}{\partial \lD}. \label{eq:dSDcA}
\end{alignat}
\end{corollary}

\begin{proof}
Apply the differential operators of Corollary~\ref{cor:dSD} to the derivatives of Proposition~\ref{prop:derivsA}. The relations for $p_0$ follow from $p_-+p_0+p_+=1$, which forces the three derivatives with respect to either coordinate to sum to zero.
\end{proof}

\noindent Setting $a=1$ in Corollary~\ref{cor:dSDA} recovers Corollary~\ref{cor:dSD}. 

\section{Fisher information}
\label{sec:fisher}

\subsection{General result for categorical measurements}

Consider a measurement with $M$ possible outcomes, labelled $1 \leq m \leq M$ and occurring with probabilities $p_m(\bs\theta)$, where $\bs\theta = (\theta_1,\dots,\theta_n)$ collects the unknown parameters. The log likelihood of the outcome $m$ is $\ln p_m$, whose derivative with respect to $\theta_i$ is $p_m^{-1}\partial p_m/\partial\theta_i$. Taking the expectation of the outer product over the $M$ outcomes gives the Fisher information matrix \cite{Gebhart2024-ik}
\begin{align}
    I_{ij}(\bs\theta) = \sum_{m=1}^{M} \frac{1}{p_m}\frac{\partial p_m}{\partial \theta_i}\frac{\partial p_m}{\partial \theta_j}.
    \label{eq:FIgeneral}
\end{align}
For the digital assay under consideration, the wells are assumed independent and identically distributed, such that the information from a digital assay using $n_w$ wells is $\nw$ times Eq.~\eqref{eq:FIgeneral}. All matrices quoted below are per well, and the factor $\nw$ is restored where bounds are stated or the information of the whole assay is required. The superscripts $X$, $Y$ and $X,Y$ identify the readout, such that $\FIM^{X}$, $\FIM^{Y}$ and $\FIM^{X,Y}$ denote respectively the information from measurement of only the achiral channel, only the chiral channel and both channels simultaneously. In the absence of these superscripts, $\FIM$ refers specifically to only the chiral channel, whilst general relations such as Eq.~\eqref{eq:FIgeneral} hold for any readout.

Equation~\eqref{eq:FIgeneral} may be written as $\FIM = \mathbf{A}^{T}\mathbf{D}\mathbf{A}$, where we define $A_{mi} = \partial p_m/\partial\theta_i$ and $\mathbf{D} = \mathrm{diag}(p_1,\dots,p_M)^{-1}$. Positive definiteness of $\mathbf{D}$ gives $\mathrm{rank}(\FIM) = \mathrm{rank}(\mathbf{A})$, and the normalisation $\sum_m p_m = 1$ forces the columns of $\mathbf{A}$ to sum to zero, whence
\begin{align}
    \mathrm{rank}(\FIM) \leq \min(M-1, n).
    \label{eq:rankbound}
\end{align}
Estimation of all $n$ parameters accordingly requires $M \geq n+1$, a condition that is necessary though not sufficient. For the present problem $n = 2$, so measurement of only $Y$, with $M = 3$, sits exactly at the threshold, whereas measurement of only $X$, with $M = 2$, cannot determine both rates $(\lL,\lR)$. The latter statement is recovered explicitly in Section~\ref{sec:Xonly}.

\subsection{Measurement of only the achiral channel}
\label{sec:Xonly}

We first consider the case where we measure $X$ and ignore $Y$. The outcomes $X_i = 0$ and $X_i = 1$ occur with probabilities given by Eq.~\eqref{eq:PX}. Both depend on the two rates $(\lL,\lR)$ only through the sum $\lS = \lL + \lR$, so differentiation with respect to $\lL$ and with respect to $\lR$ yields the same value,
\begin{align}
    \frac{\partial P(X_i = 0)}{\partial \lL} = \frac{\partial P(X_i = 0)}{\partial \lR} = -e^{-\lS},
    \qquad
    \frac{\partial P(X_i = 1)}{\partial \lL} = \frac{\partial P(X_i = 1)}{\partial \lR} = e^{-\lS}.
    \label{eq:dPX}
\end{align}
Each outcome accordingly contributes equally to every element of the information matrix, and
\begin{align}
    \FIM^{X}(\lL,\lR) = \frac{e^{-\lS}}{1-e^{-\lS}}
    \begin{pmatrix} 1 & 1 \\ 1 & 1\end{pmatrix}.
    \label{eq:FIX}
\end{align}
The matrix of Eq.~\eqref{eq:FIX} is singular, as anticipated from Eq.~\eqref{eq:rankbound}. Transforming with the Jacobian
\begin{align}
    \mathbf{J}_{SD} = \frac{\partial(\lL,\lR)}{\partial(\lS,\lD)} = \frac{1}{2}\begin{pmatrix} 1 & 1\\ 1 & -1\end{pmatrix},
    \label{eq:JSD}
\end{align}
through $\FIM(\lS,\lD) = \mathbf{J}_{SD}^{T}\,\FIM(\lL,\lR)\,\mathbf{J}_{SD}$, gives
\begin{align}
    \FIM^{X}(\lS,\lD) = \frac{e^{-\lS}}{1-e^{-\lS}}\begin{pmatrix} 1&0\\0&0\end{pmatrix},
\end{align}
so that the achiral channel carries information on only the total rate and none on the imbalance, matching physical intuition.

\subsection{Measurement of only the chiral channel}

The chiral channel is considered here to have an arbitrary threshold $a$, such that the outcome probabilities $p_0$ and $p_\pm$ are as defined in Section~\ref{sec:threshold}. Substituting the derivatives of Proposition~\ref{prop:derivsA} into Eq.~\eqref{eq:FIgeneral} gives the elements of the per well information matrix for measurement of only the chiral channel as
\begin{align}
    I^{Y}_{LL} &= \frac{P(a-1)^2}{p_+} + \frac{P(-a)^2}{p_-}
    + \frac{\left[P(-a) - P(a-1)\right]^2}{p_0},
    \label{eq:IYLL}\\
    I^{Y}_{RR} &= \frac{P(a)^2}{p_+} + \frac{P(1-a)^2}{p_-}
    + \frac{\left[P(a) - P(1-a)\right]^2}{p_0},
    \label{eq:IYRR}\\
    I^{Y}_{LR} &= -\frac{P(a-1)P(a)}{p_+} - \frac{P(-a)P(1-a)}{p_-}
    + \frac{\left[P(-a) - P(a-1)\right]\left[P(a) - P(1-a)\right]}{p_0}.
    \label{eq:IYLR}
\end{align}
Equations~\eqref{eq:IYLL} to \eqref{eq:IYLR} are exact for every $a$, and involve only the three outcome probabilities ($p_\pm$ and $p_0$) together with the four values taken by the mass function at the edges of the unresolved interval. At $a=1$ the identifications $P(0) = p_0$, $P(1) = \beta$ and $P(-1) = \alpha$ noted in Section~\ref{sec:threshold} return the single-molecule resolution forms
\begin{align}
    I^{Y}_{LL} &= \frac{p_0^2}{p_+} + \frac{\alpha^2}{p_-} + \frac{(\alpha - p_0)^2}{p_0},
    \label{eq:IYa1LL}\\
    I^{Y}_{RR} &= \frac{\beta^2}{p_+} + \frac{p_0^2}{p_-} + \frac{(\beta - p_0)^2}{p_0},
    \label{eq:IYa1RR}\\
    I^{Y}_{LR} &= -\frac{\beta p_0}{p_+} - \frac{\alpha p_0}{p_-}
    + \frac{(\alpha - p_0)(\beta - p_0)}{p_0}.
    \label{eq:IYa1LR}
\end{align}

The corresponding matrix in sum and difference coordinates follows from Eqs.~\eqref{eq:IYLL} to \eqref{eq:IYLR} by the congruence
\begin{align}
    \FIM^{Y}(\lS,\lD) = \mathbf{J}_{SD}^{T}\,\FIM^{Y}(\lL,\lR)\,\mathbf{J}_{SD},
    \label{eq:IYSD}
\end{align}
where $\mathbf{J}_{SD}$ is the Jacobian of Eq.~\eqref{eq:JSD}. 

\begin{remark}[Symmetry at zero excess]
\label{rem:symmetry}
Interchanging $\lL$ and $\lR$ implies $\lD \to -\lD$ and, by the symmetry $P(k;\lL,\lR) = P(-k;\lR,\lL)$ of Lemma~\ref{lem:shift}, exchanges $P(a-1)\leftrightarrow P(1-a)$ and $P(a)\leftrightarrow P(-a)$, whence $p_+ \leftrightarrow p_-$. Equations~\eqref{eq:dSDaA} and \eqref{eq:dSDbA} then show $I_{SS}$ and $I_{DD}$ to be even functions of $\lD$ whereas $I_{SD}$ is odd, so that $I^{Y}_{SD}(\lD = 0) = 0$ for every threshold. The two parameters $(\lS,\lD)$ are consequently orthogonal at zero excess, a fact used in Section~\ref{sec:effclosed}. Equation~\eqref{eq:dSDcA} gives $\partial p_0/\partial\lD = 0$ at this value by the same argument.
\end{remark}

\subsection{Simultaneous measurement of chiral and achiral channels, and the information gain}
\label{sec:gain}

Measurement of $X$ alongside $Y$ refines the outcome $\{Y = 0\}$, of probability $p_0$, into the two outcomes $(0,0)$ and $(1,0)$, of probabilities $p_{00}$ and $p_{10} = p_0 - p_{00}$ respectively, whilst leaving the outcomes $\{Y = \pm 1\}$ unaffected. The information gain $\Delta\FIM = \FIM^{X,Y} - \FIM^{Y},$ is accordingly the difference between the contribution of the refined pair and that of the single unrefined outcome, such that the elements of $\Delta\FIM$ are
\begin{align}
    \Delta I_{ij} \;=\;
    \frac{1}{p_{00}}\frac{\partial p_{00}}{\partial\theta_i}\frac{\partial p_{00}}{\partial\theta_j}
    + \frac{1}{p_{10}}\frac{\partial p_{10}}{\partial\theta_i}\frac{\partial p_{10}}{\partial\theta_j}
    - \frac{1}{p_0}\frac{\partial p_0}{\partial\theta_i}\frac{\partial p_0}{\partial\theta_j}
    \label{eq:refine}
\end{align}
which is non-negative definite.

\begin{proposition}[Closed form for the information gain]
\label{prop:gain}
For every threshold $a$, the information gained by measuring the achiral channel is
\begin{align}
    \Delta\FIM(\lS,\lD) \;=\; \chi\, \mathbf{v}\mathbf{v}^{T},
    \qquad
    \mathbf{v} = \begin{pmatrix} p_0 + \dfrac{\partial p_0}{\partial \lS} \\[6pt] \dfrac{\partial p_0}{\partial \lD}\end{pmatrix},
    \qquad
    \chi = \frac{p_{00}}{p_0\,p_{10}},
    \label{eq:gainclosed}
\end{align}
with $p_{00} = e^{-\lS}$ and $p_{10} = p_0 - p_{00}$. The information gain is accordingly a rank one matrix for every threshold.
\end{proposition}

\begin{proof}
The probability $p_{00} = e^{-\lS}$ depends on only $\lS$, so that $\partial p_{00}/\partial \lS = -p_{00}$ and $\partial p_{00} / \partial \lD = 0$. Writing $A = \partial p_0/\partial\lS$ and $B = \partial p_0 /\partial \lD$ for the derivatives given by Eq.~\eqref{eq:dSDcA}, the derivatives of $p_{10} = p_0 - p_{00}$ are $\partial p_{10}/\partial\lS = A + p_{00}$ and $\partial p_{10} / \partial \lD = B$.

Consider first the diagonal element $\Delta I_{DD}$, associated with the difference rate $\lD$. All three terms of Eq.~\eqref{eq:refine} involve $\partial/\partial\lD$, and the contribution from $p_{00}$ vanishes, leaving
\begin{align}
    \Delta I_{DD}
    = B^2\left(\frac{1}{p_{10}} - \frac{1}{p_0}\right)
    = B^2\,\frac{p_0 - p_{10}}{p_0 p_{10}}
    = \frac{B^2 p_{00}}{p_0 p_{10}}.
\end{align}
For the off-diagonal element,
\begin{align}
    \Delta I_{SD}
    = B\left[\frac{A+p_{00}}{p_{10}} - \frac{A}{p_0}\right]
    = B\,\frac{p_0(A+p_{00}) - A(p_0 - p_{00})}{p_0 p_{10}}
    = \frac{B\,(p_0 + A)\,p_{00}}{p_0 p_{10}}.
\end{align}
The diagonal sum component $\Delta I_{SS}$ requires a little more work. Collecting the three terms of Eq.~\eqref{eq:refine} over the common denominator $p_0 p_{10}$ gives
\begin{align}
    \Delta I_{SS}
    = \frac{p_{00}^2}{p_{00}} + \frac{(A+p_{00})^2}{p_{10}} - \frac{A^2}{p_0}
    = \frac{p_{00}\,p_0\,p_{10} + p_0\left(A+p_{00}\right)^2 - A^2 p_{10}}{p_0\,p_{10}}.
    \label{eq:dISScommon}
\end{align}
Expanding the second numerator term and writing the third as $A^2p_0 - A^2p_{00}$ using $p_{10} = p_0 - p_{00}$, we find the contributions in $A^2p_0$ cancel and every surviving term carries a factor of $p_{00}$. The numerator of Eq.~\eqref{eq:dISScommon} thus becomes
\begin{align}
    p_{00}\,p_0\,p_{10} + 2Ap_0p_{00} + p_0p_{00}^2 + A^2p_{00}
    = p_{00}\left[A^2 + 2Ap_0 + p_0\left(p_{10} + p_{00}\right)\right].
\end{align}
The two refined outcomes satisfy $p_{10} + p_{00} = p_0$ by construction, which completes the square in the bracket and gives
\begin{align}
    \Delta I_{SS} = \frac{(p_0+A)^2\,p_{00}}{p_0\,p_{10}}.
\end{align}
The three components are the entries of $\chi\mathbf{v}\mathbf{v}^{T}$.
\end{proof}

\noindent At $a=1$ Corollary~\ref{cor:dSD} gives $p_0 + A = \tfrac{1}{2}\omega\lS$ and $B = -\tfrac{1}{2}\omega\lD$, so that $\mathbf{v} = \tfrac{1}{2}\omega(\lS,-\lD)^{T}$ and Eq.~\eqref{eq:gainclosed} reduces to
\begin{align}
    \Delta\FIM(\lS,\lD) = \frac{\omega^2 p_{00}}{4\,p_0 p_{10}}
    \begin{pmatrix} \lS^2 & -\lS\lD \\ -\lS\lD & \lD^2 \end{pmatrix}.
    \label{eq:gaina1}
\end{align}

Proposition~\ref{prop:gain} has two consequences. The rank one structure of $\Delta\FIM$ reflects the fact that the refinement adds exactly one outcome to the observation space, so that by Eq.~\eqref{eq:rankbound} the rank can increase by at most unity, and in this case increases by exactly unity. $\Delta I_{DD} = \Delta I_{SD} = 0$ at $\lD = 0$ follows immediately, so that the achiral channel contributes nothing to knowledge of the imbalance for a balanced population. The origin of the effect lies in Remark~\ref{rem:symmetry}, in that $\partial p_0/\partial\lD$ vanishes at $\lD = 0$ for every threshold, so that both outcomes resolved by the achiral channel are insensitive to the imbalance to first order.

\subsection{Reparametrisation to excess, and nuisance parameters}
\label{sec:nuisance}

The quantity of experimental interest in our work is primarily the excess $e$ as opposed to the difference $\lD$. Writing $\lD = e\lS$, and labelling each Jacobian by the coordinates it maps to, as in Eq.~\eqref{eq:JSD},
\begin{align}
    \mathbf{J}_{Se} = \frac{\partial(\lS,\lD)}{\partial(\lS,e)} = \begin{pmatrix} 1 & 0\\ e & \lS\end{pmatrix},
    \qquad
    \FIM(\lS,e) = \mathbf{J}_{Se}^{T}\,\FIM(\lS,\lD)\,\mathbf{J}_{Se},
    \label{eq:Ktrans}
\end{align}
which gives, component by component,
\begin{align}
    I_{ee} = \lS^2 I_{DD}, \qquad
    I_{Se} = \lS\left(I_{SD} + e I_{DD}\right), \qquad
    \tilde I_{SS} = I_{SS} + 2 e I_{SD} + e^2 I_{DD},
    \label{eq:Iee}
\end{align}
where the tilde distinguishes the $SS$ component in the new coordinates. The expressions in Eq.~\eqref{eq:Iee} hold for arbitrary threshold $a$ and whichever channels are measured. Applying the reparametrisation to the information gain of Proposition~\ref{prop:gain} further gives
\begin{align}
    \Delta I_{ee} = \chi\,\lS^2 \left(\frac{\partial p_0}{\partial \lD}\right)^{\!2},
    \label{eq:dIee}
\end{align}
which by Remark~\ref{rem:symmetry} is zero if and only if $e = 0$. At $a=1$, Eq.~\eqref{eq:dIee} reduces to $\Delta I_{ee} = \omega^2\lS^4 e^2 p_{00}/(4p_0p_{10})$.

The covariance matrix $\mathbf{K}$ of any unbiased estimator is bounded below by the Cram\'er-Rao inequality \cite{Rao1945}, which states that $\mathbf{K} \geq \FIM^{-1}$, meaning that the matrix difference $\mathbf{K} - \FIM^{-1}$ is positive semi-definite. Taking the $ee$ diagonal element of both sides of the Cram\'er-Rao inequality bounds the variance of an estimator $\hat e$ of the excess,
\begin{align}
    \Var(\hat e) = \mathbf{K}_{ee} \;\geq\; \frac{1}{\nw}\left[\FIM(\lS,e)^{-1}\right]_{ee},
    \label{eq:crlbee}
\end{align}
in which $\FIM(\lS,e)$ denotes the per well matrix of Section~\ref{sec:fisher} for whichever channels are measured, and the factor $\nw$ is reintroduced to describe the information of the whole assay. 

The bound of Eq.~\eqref{eq:crlbee} depends on whether the total rate $\lS$ is known.
Specifically, if $\lS$ is known by some independent means, the chiral excess is the only unknown parameter, whereby $\FIM(\lS,e)$ reduces to the scalar $I_{ee}$ given by Eq.~\eqref{eq:Iee}, and Eq.~\eqref{eq:crlbee} becomes
\begin{align}
    \Var(\hat e) \geq \frac{1}{\nw I_{ee}} \qquad (\lS \text{ known}).
    \label{eq:crlbknown}
\end{align}
Alternatively, should $\lS$ be unknown, which is the more usual experimental situation, $\FIM(\lS,e)$ is the full $2\times2$ matrix and the element required in Eq.~\eqref{eq:crlbee} is the reciprocal of the Schur complement of the whole Fisher information matrix \cite{zhang2005schur}, which we  refer to as the effective Fisher information for the excess, i.e.
\begin{align}
    \bar I_{ee} = I_{ee} - \frac{I_{Se}^2}{\tilde I_{SS}},
    \qquad
    \Var(\hat e) \geq \frac{1}{\nw \bar I_{ee}} \qquad (\lS \text{ unknown}).
    \label{eq:crlbnuisance}
\end{align}
By Remark~\ref{rem:symmetry}, $I_{Se} =0$ at $e = 0$, so the two bounds of Eqs.~\eqref{eq:crlbknown} and \eqref{eq:crlbnuisance} coincide for a balanced enantiomer population, however $I_{ee}$ and $\bar{I}_{ee}$ can differ appreciably away from $e = 0$.

The $ee$ element of the information matrix, and its effective counterpart, may be expressed directly in terms of the outcome probabilities and the Skellam mass function, without recourse to the intermediate coordinates $(\lS,\lD)$.

\begin{proposition}[Information about the excess]
\label{prop:Iee}
For measurement of only the chiral channel, at threshold $a \geq 1$, let
\begin{align}
    \rho_+ = P(a-1) + P(a), \qquad \rho_- = P(1-a) + P(-a)
    \label{eq:rho}
\end{align}
denote the probabilities that the imbalance in a well lies adjacent to the upper and lower boundaries of the unresolved interval respectively. The per well information about the excess when $\lS$ is known is then
\begin{align}
    I_{ee} = \frac{\lS^2}{4}\left[\frac{\rho_+^2}{p_+} + \frac{\rho_-^2}{p_-} + \frac{(\rho_+ - \rho_-)^2}{p_0}\right],
    \label{eq:Ieeclosed}
\end{align}
whilst the effective information of Eq.~\eqref{eq:crlbnuisance} takes the form
\begin{align}
    \bar I_{ee} = \frac{\Gamma^2}{p_+ p_- p_0\,\tilde I_{SS}},
    \qquad
    \Gamma = -\frac{\lS}{2}\,e^{-2\lS}\left[I_{a-1}(z)^2 - I_a(z)^2\right],
    \label{eq:Ibarclosed}
\end{align}
in which $z = \lS\sqrt{1-e^2}$ as in Eq.~\eqref{eq:zdef} and
\begin{align}
    \tilde I_{SS} = \sum_{m\in\{+,0,-\}} \frac{1}{p_m}\left(\frac{\partial p_m}{\partial\lS}\right)^{2},
    \label{eq:ISSclosed}
\end{align}
with the derivatives taken at fixed $e$ and given by
\begin{align}
    \frac{\partial p_+}{\partial\lS} &= \tfrac{1}{2}\left[(1+e)P(a-1) - (1-e)P(a)\right], \nonumber\\
    \frac{\partial p_-}{\partial\lS} &= \tfrac{1}{2}\left[(1-e)P(1-a) - (1+e)P(-a)\right],
    \label{eq:dpdS}
\end{align}
together with $\partial p_0/\partial\lS = -\partial p_+/\partial\lS - \partial p_-/\partial\lS$.
\end{proposition}

\begin{proof}
Corollary~\ref{cor:dSDA} gives $\partial p_\pm/\partial\lD = \pm\tfrac{1}{2}\rho_\pm$ and $\partial p_0/\partial\lD = -\tfrac{1}{2}(\rho_+ - \rho_-)$, so that Eq.~\eqref{eq:FIgeneral} yields $I_{DD}$ as one quarter of the bracket in Eq.~\eqref{eq:Ieeclosed}, and the first relation of Eq.~\eqref{eq:Iee} then gives Eq.~\eqref{eq:Ieeclosed}.

For the effective information, the Schur complement of Eq.~\eqref{eq:crlbnuisance} may be written as $\bar I_{ee} = \det\FIM(\lS,e)/\tilde I_{SS}$. The gradients of the three outcome probabilities with respect to $(\lS,e)$ sum to zero, so that Eq.~\eqref{eq:FIgeneral} takes the form $\FIM = \mathbf{G}\mathbf{M}\mathbf{G}^{T}$, in which the columns of $\mathbf{G}$ are the gradients of $p_+$ and $p_-$, and $\mathbf{M} = \mathrm{diag}(p_+^{-1},p_-^{-1}) + p_0^{-1}\mathbf{1}\mathbf{1}^{T}$ with $\mathbf{1} = (1,1)^{T}$. Direct evaluation gives $\det\mathbf{M} = 1/(p_+p_-p_0)$, so that $\det\FIM = \Gamma^2/(p_+p_-p_0)$, where $\Gamma = \det\mathbf{G}$. The derivatives with respect to $e$ follow from those with respect to $\lD$ through $\partial/\partial e = \lS\,\partial/\partial\lD$, giving $\partial p_\pm/\partial e = \pm\tfrac{1}{2}\lS\rho_\pm$, whereas those with respect to $\lS$ at fixed $e$ follow from Proposition~\ref{prop:derivsA} through $\partial/\partial\lS = \tfrac{1}{2}\left[(1+e)\,\partial/\partial\lL + (1-e)\,\partial/\partial\lR\right]$ and are those of Eq.~\eqref{eq:dpdS}. On expanding the determinant, the terms in $P(a-1)P(-a)$ and $P(a)P(1-a)$ cancel, leaving
\begin{align}
    \Gamma = -\frac{\lS}{2}\left[P(a-1)P(1-a) - P(a)P(-a)\right].
\end{align}
The prefactors $(\lL/\lR)^{\pm k/2}$ of Eq.~\eqref{eq:skellam} cancel in each product, whence $P(k)P(-k) = e^{-2\lS}I_{|k|}(z)^2$ and the form of $\Gamma$ in Eq.~\eqref{eq:Ibarclosed} follows.
\end{proof}

\noindent The derivatives $\partial p_\pm/\partial e = \pm\tfrac{1}{2}\lS\rho_\pm$ show that a change in the excess transfers probability across each boundary of the unresolved interval at a rate proportional to $\rho_\pm$, the probability of finding a well adjacent to that boundary. Information about the excess is accordingly carried by the wells whose imbalance lies close to a threshold. For the single-molecule readout, $a = 1$, the boundary probabilities reduce to $\rho_+ = p_0 + \beta$ and $\rho_- = p_0 + \alpha$ by Eq.~\eqref{eq:alphabeta}. At zero excess $\rho_+ = \rho_-$ and $p_+ = p_-$, whereby Eq.~\eqref{eq:Ieeclosed} reduces to $\lS^2\rho_+^2/(1-p_0)$.

\begin{figure}[t!]
    \centering
    \includegraphics[width=1\linewidth]{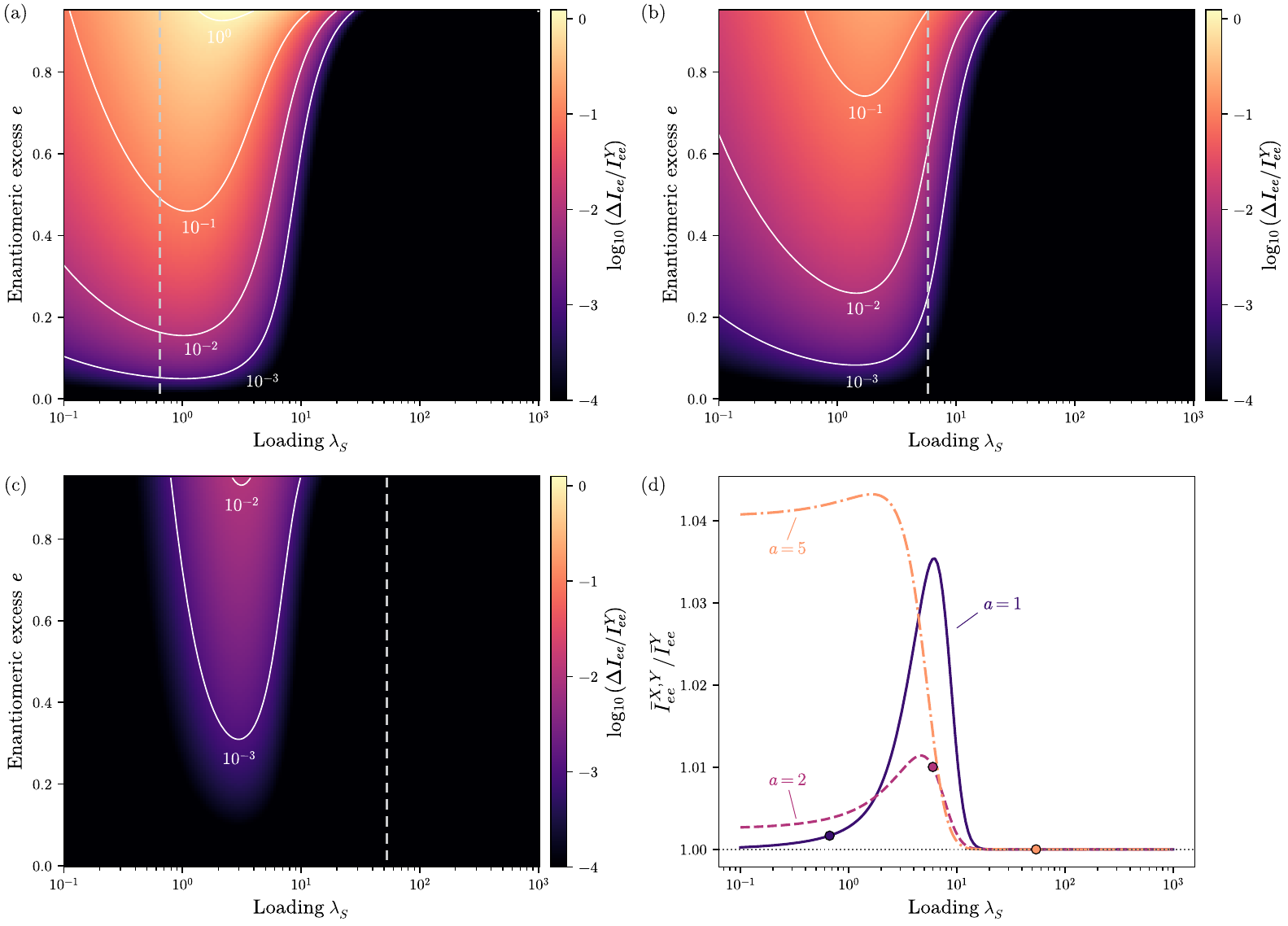}
    \caption{Information gained by recording the achiral channel. (a)--(c) Relative gain in the excess-information, \(\Delta I_{ee}/I^Y_{ee}\), calculated from the exact Skellam model at thresholds \(a=1,2,5\), respectively. Vertical dashed lines indicate the matched loading from Eq.~\eqref{eq:matched} ($\lambda_S^{\mathrm{m}} = 0.667$ for $a=1$, $\lambda_S^{\mathrm{m}} = 6.01$ for $a=2$, and $\lambda_S^{\mathrm{m}} = 54.1$ for $a=5$), derived in Section~\ref{sec:normthresh}. (d) Ratio of effective Fisher information, \(\bar I^{X,Y}_{ee}/\bar I^Y_{ee}\) at \(e=0.05\) for $a=1$ (solid line), $a=2$ (dashed line), and $a=5$ (dash-dotted line). Circles mark the matched loadings.}
    \label{fig:figS1-gain}
\end{figure}

Figure~\ref{fig:figS1-gain}(a)--(c) shows the relative gain in the information $\Delta I_{ee}/I^{Y}_{ee}$ upon recording the achiral channel assuming a known loading, where $\Delta I_{ee}$ is given by Eq.~\eqref{eq:dIee}, as a function of loading and excess for thresholds $a = 1$, $2$ and $5$ respectively. As anticipated by Remark~\ref{rem:symmetry}, the gain is zero at $e = 0$ for all loadings and thresholds, such that near racemic composition the chiral channel carries all of the available information. In contrast, for $a = 1$ at large excess and moderate loading the information gain becomes comparable to the information carried by the chiral channel. The gain is also seen to decay under heavy loading, since the achiral channel adds information by distinguishing empty wells from occupied wells with an unresolved imbalance. Since empty wells occur with probability $p_{00} = e^{-\lS}$, they are however rare at high loadings. 

Figure~\ref{fig:figS1-gain}(d) considers the case when the loading is unknown and is treated as a nuisance parameter. Specifically Figure~\ref{fig:figS1-gain}(d) shows the ratio $\bar I^{X,Y}_{ee}/\bar I^{Y}_{ee}$ of the effective information of the joint readout to that of the chiral readout at $e = 0.05$. 
The ratio exceeds unity by at most about $4\%$ over the loadings shown, so that the achiral channel adds little information about the excess when the loading is unknown.

\section{The complete data bound and information efficiency}
\label{sec:efficiency}

\subsection{An idealised reference experiment}
\label{sec:ideal}

To judge whether the digital assay performs well a benchmark is required. The natural choice is the experiment in which every molecule is interrogated individually and its handedness recorded without error. Such a benchmark, which we refer to as the complete information case, represents the most that any measurement of the sample could reveal about the excess.

\begin{proposition}[Complete data information]
\label{prop:ideal}
Under the Poisson model of Eq.~\eqref{eq:poisson}, the Fisher information carried by the complete molecular configuration $\{N_i^L, N_i^R\}_{i=1}^{\nw}$ about the parameters $(\lS, e)$ is
\begin{align}
    \FIM^{\mathrm{full}}(\lS, e) = \begin{pmatrix} \nw/\lS & 0 \\ 0 & \nw\lS/(1-e^2)\end{pmatrix}.
    \label{eq:Ifull}
\end{align}
The two parameters $(\lS,\ee)$ are orthogonal, and the resulting bound on any unbiased estimator $\hat e$ of the excess,
\begin{align}
    \Var(\hat e) \;\geq\; \frac{1 - e^2}{N}, \qquad N = \nw\lS,
    \label{eq:idealbound}
\end{align}
holds regardless of whether $\lS$ is known.
\end{proposition}

\begin{proof}
The proof proceeds in four steps, establishing the sufficiency of the enantiomer totals, the information contained in those totals, a transformation to the coordinates $(\lS,e)$, and the resulting bound.

\emph{Sufficiency of the totals.} Writing the joint mass of the complete left handed configuration and collecting terms gives
\begin{align}
    P\!\left(\{N_i^L = k_i\}\right)
    = \prod_{i=1}^{\nw}\frac{\lL^{\,k_i}e^{-\lL}}{k_i!}
    = {\lL^{\,n_L}e^{-\nw\lL}}
      \cdot{\prod_{i=1}^{\nw}\frac{1}{k_i!}},
    \label{eq:factorization}
\end{align}
where $n_L = \sum_i k_i$ is the total number of left handed molecules in the aliquot. The mass function separates into a factor depending on the data only through the total $n_L$ and a factor free of the parameter $\lL$, such that the Fisher-Neyman factorisation theorem \cite{Fisher1922-fw} identifies $n_L$ as sufficient for $\lL$. Once the total is known, the particular way the molecules are distributed across wells therefore carries no further information about the concentration. The same argument applies to the right handed enantiomer, for which the total number of right handed molecules, $n_R$, is sufficient for $\lR$.

\emph{Information carried by the totals.} A sufficient statistic carries the whole of the Fisher information, so the complete configuration $\{(N_i^L,N_i^R)\}_{i=1}^{\nw}$ and the pair $(n_L,n_R)$ are equally informative about $(\lL,\lR)$. The totals are independent Poisson variables of means $\nw\lambda_{L,R}$, and a Poisson variable of mean $\nw\lambda$ carries information $\nw/\lambda$ about $\lambda$, whereby
\begin{align}
    \FIM^{\mathrm{full}}(\lL,\lR) = \mathrm{diag}\!\left(\frac{\nw}{\lL},\; \frac{\nw}{\lR}\right).
    \label{eq:IfullLR}
\end{align}

\emph{Transformation to $(\lS,e)$.} The required Jacobian is the product of the two Jacobians already defined in Eqs.~\eqref{eq:JSD}. By the chain rule,
\begin{align}
    \frac{\partial(\lL,\lR)}{\partial(\lS,e)}
    = \mathbf{J}_{SD}\,\mathbf{J}_{Se}
    = \begin{pmatrix} (1+e)/2 & \lS/2 \\ (1-e)/2 & -\lS/2 \end{pmatrix}.
    \label{eq:Jcompose}
\end{align}
Transforming Eq.~\eqref{eq:IfullLR} with Eq.~\eqref{eq:Jcompose}, and substituting $\lL = \lS(1+e)/2$ and $\lR = \lS(1-e)/2$, gives the three independent elements of the Fisher information matrix in the new coordinates as
\begin{align}
    I^{\mathrm{full}}_{SS} &= \frac{(1+e)^2}{4}\frac{\nw}{\lL} + \frac{(1-e)^2}{4}\frac{\nw}{\lR}
    = \frac{\nw(1+e)}{2\lS} + \frac{\nw(1-e)}{2\lS} = \frac{\nw}{\lS},
    \label{eq:IfullSS}\\
    I^{\mathrm{full}}_{ee} &= \frac{\lS^2}{4}\left(\frac{\nw}{\lL} + \frac{\nw}{\lR}\right)
    = \frac{\nw\lS^2}{4}\cdot\frac{\lS}{\lL\lR}
    = \frac{\nw\lS}{1-e^2},
    \label{eq:Ifullee}\\
    I^{\mathrm{full}}_{Se} &= \frac{\nw\lS}{4}\left[\frac{1+e}{\lL} - \frac{1-e}{\lR}\right]= \frac{\nw\lS}{4}\left[\frac{2}{\lS} - \frac{2}{\lS}\right] = 0,
    \label{eq:IfullSe}
\end{align}
where Eq.~\eqref{eq:Ifullee} uses $\lL\lR = \lS^2(1-e^2)/4$ from Eq.~\eqref{eq:zdef}. Collecting the three components gives Eq.~\eqref{eq:Ifull}.

\emph{The resulting bound.} Noting that $I^{\mathrm{full}}_{Se}=0$ (Eq.~\eqref{eq:IfullSe}), it follows that the Schur complement of Eq.~\eqref{eq:crlbnuisance} is equal to $I^{\mathrm{full}}_{ee}$, so the two bounds of Eqs.~\eqref{eq:crlbknown} and \eqref{eq:crlbnuisance} coincide and neither depends on whether $\lS$ is known. Substituting the per well value $I^{\mathrm{full}}_{ee}/\nw$ of Eq.~\eqref{eq:Ifullee} into either bound, with $N = \nw\lS$, gives Eq.~\eqref{eq:idealbound}.
\end{proof}

From Eq.~\eqref{eq:idealbound} we see that recording the handedness of each of $N$ molecules amounts to $N$ Bernoulli trials with success probability $(1+e)/2$, for which the information about the excess is $1/(1-e^2)$ per trial. The bound is the molecular limit for the determination of enantiomeric excess.
Equation~\eqref{eq:idealbound} reflects the randomness in the quantity of material delivered to the assay. The aliquot withdrawn from the stock contains a Poisson number of each enantiomer, so that its realised excess departs from the stock excess by an amount of order $N^{-1/2}$ as measured by the variance of Eq.~\eqref{eq:idealbound}. 

\subsection{Information efficiency}
\label{sec:infoeff}

Let $\mathcal{C} = \{(N_i^L, N_i^R)\}_{i=1}^{\nw}$ denote the complete molecular configuration of the assay, meaning the number of each enantiomer in every well, and let the parameters be $\bs\theta = (\lS, \ee)$. The assay data $\{(X_i,Y_i)\}$ of Eq.~\eqref{eq:XY} is a deterministic function of $\mathcal{C}$, obtained by discarding all of the configuration except the occupancy and the sign of the imbalance in each well. The data processing inequality for Fisher information \cite{zamir1998proof} accordingly gives $\FIM^{\mathrm{assay}}(\bs\theta) \leq\FIM^{\mathrm{full}}(\bs\theta)$, where $\FIM^{\mathrm{assay}} = \nw\FIM$ denotes the information carried by the chiral readout of all $\nw$ wells.  Proposition~\ref{prop:ideal} gives $\FIM^{\mathrm{full}}(\bs\theta)$ by way of the sufficiency of $(n_L,n_R)$ established in Eq.~\eqref{eq:factorization}.
Taking $\lS$ to be unknown throughout, the relevant scalar in each experiment is the effective information of Eq.~\eqref{eq:crlbnuisance}, and the ordering of the matrices gives
\begin{align}
    \bar I_{\ee\ee}^{\,\mathrm{assay}} \;\leq\; \bar I_{\ee\ee}^{\,\mathrm{full}}
    \;=\; \frac{\nw\lS}{1-\ee^2}.
    \label{eq:dataproc}
\end{align}
The equality in Eq.~\eqref{eq:dataproc} holds because the complete data cross term vanishes by Eq.~\eqref{eq:IfullSe}, leaving $\bar I^{\mathrm{full}}_{\ee\ee} = I^{\mathrm{full}}_{\ee\ee}$ as given in Eq.~\eqref{eq:Ifullee}. Equation~\eqref{eq:dataproc} motivates the following definition.

\begin{definition}
The information efficiency of a chiral digital assay is the ratio of the per well effective information for the excess to the per well complete data information,
\begin{align}
    \eta(\lS, e) = \frac{  \bar I_{\ee\ee}^{\,\mathrm{assay}}}{ \bar I^{\mathrm{full}}_{\ee\ee}} =  \frac{\bar I_{ee}}{\lS/(1-e^2)} \;\in\; [0,1],
    \label{eq:effdef}
\end{align}
where $\bar I_{ee}$ is given by Eq.~\eqref{eq:crlbnuisance} and evaluated per well.
\end{definition}

An efficiency approaching unity indicates that the readout preserves essentially all of the information that the molecules carry about the excess, such that reducing the contents of each well to its occupancy and the sign of its imbalance, as in Eqs.~\eqref{eq:XY} and \eqref{eq:Ya}, is close to lossless. Values below unity indicate that this reduction discards part of the information, either because the imbalance in a well lies within the unresolved interval and so yields no signed outcome, or because a signed outcome records the sign of a resolved imbalance whilst discarding its magnitude.

\subsection{Closed form at zero excess}
\label{sec:effclosed}

\begin{proposition}[Efficiency at zero excess]
\label{prop:effclosed}
For a threshold $a \geq 1$, the information efficiency of the chiral readout at $e = 0$ is given in closed form by
\begin{align}
    \eta(\lS, 0) = \frac{\lS\left[P(a-1) + P(a)\right]^2}{1 - p_0},
    \label{eq:effclosed}
\end{align}
in which the mass function and the balanced class probability are evaluated at $\lD = 0$,
\begin{align}
    P(k)\big|_{\lD = 0} = e^{-\lS}I_{|k|}(\lS),
    \qquad
    p_0\big|_{\lD = 0} = e^{-\lS}\left[I_0(\lS) + 2\sum_{k=1}^{a-1}I_k(\lS)\right].
    \label{eq:effclosedP}
\end{align}
\end{proposition}

\begin{proof}
At zero excess the cross information term $I_{Se}$ is zero by Remark~\ref{rem:symmetry}, so that $\bar I_{ee} = I_{ee}$. The two rates then coincide, $\lL = \lR = \lS/2$, such that $z = \lS$ and the prefactor $(\lL/\lR)^{k/2}$ of Eq.~\eqref{eq:skellam} is unity, thus yielding the first relation of Eq.~\eqref{eq:effclosedP}. The second relation of Eq.~\eqref{eq:effclosedP} follows on summation over $|k| < a$. 
Equal rates moreover render the mass function even, whereby $\rho_+ = \rho_- = P(a-1) + P(a)$ and $p_+ = p_- = (1-p_0)/2$, such that Proposition~\ref{prop:Iee} gives $I_{ee} = \lS^2 I_{DD}$ with
\begin{align}
    I_{DD} = \frac{\left[P(a-1)+P(a)\right]^2}{1-p_0}.
    \label{eq:IDDzero}
\end{align} Division by the complete data value of Eq.~\eqref{eq:effdef} at $e = 0$, i.e., by $\lS$, yields Eq.~\eqref{eq:effclosed}.
\end{proof}

\noindent At $a = 1$ the balanced class reduces to the single outcome $D_i = 0$, so that $P(0) = p_0$ and $P(1) = \alpha$ by Eqs.~\eqref{eq:alphabeta} and \eqref{eq:skellam}, and Eq.~\eqref{eq:effclosed} becomes
\begin{align}
    \eta(\lS, 0) = \frac{\lS\left[p_0 + \alpha\right]^2}{1 - p_0},
    \qquad p_0 = e^{-\lS}I_0(\lS),\quad \alpha = e^{-\lS}I_1(\lS).
    \label{eq:effclosed1}
\end{align}

\subsection{Limiting forms of the efficiency}
\label{sec:efflimits}
\paragraph{Light loading.} At small loading the information matrix of the chiral readout becomes diagonal in the two rates $(\lL,\lR)$. As we show in Section~\ref{sec:FIsmall}, the Fisher information matrix per well for $\lS \to 0$ is
\begin{align}
    \FIM^{Y}(\lL,\lR) \to \begin{pmatrix} A & 0\\ 0 & B\end{pmatrix},
    \qquad
    A = \frac{a\,\lL^{\,a-2}}{(a-1)!},
    \qquad
    B = \frac{a\,\lR^{\,a-2}}{(a-1)!},
    \label{eq:ABdef}
\end{align}
for a readout of threshold $a$. Composing the Jacobians of Eqs.~\eqref{eq:JSD} and \eqref{eq:Ktrans} transforms the two rates $(\lL,\lR)$ directly to the total rate and excess $(\lS,\ee)$. We have
\begin{align}
    \mathbf{J}_{SD}\mathbf{J}_{Se} = \frac{\partial(\lL,\lR)}{\partial(\lS,\ee)}
    = \frac{1}{2}\begin{pmatrix} 1+\ee & \lS\\ 1-\ee & -\lS\end{pmatrix},
    \label{eq:Jcomp}
\end{align}
whereby the transformation $\FIM(\lS,\ee) = \left(\mathbf{J}_{SD}\mathbf{J}_{Se}\right)^{T}\FIM^{Y}(\lL,\lR)\left(\mathbf{J}_{SD}\mathbf{J}_{Se}\right)$ applied to Eq.~\eqref{eq:ABdef} gives 
\begin{align}
    I_{ee} = \frac{\lS^2}{4}\left(A + B\right),
    \quad
    I_{S\ee} = \frac{\lS}{4}\left[A(1+\ee) - B(1-\ee)\right],
    \quad
    \tilde I_{SS} = \frac{1}{4}\left[A(1+\ee)^2 + B(1-\ee)^2\right].
    \label{eq:IcompA}
\end{align}
Substitution of Eq.~\eqref{eq:IcompA} into the Schur complement of Eq.~\eqref{eq:crlbnuisance} gives
\begin{align}
    \bar I_{ee} = \frac{\lS^2}{4}\left[\left(A+B\right)
    - \frac{\left[A(1+\ee) - B(1-\ee)\right]^2}{A(1+\ee)^2 + B(1-\ee)^2}\right],
\end{align}
which reduces to
\begin{align}
    \bar I_{ee} = \frac{\lS^2 A B}{A(1+\ee)^2 + B(1-\ee)^2}.
    \label{eq:IbarA}
\end{align}
Substituting $\lambda_{L,R} = \lS(1\pm\ee)/2$ into Eq.~\eqref{eq:ABdef}, inserting the resulting entries in Eq.~\eqref{eq:IbarA} and dividing by the reference value $\lS/(1-\ee^2)$ of Eq.~\eqref{eq:effdef} gives the efficiency of the dilute assay at arbitrary threshold and arbitrary excess as
\begin{align}
    \eta(\lS,\ee) \to \frac{a\,2^{2-a}}{(a-1)!}\;\lS^{\,a-1}\;
    \frac{\left(1-\ee^2\right)^{a-1}}{(1+\ee)^{a} + (1-\ee)^{a}}
    \qquad (\lS \to 0).
    \label{eq:effdiluteA}
\end{align}

For $a\geq 2$ the entries of the information matrix in Eq.~\eqref{eq:ABdef} remain bounded as the loading drops. Specifically, the diagonal entries are constant with value $2$ for $a=2$, and are zero for $a\geq3$ and $\lS \rightarrow 0$. 
Setting $a=1$, however, gives $A = \lL^{-1}$ and $B = \lR^{-1}$, such that both entries diverge as the loading tends to zero. Each of the two contributions to the cross component of Eq.~\eqref{eq:IcompA} thus equals $2/\lS$, and the component is zero identically, i.e.,
\begin{align}
    I_{S\ee} = \frac{\lS}{4}\left[\frac{1+\ee}{\lL} - \frac{1-\ee}{\lR}\right]
    = \frac{\lS}{4}\left[\frac{2}{\lS} - \frac{2}{\lS}\right] = 0.
    \label{eq:ISezero}
\end{align}
The total rate $\lS$ and the excess $\ee$ are therefore asymptotically orthogonal, as they are in the reference experiment of Proposition~\ref{prop:ideal}. The same substitution reduces the numerator of Eq.~\eqref{eq:IbarA} to $\lS^2AB = 4/(1-\ee^2)$ and its denominator to $A(1+\ee)^2 + B(1-\ee)^2 = 4/\lS$, giving
\begin{align}
    \bar I_{ee} \to \frac{\lS}{1-\ee^2},
    \qquad
    \eta(\lS, \ee) \to 1 \qquad (\lS \to 0),
    \label{eq:efflimit}
\end{align}
for every value of the excess. The chiral digital assay is therefore asymptotically lossless in the dilute limit, attaining the molecular shot noise bound of Eq.~\eqref{eq:idealbound}. This efficiency  can be understood simply, since under light loading almost every occupied well holds exactly one molecule. Moreover, readout of Eq.~\eqref{eq:XY} resolves an imbalance of one molecule, so each occupied well reports the handedness of its single occupant without error and the assay reproduces the reference experiment of Proposition~\ref{prop:ideal}.

At zero excess Eq.~\eqref{eq:effdiluteA} reduces to
\begin{align}
    \eta(\lS, 0) \to \frac{a\,2^{1-a}}{(a-1)!}\,\lS^{a-1}.
    \label{eq:effsmallA}
\end{align}
The result can also be independently verified using $I_k(\lS) = (\lS/2)^k\left[1+O(\lS^2)\right]/k!$ for small $\lS$ to evaluate the numerator and denominator of Eq.~\eqref{eq:effclosed}. Specifically $P(a-1)+P(a) = (\lS/2)^{a-1}[1+O(\lS)]/(a-1)!$ and $1 - p_0 = 2(\lS/2)^{a}[1+O(\lS)]/a!$ to leading order, which together give Eq.~\eqref{eq:effsmallA}. This approach, moreover, allows the expansion to be found easily to higher order at $a=1$. Using the expansions 
\begin{align}
I_0(\lS) &= 1 + \lS^2/4 + O(\lS^4),\\
I_1(\lS) &= \lS/2 + \lS^3/16 + O(\lS^5),\\
e^{-\lS} &= 1 - \lS + \lS^2/2 - \lS^3/6 + O(\lS^4).
\end{align}
gives 
\begin{align}
    p_0 = 1 - \lS + \tfrac{3}{4}\lS^2 - \tfrac{5}{12}\lS^3 + O(\lS^4),
    \qquad
    \alpha = \tfrac{1}{2}\lS - \tfrac{1}{2}\lS^2 + \tfrac{5}{16}\lS^3 + O(\lS^4),
\end{align}
whereby $p_0 + \alpha = 1 - \tfrac{1}{2}\lS + \tfrac{1}{4}\lS^2 + O(\lS^3)$ and $(p_0+\alpha)^2 = 1 - \lS + \tfrac{3}{4}\lS^2 + O(\lS^3)$. Combining with $1 - p_0 = \lS(1 - \tfrac{3}{4}\lS + \tfrac{5}{12}\lS^2 + O(\lS^3))$ and expanding the quotient finally yields
\begin{align}
    \eta(\lS, 0) = 1 - \frac{\lS}{4} + \frac{7\lS^2}{48} + O(\lS^3).
    \label{eq:effsmall}
\end{align}
Operation at $a=1$ in the dilute regime is costly in terms of the required partitions. Attaining $\eta$ close to unity requires $\lS\to0$, and with $\nw = N/\lS$ an efficiency of $0.995$ at $\ee\to0$ demands $\lS = 0.02$ and hence fifty wells for every molecule interrogated, whilst $0.976$ demands ten. At the more practical loading $\lS=2$ the efficiency has fallen to $0.793$.

\paragraph{Heavy loading.} For heavy loading an approximate form of the information efficiency can be found in the case of zero excess. We thus consider Eq.~\eqref{eq:effclosed}. Under heavy loading the modified Bessel functions appearing in the Skellam probability distribution admit the uniform asymptotic expansion \cite{AbramowitzandStegun}
\begin{align}
    I_\nu(\lS) \sim \frac{e^{\lS}}{\sqrt{2\pi\lS}}\left[1 - \frac{4\nu^2-1}{8\lS}\right],
    \qquad \lS \gg \nu^2,
    \label{eq:besselheavy}
\end{align}
whose leading term is common for all orders $\nu$. Each value of the mass function entering Eq.~\eqref{eq:effclosedP} therefore contributes an equal amount, i.e., $(2\pi\lS)^{-1/2}$. The numerator of Eq.~\eqref{eq:effclosed} is a sum of two such values, whilst $p_0$ contains a sum of $2a-1$ such probabilities, one for $k=0$ and a pair for each $1 \leq k \leq a-1$. It therefore follows that
\begin{align}
    P(a-1) + P(a) \sim \frac{2}{\sqrt{2\pi\lS}}\left[1 + O\!\left(\frac{a^2}{\lS}\right)\right],
    \qquad
    p_0 \sim \frac{2a-1}{\sqrt{2\pi\lS}}.
\end{align}
Each factor decays as $\lS^{-1/2}$, so the combined probability of the two signed classes, $1-p_0$, tends to unity, and Eq.~\eqref{eq:effclosed} reduces to
\begin{align}
    \eta(\lS, 0) \sim \frac{\lS}{1-p_0}\cdot\frac{4}{2\pi\lS}
    = \frac{2}{\pi}\left[1 - \frac{2a-1}{\sqrt{2\pi\lS}}\right]^{-1}
    = \frac{2}{\pi}\left[1 + \frac{2a-1}{\sqrt{2\pi\lS}} + O\!\left(\frac{a^2}{\lS}\right)\right],
    \label{eq:efflarge}
\end{align}
which tends to $2/\pi \approx 0.6366$ as the loading grows without bound. The limit is independent of the threshold, which enters only the rate of approach. Raising $a$ transfers outcomes of small imbalance from the signed classes to the balanced class, and those outcomes are the least diagnostic of the excess, so their removal raises the efficiency at order $\lS^{-1/2}$. 

\section{The dilute limit}
\label{sec:dilute}

A dilute assay is one whose loading is small, $\lS \ll 1$, so that most wells are empty and an occupied well holds a single molecule with probability approaching unity. This section develops the assay in that regime, establishing first the form taken by the outcome probabilities, then the Fisher information they carry, and finally a pair of closed-form estimators of the excess together with their bias.

\subsection{The dilute approximation}
\label{sec:validity}

The chiral channel of Eq.~\eqref{eq:Ya} responds to the imbalance of enantiomers in a given well. Observing a value $D_i = k > 0$ requires at least $k$ left handed molecules, the smallest such configuration holding exactly $k$ of them and none of the opposite hand. A right handed molecule can be present only if a further left handed one accompanies it, so the remaining configurations are reached from the $N_i^L = k$ case by adding balanced pairs. Writing $m$ for the number of right handed molecules and $m+k$ for the number of left handed ones, the convolution from which Eq.~\eqref{eq:skellam} was obtained reads
\begin{align}
    P(k) = e^{-\lS}\sum_{m\geq0}\frac{\lL^{\,m+k}\lR^{\,m}}{m!\,(m+k)!}
    = e^{-\lS}\,\frac{\lL^{\,k}}{k!}\left[1 + \frac{\lL\lR}{k+1} + O\!\left((\lL\lR)^2\right)\right].
    \label{eq:Pmseries}
\end{align}
An analogous expression for $P(-k)$ follows by interchange of the two rates. Each added particle pair introduces an additional factor $\lL\lR/\left[m(m+k)\right]$. This factor is small, and the pairs may accordingly be neglected, whenever $\lL\lR = z^2/4 \ll 1$ where $z$ is the Bessel argument of Eq.~\eqref{eq:zdef}. Note that this condition can be satisfied in both the dilute regime or in the approximately enantiopure regime.

A detection threshold of $a$ registers $Y_i^{(a)} = \pm 1$ if $\pm D_i \geq a$, so that $p_\pm = \sum_{k\geq a}P(\pm k)$. Summing the approximate expression for $P(\pm k)$ over this range gives
\begin{align}
    p_\pm = \sum_{k\geq a}P(\pm k) = e^{-\lS}\sum_{k\geq a}\frac{\lambda_{L,R}^{\,k}}{k!}
    \label{eq:ppmclosed}
\end{align}
in which $\lambda_{L,R}$ denotes $\lL$ for the positive class and $\lR$ for the negative. Expanding the sum gives
\begin{align}
    p_\pm = e^{-\lS}\,\frac{\lambda_{L,R}^{\,a}}{a!}
    \left[1 + \frac{\lambda_{L,R}}{a+1} + O(\lambda_{L,R}^2)\right]
    = \frac{\lambda_{L,R}^{\,a}}{a!}\left[1 + O(\lambda_{L,R})\right],
    \label{eq:pexact2}
\end{align}
together with $p_0 = 1 - p_+ - p_-$. The first of the two forms represents the probability of the minimal $k=a$ configuration. Taking the positive class as an example, a well holds $a$ left handed molecules with Poisson probability $e^{-\lL}\lL^{\,a}/a!$ and no right handed molecule with probability $e^{-\lR}$. These two Poisson factors combine to give the prefactor of Eq.~\eqref{eq:pexact2}, $e^{-\lS}\lL^{\,a}/a!$. The second equality follows upon expanding this exponential in $\lS$ by assuming the dilute limit $\lS \ll 1$.

\subsection{Fisher information at small loading}
\label{sec:FIsmall}

At leading order in the loading, $\lS$, the exact derivatives of Proposition~\ref{prop:derivsA} inherit the forms $P(k) \to \lL^{\,k}/k!$ and $P(-k) \to \lR^{\,k}/k!$ of Eq.~\eqref{eq:Pmseries}, such that
\begin{align}
    \frac{\partial p_+}{\partial \lL} \to \frac{\lL^{\,a-1}}{(a-1)!},\quad
    \frac{\partial p_+}{\partial \lR} \to -\frac{\lL^{\,a}}{a!},\quad
    \frac{\partial p_-}{\partial \lL} \to -\frac{\lR^{\,a}}{a!},\quad
    \frac{\partial p_-}{\partial \lR} \to \frac{\lR^{\,a-1}}{(a-1)!},
    \label{eq:dsmallA}
\end{align}
whilst $p_\pm \to \lambda_{L,R}^{\,a}/a!$ by Eq.~\eqref{eq:pexact2} and $p_0 \to 1$.  Eq.~\eqref{eq:FIgeneral} then gives
\begin{align}
    I^{Y}_{LL} \to \frac{a\,\lL^{\,a-2}}{(a-1)!}, \qquad
    I^{Y}_{RR} \to \frac{a\,\lR^{\,a-2}}{(a-1)!}, \qquad
    I^{Y}_{LR} \to -\frac{\lL^{\,a-1} + \lR^{\,a-1}}{(a-1)!} + \frac{\left(\lL\lR\right)^{a-1}}{\left[(a-1)!\right]^2},
    \label{eq:FIsmallLR}
\end{align}
the three contributions to $I^{Y}_{LR}$ arising from the positive class, the negative class and the balanced class in turn. Setting $a=1$ yields $I^{Y}_{LL} \to \lL^{-1}$, $I^{Y}_{RR} \to \lR^{-1}$ and $I^{Y}_{LR} \to -1-1+1 = -1$.

Noting that for all $a$, the off-diagonal elements of Eq.~\eqref{eq:FIsmallLR} scale with $\lL^{a-1}$ and $\lR^{a-1}$, whilst the diagonal elements scale with $\lL^{a-2}$ and $\lR^{a-2}$, such that for small loading the off-diagonal elements are negligible. Consequently, the leading order Fisher information matrix takes the diagonal form
\begin{align}
    \FIM^{Y}(\lL,\lR) \to \begin{pmatrix} A & 0\\ 0 & B\end{pmatrix},
    \qquad
    A = \frac{a\,\lL^{\,a-2}}{(a-1)!},
    \qquad
    B = \frac{a\,\lR^{\,a-2}}{(a-1)!}.
    \label{eq:FIsmallA}
\end{align}
Transforming Eq.~\eqref{eq:FIsmallA} with the Jacobian of Eq.~\eqref{eq:JSD} gives the per well matrix in sum and difference coordinates,
\begin{align}
    \FIM^{Y}(\lS,\lD) \to \frac{1}{4}\begin{pmatrix}
        A + B & A - B\\
        A - B & A + B
    \end{pmatrix}.
    \label{eq:FIsmallSD}
\end{align}
For $a = 1$, the off-diagonal elements of Eq.~\eqref{eq:FIsmallSD} are negative for positive excess since $\lL > \lR$ implies $\lL^{-1} < \lR^{-1}$. In contrast, at $a = 2$ the off-diagonal elements are zero to leading order, whilst for $a \geq 3$ they are positive for positive excess.

\subsection{Closed-form maximum likelihood estimators from chiral channel measurements}
\label{sec:simpleY}

Adopting the dilute forms $p_\pm = \lambda_{L,R}^{\,a}/a!$ of Eq.~\eqref{eq:pexact2} and $p_0 = 1 - p_+ - p_-$, and writing $N_-$, $N_0$ and $N_+$ for the numbers of wells returning $Y^{(a)} = -1$, $0$ and $+1$ respectively, the log-likelihood of the full data set is
\begin{align}
    \ell = a N_+ \ln\lL + a N_- \ln\lR + N_0\ln p_0 - (N_+ + N_-)\ln a!.
\end{align}
Differentiating with respect to $\lL$, using $\partial p_0/\partial\lL = -a p_+/\lL$ from the same forms and equating to zero, gives
\begin{align}
    \frac{aN_+}{\lL} - \frac{N_0}{p_0}\,\frac{a p_+}{\lL} = 0
    \qquad\Longrightarrow\qquad
    \frac{N_+}{p_+} = \frac{N_0}{p_0}.
\end{align}
Differentiation of $\ell$ with respect to $\lR$ similarly gives $N_-/p_- = N_0/p_0$. The two relations express each signed count through the balanced one, $N_\pm = p_\pm N_0/p_0$, so that summing the three counts and using $p_-+p_0+p_+ = 1$ gives
\begin{align}
    \nw = N_- + N_0 + N_+ = \frac{N_0}{p_0}\left(p_- + p_0 + p_+\right) = \frac{N_0}{p_0},
\end{align}
whence $N_\pm/p_\pm = \nw$ exactly. Inverting $p_\pm = \lambda_{L,R}^{\,a}/a!$, the maximum likelihood estimators are accordingly
\begin{align}
    \hlL = \left(\frac{a!\,N_+}{\nw}\right)^{1/a}, \quad
    \hlR = \left(\frac{a!\,N_-}{\nw}\right)^{1/a}, \quad
    \hlS = \hlL + \hlR, \quad
    \hlD = \hlL - \hlR,
    \label{eq:simpleY}
\end{align}
and the induced estimator of the excess is
\begin{align}
    \hat e = \frac{N_+^{1/a} - N_-^{1/a}}{N_+^{1/a} + N_-^{1/a}}.
    \label{eq:ehatY}
\end{align}
Equations~\eqref{eq:simpleY} and \eqref{eq:ehatY} are themselves maximum likelihood estimators, by virtue of the invariance properties of maximum likelihood estimation \cite{casella2002statistical}. At $a=1$ the dilute forms reduce to $p_\pm = \lambda_{L,R}$ and $p_0 = 1-\lS$, the estimators of Eq.~\eqref{eq:simpleY} to $\hat\lambda_{L,R} = N_\pm/\nw$, and Eq.~\eqref{eq:ehatY} to the plain count asymmetry, i.e., $\hat e=(N_+-N_-)/(N_++N_-)$.

\subsection{Closed-form estimators from measurements of both channels}
\label{sec:simpleXY}

Measuring the achiral channel alongside the chiral one splits the balanced class of Section~\ref{sec:simpleY} into empty wells and occupied wells whose imbalance is not resolved, giving the four outcomes of Eq.~\eqref{eq:joint}. The empty outcome occurs with probability $p_{00} = e^{-\lS}$ exactly and the signed classes have the probabilities $p_{1\pm} = e^{-\lS}\lambda_{L,R}^{\,a}/a!$ as given in Eq.~\eqref{eq:pexact2}. The remaining outcome probability follows by subtraction, specifically
\begin{align}
    p_{10} = \sum_{|k|<a} P(k) - e^{-\lS}
    = e^{-\lS}\left[\lL\lR + \sum_{k=1}^{a-1}\frac{\lL^{\,k}+\lR^{\,k}}{k!}\right] + O(\lambda^{3}).
    \label{eq:p10dilute}
\end{align}

Using the achiral readout, $X_i$, allows a simple closed-form estimator of the total rate. Measured in isolation, $X_i$ is a Bernoulli variable taking the value $0$ with probability $p_{00} = e^{-\lS}$ and the value $1$ otherwise, for which the maximum likelihood estimator of the total rate is the standard digital assay estimator \cite{vogelstein1999digital},
\begin{align}
    \hlS = -\ln\left(\frac{N_{00}}{\nw}\right).
    \label{eq:lShatX}
\end{align}
The estimator of Eq.~\eqref{eq:lShatX} is applicable regardless of the loading, in that $p_{00} = e^{-\lS}$ involves no approximation. It is worth noting that it makes no use of the chiral channel.

Estimating the enantiomer concentrations, or equivalently $(\lL,\lR)$, jointly from all the possible outcomes of Eq.~\eqref{eq:joint} requires the full likelihood. It is convenient to write the bracket of Eq.~\eqref{eq:p10dilute} as
\begin{align}
    W(\lL,\lR) = \lL\lR + \sum_{k=1}^{a-1}\frac{\lL^{\,k}+\lR^{\,k}}{k!},
    \qquad
    p_{10} = e^{-\lS}W.
    \label{eq:Wdef}
\end{align}

Letting $N_{00}$, $N_{10}$ and $N_{1\pm}$ denote the counts of the four possible outcomes, the associated log-likelihood is $\ell = N_{00}\ln p_{00} + N_{10}\ln p_{10} + N_{1+}\ln p_{1+} + N_{1-}\ln p_{1-}$. Since each probability carries a factor of $e^{-\lambda_S}$ and the sum of the counts of the four possible outcomes is $n_w$, $\ell$ is given by
\begin{align}
    \ell = -\nw\lS + N_{10}\ln W
    + a N_{1+}\ln\lL + a N_{1-}\ln\lR - \left(N_{1+}+N_{1-}\right)\ln a!,
    \label{eq:lXYgeneral}
\end{align}
where the empty class contributes through only the first term. Differentiating with respect to the two rates, and using $\partial\lS/\partial\lambda_{L,R} = 1$, gives the likelihood equations
\begin{align}
    -\nw + \frac{N_{10}}{W}\frac{\partial W}{\partial \lL} + \frac{a N_{1+}}{\lL} = 0,
    \qquad
    -\nw + \frac{N_{10}}{W}\frac{\partial W}{\partial \lR} + \frac{a N_{1-}}{\lR} = 0.
    \label{eq:scoreXY}
\end{align}
For $a>1$ these equations do not admit a closed-form solution and must be solved numerically. At $a=1$ however analytic progress can be made. Differentiating Eq.~\eqref{eq:Wdef} with respect to $\lL$ gives
\begin{align}
    \frac{\partial W}{\partial \lL} = \lR + \sum_{k=0}^{a-2}\frac{\lL^{\,k}}{k!},
\end{align}
(with a similar expression for $\partial W/\partial \lR$), where the sum term disappears for $a=1$. In this case
$W = \lL\lR$ and $W^{-1}\partial W/\partial\lL = 1/\lL$, whereby Eqs.~\eqref{eq:scoreXY} reduces to
\begin{align}
    -\nw + \frac{N_{10} + N_{1+}}{\lL} = 0,
    \qquad
    -\nw + \frac{N_{10} + N_{1-}}{\lR} = 0,
\end{align}
with solutions $\hlL = (N_{10}+N_{1+})/\nw$ and $\hlR = (N_{10}+N_{1-})/\nw$. The induced estimators are thus
\begin{align}
    \hlS = \frac{2N_{10} + N_{1+} + N_{1-}}{\nw},
    \qquad
    \hlD = \frac{N_{1+} - N_{1-}}{\nw},
    \qquad
    \hat e = \frac{N_{1+} - N_{1-}}{2N_{10} + N_{1+} + N_{1-}}.
    \label{eq:ehatXY}
\end{align}
The factor of two multiplying $N_{10}$ in $\hlS$ reflects the fact that a balanced occupied well contains at least one molecule of each enantiomer, and so contributes two to the total count. 

\subsection{Asymptotic bias of the closed-form estimators}
\label{sec:bias}

Maximum likelihood estimation of a correctly specified model is consistent under mild regularity conditions, so that any bias vanishes as the sample grows. The estimators of Sections~\ref{sec:simpleY} and \ref{sec:simpleXY} however forego that guarantee, in that they maximise the likelihood of the dilute approximation rather than of the exact Skellam law of Eq.~\eqref{eq:skellam}. We now consider the bias introduced on our estimates of the enantiomeric excess by the dilute approximation.

The two estimators of the excess, $\hat e_Y$ of Eq.~\eqref{eq:ehatY} and $\hat e_{X,Y}$ of Eq.~\eqref{eq:ehatXY}, depend on the counts only through their ratios, so each may be written in terms of the sample frequencies $N_c/\nw$. Each count is a sum of $\nw$ independent indicator variables, so the strong law of large numbers gives $N_c/\nw \to p_c$ almost surely. Each estimator is moreover a ratio of continuous functions of these frequencies, and so is continuous at any point at which the denominator of the ratio is non-zero.  On replacing each frequency $N_c/\nw$ by the corresponding probability $p_c$, the denominators become $p_+^{1/a} + p_-^{1/a}$ for $\hat e_Y$ and $2p_{10} + p_+ + p_-$ for $\hat e_{X,Y}$, which are positive for any $\lS > 0$, since $p_\pm > 0$. Almost sure convergence is preserved under any mapping that is continuous at this limit point \cite{vanderVaart1998}, so that $\hat e_Y$ and $\hat e_{X,Y}$ each converge almost surely to the value obtained upon replacing every frequency $N_c/\nw$ by the corresponding probability $p_c$. Evaluating the two limits gives the asymptotic bias of each estimator, defined as the difference between the almost sure limit of the estimator and the true excess,
\begin{align}
b(\ee) = \lim_{\nw\to\infty}\hat\ee - \ee,
\label{eq:biasdef}
\end{align}
where $\hat\ee$ stands for either $\hat\ee_Y$ or $\hat\ee_{X,Y}$.

\begin{proposition}[Leading bias]
\label{prop:bias}
As $\nw\to\infty$ the closed-form estimator of Eq.~\eqref{eq:ehatY} converges, for every threshold $a \geq 1$, to
\begin{align}
    \hat e_{Y} \to e\left[1 + \frac{\lS(1-e^2)}{2a(a+1)}\right] + O(\lS^2),
    \label{eq:biasY}
\end{align}
whilst the joint-readout estimator of Eq.~\eqref{eq:ehatXY}, defined only at $a=1$, converges to
\begin{align}
    \hat e_{X,Y} \to e\left[1 - \frac{\lS(1-e^2)}{4}\right] + O(\lS^2).
    \label{eq:bias}
\end{align}
At $a=1$ the leading biases of Eqs.~\eqref{eq:biasY} and \eqref{eq:bias} are accordingly opposite in sign and have equal magnitude of $\lS(1-e^2)/4 = \lL\lR/\lS$.
\end{proposition}

\begin{proof}
For estimation based on only the chiral channel, the limit of $\hat{e}_Y$ established above is $\left(p_+^{1/a}-p_-^{1/a}\right)/\left(p_+^{1/a}+p_-^{1/a}\right)$. From Eq.~\eqref{eq:pexact2}, we have after multiplication by $a!$,
\begin{align}
    a!\,p_\pm = \lambda_{L,R}^{\,a}\,e^{-\lS}\left[1 + \frac{\lambda_{L,R}}{a+1}\right] + O(\lambda^{a+2}).
\end{align}
Raising to the power $1/a$, and expanding the bracket gives
\begin{align}
    \left(a!\,p_\pm\right)^{1/a}
    = e^{-\lS/a}\,\lambda_{L,R}\left[1 + \frac{\lambda_{L,R}}{a(a+1)}\right] + O(\lambda^3).
\end{align}
The identities $\lL^2 - \lR^2 = \lS\lD$ and $\lL^2 + \lR^2 = \lS^2(1+e^2)/2$ then give
\begin{align}
    \left(a!\,p_+\right)^{1/a} - \left(a!\,p_-\right)^{1/a}
    &= e^{-\lS/a}\,\lD\left[1 + \frac{\lS}{a(a+1)}\right] + O(\lambda^3),\label{eq:expandD}\\
    \left(a!\,p_+\right)^{1/a} + \left(a!\,p_-\right)^{1/a}
    &= e^{-\lS/a}\,\lS\left[1 + \frac{\lS(1+e^2)}{2a(a+1)}\right] + O(\lambda^3). \label{eq:expandS}
\end{align}
The estimator can be found from the ratio of these expressions whereby the  $(a!)^{1/a}$ and $e^{-\lS/a}$ factors cancel. The brackets combine differently. Writing the bracketed terms as $1+A$ and $1+B$, the ratio reads
\begin{align}
    \hat e_Y \to \frac{\lD}{\lS}\cdot\frac{1+A}{1+B} = \ee\left[1 + A - B\right] + O(\lS^2),
    \label{eq:ABratio}
\end{align}
to first order in $\lS$. Evaluating $A-B$,
\begin{align}
    \hat e_Y \to e\left[1 + \frac{\lS}{a(a+1)} - \frac{\lS(1+e^2)}{2a(a+1)}\right] + O(\lS^2)
    = e\left[1 + \frac{\lS(1-e^2)}{2a(a+1)}\right] + O(\lS^2),
\end{align}
which is Eq.~\eqref{eq:biasY}. For the joint readout, at $a=1$, the denominator of Eq.~\eqref{eq:ehatXY} converges to $p_++p_-+2(p_0 - e^{-\lS})$, which simplifies using $p_++p_- = 1-p_0$ to the compact form $1 + p_0 - 2e^{-\lS}$. Expanding gives
\begin{align}
    1 + p_0 - 2e^{-\lS} = \left(1 - e^{-\lS}\right) + e^{-\lS}\left[I_0(z) - 1\right]
    = \lS\left[1 - \frac{\lS(1+e^2)}{4}\right] + O(\lS^3),
\end{align}
where $1-e^{-\lS} = \lS - \lS^2/2$ and $e^{-\lS}z^2/4 = \lS^2(1-e^2)/4$ to the order retained. The numerator converges to $p_+ - p_- = \lD[1-\lS/2] + O(\lambda^3)$. Forming the ratio then gives Eq.~\eqref{eq:bias}.
\end{proof}

For small chiral excess, Eq.~\eqref{eq:biasY} predicts a positive bias, i.e., the estimate of the excess is systematically too large. Conversely, Eq.~\eqref{eq:bias} predicts a negative bias, such that the excess is underestimated. Both biases however drop to zero as $|e| \to 1$. 

\begin{figure}[t!]
    \centering
    \includegraphics[width=1\linewidth]{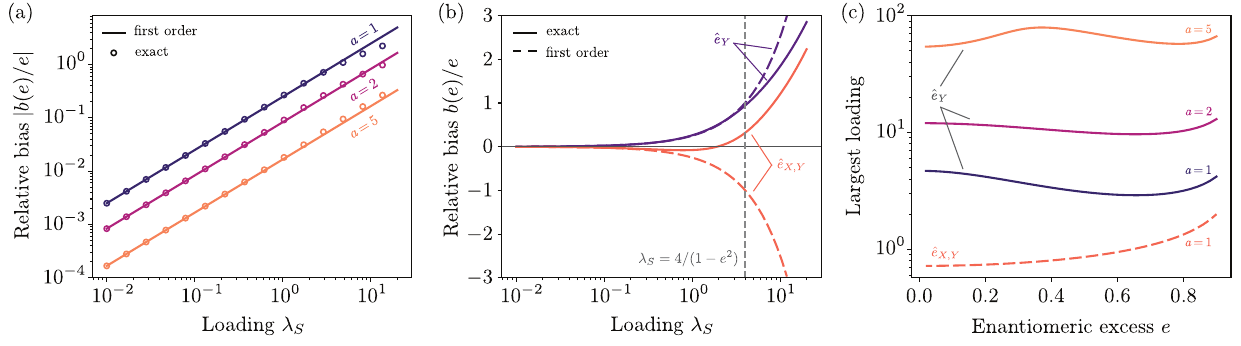}
    \caption{Validity of the first-order bias expressions. All results use infinite-well limits obtained by replacing observed frequencies with their exact Skellam probabilities. (a) Relative bias of the chiral-readout estimator at \(e=0.05\), comparing exact values (open circles) with Eq.~\eqref{eq:biasY} (solid lines) at \(a=1,2,5\). (b) Exact relative biases (solid lines) of the chiral (purple) and joint (orange) closed-form estimators at \(a=1\) and \(e=0.05\), with their first-order expressions (dashed). (c) Largest loading up to which the relative bias predicted by Eq.~\eqref{eq:biasY} (solid) or \eqref{eq:bias} (dashed) lies within 0.1 of the exact relative bias, as a function of the chiral excess.}
    \label{fig:figS2-firstorder}
\end{figure}
Figure~\ref{fig:figS2-firstorder} compares the relative bias $b(e)/e$ predicted by Eq.~\eqref{eq:biasY} or \eqref{eq:bias} with the exact relative bias, obtained by evaluating the almost sure limit of each estimator under the Skellam law of Eq.~\eqref{eq:skellam}. In Figure~\ref{fig:figS2-firstorder}(a), we consider an excess of $e = 0.05$. The exact relative bias (circular markers) of $\hat e_Y$ agrees well with Eq.~\eqref{eq:biasY} (solid curves) for each threshold shown, growing in proportion to the loading and falling with the threshold as $1/[a(a+1)]$. At heavier loading differences however begin to emerge between the exact and first order values. Figure~\ref{fig:figS2-firstorder}(b) compares the exact and first-order relative biases for the two estimators $\hat e_{Y}$ and $\hat e_{X,Y}$ at $a = 1$ and $e = 0.05$. For $\hat e_{X,Y}$ the relative bias is negative at light loading, as predicted by Eq.~\eqref{eq:bias}, whereas above $\lS \approx 2$ it becomes positive, such that the estimator overestimates the excess. Equation~\eqref{eq:bias} instead predicts a relative bias that falls linearly with the loading and reaches $-1$ at $\lS = 4/(1-e^2)$, as indicated by the dashed vertical line, where the predicted bias cancels the excess, so that $\hat e_{X,Y}$ would converge to zero. Beyond this loading Eq.~\eqref{eq:bias} predicts a relative bias below $-1$, so that $\hat e_{X,Y}$ would converge to a value of the wrong sign. The equal magnitude and opposite signed leading biases of Proposition~\ref{prop:bias} accordingly hold only over a limited range of loading, whereby the true biases do not cancel at arbitrary loadings. Figure~\ref{fig:figS2-firstorder}(c) gives the largest loading up to which the relative bias predicted by each first-order expression lies within 0.1 of its exact value, plotted as a function of the excess. At trace excess, Eq.~\eqref{eq:biasY} meets this criterion up to loadings of approximately 4.7, 12.0 and 54.3 for $a = 1$, 2 and 5 respectively, whereas Eq.~\eqref{eq:bias} fails it for $\lS \gtrsim 0.72$. For $e \le 0.2$ the limits depicted in Figure~\ref{fig:figS2-firstorder}(c) are within 18\% of the loading at which the predicted relative bias, $B = \lS(1-e^2)/[2a(a+1)]$, reaches unity, such that $B \lesssim 1$ can be used to quantify the working range for Eq.~\eqref{eq:biasY} which lies well beyond the dilute regime.

For completeness, we note that the rate estimators $\hlS$ and $\hlD$ of Eq.~\eqref{eq:simpleY} have larger relative biases than the excess. Specifically, the expansions of Eqs.~\eqref{eq:expandD} and \eqref{eq:expandS}, used in the proof of Proposition~\ref{prop:bias}, give
\begin{equation}
\begin{aligned}
    \frac{\lim_{\nw\to\infty}\hlS - \lS}{\lS} &= -\frac{\lS\left[2(a+1) - (1+e^2)\right]}{2a(a+1)} + O(\lS^2),\\
    \frac{\lim_{\nw\to\infty}\hlD - \lD}{\lD} &= -\frac{\lS}{a+1} + O(\lS^2),
\end{aligned}
\label{eq:biasSD}
\end{equation}
when using just the chiral channel. At $a=1$ Eqs.~\eqref{eq:biasSD} give relative biases of $-\lS(3-e^2)/4$ and $-\lS/2$ respectively.

\begin{figure}[t]
    \centering
    \includegraphics[width=1\linewidth]{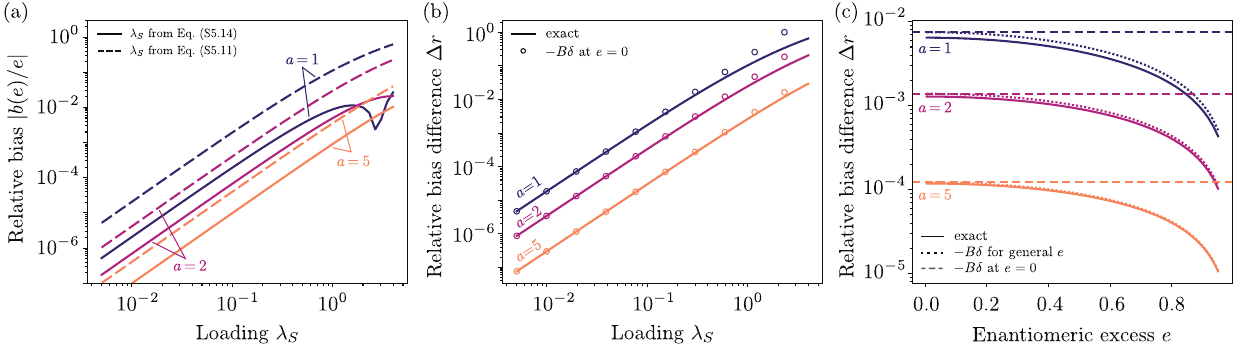}
    \caption{Relative bias of the corrected estimator and its dependence on the loading estimate. (a) Magnitude of the relative bias of \(\hat e_c\) at \(e=10^{-3}\), with the achiral loading choice shown as solid lines and the chiral choice as dashed lines, for \(a=1,2,5\). (b) Difference \(\Delta r\) between the relative biases obtained with the chiral and achiral loading estimates, against loading at \(e=10^{-3}\), comparing the difference calculated from exact outcome probabilities (solid lines) with the zero-excess leading term \(-B\delta=\lambda_S^2(2a+1)/[4a^2(a+1)^2]\) in Eq.~\eqref{eq:debiaschoice} (open circles). (c) Difference \(\Delta r\) against excess at \(\lambda_S=0.2\), comparing the difference calculated from exact outcome probabilities (solid lines), the leading-order difference at general excess, \(\lambda_S^2(1-e^2)(2a+1-e^2)/[4a^2(a+1)^2]\), obtained from \(-B\delta\) in Remark~\ref{rem:debiaslS} (dotted lines), and the zero-excess expression in Eq.~\eqref{eq:debiaschoice} (horizontal dashed lines). }
    \label{fig:figS3-residual}
\end{figure}

Inverting Eq.~\eqref{eq:biasY} to first order we can formulate a corrected form of $\hat e_Y$, which we denote $\hat e_c$, according to
\begin{align}
    \hat e_c = \frac{\hat e_Y}{1 + \hlS\left(1 - \hat e_Y^{\,2}\right)/\left[2a(a+1)\right]}.
    \label{eq:debias}
\end{align}
A similar bias-corrected estimator for the joint estimation case (for $a=1$) can  be found by inverting Eq.~\eqref{eq:bias}.
Equation~\eqref{eq:debias} requires an estimate of the loading, for which either the chiral estimate of Eq.~\eqref{eq:simpleY} or the achiral estimate of Eq.~\eqref{eq:lShatX} can be used. Figure~\ref{fig:figS3-residual}(a) shows, at $e = 10^{-3}$, the relative asymptotic bias $r = b(e)/e$ that remains in $\hat e_c$ under each choice. The chiral estimate of the loading leaves a relative bias approximately ten, six and four times larger than the achiral estimate for $a = 1$, 2 and 5 respectively. Note that the relative bias obtained with the achiral estimate for $a = 1$ (solid purple curve) changes sign at $\lS \approx 2.79$, whereby the corrected estimator underestimates the excess above this value.

\begin{remark}[The loading estimate in the corrected estimator]
\label{rem:debiaslS}
Equation~\eqref{eq:debias} inverts a first order expression, so a relative bias of order $\lS^2$ survives under either choice of loading estimate. The chosen estimate of the loading converges almost surely to $\lS(1+\delta)$, where $\delta$ is its relative error. Expanding Eq.~\eqref{eq:debias} about that limit, and recalling $B$ is the relative bias defined above, gives
\begin{align}
    \hat e_c \;\longrightarrow\; \ee\left[1 + R - B\delta\right] + O(\lS^3),
    \label{eq:debiasresid}
\end{align}
in which $R$ collects the contributions common to the two choices whilst $-B\delta$ is the contribution resulting from the choice of loading estimate. The achiral estimator of Eq.~\eqref{eq:lShatX} converges to $-\ln p_{00} = \lS$ without approximation, such that $\delta$ vanishes leaving only $R$. Alternatively, taking the chiral estimator of Eq.~\eqref{eq:simpleY} gives $\delta = -\lS\left[2(a+1)-(1+\ee^2)\right]/[2a(a+1)]$ by Eq.~\eqref{eq:biasSD}. At zero excess that additional $-B\delta$ term thus reads
\begin{align}
    -B\delta = \frac{\lS^2\left(2a+1\right)}{4a^2(a+1)^2},
    \label{eq:debiaschoice}
\end{align}
which is positive for all thresholds. Use of the loading estimate from the chiral channel therefore gives rise to a larger relative bias as evident in Figure~\ref{fig:figS3-residual}(a). Throughout this work we consequently assume that Eq.~\eqref{eq:debias} uses $\hlS$ from Eq.~\eqref{eq:lShatX}, i.e., from using the achiral estimator.
\end{remark}

Figure~\ref{fig:figS3-residual}(b) shows the difference $\Delta r = r_Y - r_X$ between the relative biases of the chiral and achiral choices, which isolates the $-B\delta$ term in Eq.~\eqref{eq:debiasresid} to leading order, for $e = 10^{-3}$. We observe that $\Delta r$ follows Eq.~\eqref{eq:debiaschoice} closely in the dilute regime, the exact difference at $a = 1$ lying 0.4\%, 1.6\% and 7.5\% below Eq.~\eqref{eq:debiaschoice} at $\lS = 0.005$, 0.02 and 0.1 respectively. This shortfall grows in proportion to the loading, as expected from the terms of order $\lS^3$ omitted from Eq.~\eqref{eq:debiasresid}, and is smaller at higher thresholds. Figure~\ref{fig:figS3-residual}(c) further shows the difference $\Delta r$ against excess at $\lS = 0.2$. As the excess grows the difference falls, most steeply as $|e|$ approaches unity, in line with the factor $1 - e^2$ in the general form of $-B\delta$. Equation~\eqref{eq:debiaschoice}, which holds only at zero excess, accordingly overstates the difference at $a = 1$ by factors of approximately 1.17 at $e = 0.05$ and 17 at $e = 0.95$.

\section{The heavily loaded limit}
\label{sec:dense}

A heavily loaded assay is one whose loading is large, $\lS \gg 1$, so that every well holds many molecules of each handedness and the counts fluctuate about their means by a small relative amount. This section considers the assay properties in such a regime, establishing first the form taken by the outcome probabilities, then considering the nature of the chiral readout, before reproducing the limiting efficiency reached in Section~\ref{sec:efflimits} and considering the effect of a threshold comparable to the standard deviation of fluctuations in the imbalance $D_i$. The loadings that maximise the information per molecule and per well are then derived. Finally, closed-form estimators of the excess are given at both optimal loadings.

\subsection{The heavy loading approximation}
\label{sec:heavyapprox}

Under heavy loading conditions, the probability law for the particle counts given by Eq.~\eqref{eq:poisson} approaches a normal distribution with equal mean and variance. Moreover, the difference of the populations is also normal, i.e.,
\begin{align}
    D_i \sim \mathcal{N}\!\left(\lD,\, \lS\right).
    \label{eq:normalD}
\end{align}
Equation~\eqref{eq:normalD} treats $D_i$ as continuous, whereas the true variable is integer valued, so mapping to the ternary readout of Eq.~\eqref{eq:Ya} requires care over where the boundary is placed. The discrete readout assigns $Y_i^{(a)} = \pm1$ once $|D_i| \geq a$, where $a$ is a positive integer. For the continuous model, we instead apply a continuity correction that separates the balanced class from the two signed classes at
\begin{align}
    \ac = a - \tfrac{1}{2}.
    \label{eq:acdef}
\end{align}
Defining
\begin{align}
    t_\pm = \frac{\pm \ac - \lD}{\sqrt{\lS}},
    \label{eq:tpm}
\end{align}
and writing $\phi$ for the standard normal probability density and $\Phi$ for its integral, the cumulative distribution function, i.e.,
\begin{align}
    \phi(t) = \frac{1}{\sqrt{2\pi}}e^{-t^2/2},
    \qquad
    \Phi(t) = \int_{-\infty}^{t}\phi(u)\,\mathrm{d}u,
    \label{eq:normalfns}
\end{align}
the outcome probabilities are
\begin{align}
    p_+ = 1 - \Phi(t_+), \qquad p_0 = \Phi(t_+) - \Phi(t_-), \qquad p_- = \Phi(t_-).
    \label{eq:pthresh}
\end{align}
A readout resolving a single molecule imbalance has $a=1$ and so $\ac = 1/2$, the half integer boundaries separating $D_i = 0$ from $|D_i| \geq 1$. 

\subsection{Degeneration to a binary readout}
\label{sec:binary}
The three outcome probabilities of Eq.~\eqref{eq:pthresh} depend on the boundary $\ac$ and the loading $\lS$ only through $t_\pm$. The balanced class occupies the interval between $t_-$ and $t_+$, which occurs with total probability $p_0 = \Phi(t_+) - \Phi(t_-)$ and has a width of $t_+ - t_- = 2\ac/\sqrt{\lS}$. Fluctuations in the imbalance $D_i$ are however of order $\sqrt{\lS}$. Holding the threshold fixed whilst the loading grows therefore drives $t_+ - t_- \to 0$, whereupon the balanced class becomes vanishingly small and the readout retains only the sign of $D_i$. This regime can be effectively described by setting $\ac = 0$, whereby Eq.~\eqref{eq:pthresh} reduces to a binary law with
\begin{align}
    p_+ = \Phi(\varepsilon), \qquad p_- = 1 - \Phi(\varepsilon),
    \qquad \varepsilon = \frac{\lD}{\sqrt{\lS}},
    \label{eq:binary}
\end{align}
where $\varepsilon$ measures the population imbalance in units of its own standard deviation. For a binary outcome Eq.~\eqref{eq:FIgeneral} reduces to a single term,
\begin{align}
    I_{ij} = \frac{1}{p_+ p_-}\frac{\partial p_+}{\partial\theta_i}\frac{\partial p_+}{\partial\theta_j}
    = \frac{\phi^2(\varepsilon)}{\Phi(\varepsilon)\left[1-\Phi(\varepsilon)\right]}
    \frac{\partial \varepsilon}{\partial\theta_i}\frac{\partial \varepsilon}{\partial\theta_j},
    \label{eq:FIbinary}
\end{align}
where we have used  $p_+ + p_- = 1$ and the chain rule. The derivatives of $\varepsilon$ with respect to the sum and difference rates are
\begin{align}
    \frac{\partial\varepsilon}{\partial\lS} = -\frac{\varepsilon}{2\lS},
    \qquad
    \frac{\partial\varepsilon}{\partial\lD} = \frac{1}{\sqrt{\lS}},
\end{align}
whence
\begin{align}
    \FIM^{Y}(\lS,\lD) = \frac{\phi^2(\varepsilon)}{\Phi(\varepsilon)\left[1-\Phi(\varepsilon)\right]}
    \begin{pmatrix}
        \dfrac{\varepsilon^2}{4\lS^2} & -\dfrac{\varepsilon}{2\lS^{3/2}}\\[8pt]
        -\dfrac{\varepsilon}{2\lS^{3/2}} & \dfrac{1}{\lS}
    \end{pmatrix}.
    \label{eq:FIdense}
\end{align}

\begin{remark}[Rank reduction and loss of identifiability]
\label{rem:rank}
The determinant of Eq.~\eqref{eq:FIdense} vanishes identically, since  the matrix can be expressed as a vector outer product. Measurement of the chiral channel under heavy loading determines only the single combination $\varepsilon = \lD/\sqrt{\lS}$, such that $\lS$ and $\lD$ are not separately identifiable. The reduction in rank is exact only in the strict limit $a_c = 0$, and at finite loading the residual balanced population $p_0 \sim (2\pi\lS)^{-1/2}$ restores $\mathbf{I}^Y(\lS,\lD)$ to full rank, albeit $\mathbf{I}^Y$ is ill-conditioned.
\end{remark}

\begin{remark}[Limiting efficiency]
\label{rem:efflimit}
Reparametrising Eq.~\eqref{eq:FIdense} in terms of the enantiomeric excess at a fixed total rate, for which $\varepsilon = e\sqrt{\lS}$ and $\partial\varepsilon/\partial e = \sqrt{\lS}$, gives the per well information
\begin{align}
    I_{ee} = \lS\,\frac{\phi^2(\varepsilon)}{\Phi(\varepsilon)\left[1-\Phi(\varepsilon)\right]}.
    \label{eq:Ieedense}
\end{align}
At zero excess $\varepsilon = 0$, so that $\phi^2(0) = 1/2\pi$ and $\Phi(0)[1-\Phi(0)] = 1/4$, whence $I_{ee} = 2\lS/\pi$. Division by the complete data value $\lS$ recovers the limiting efficiency $2/\pi$ of Eq.~\eqref{eq:efflarge}. For $\varepsilon$ appreciably different from zero the Gaussian tail in Eq.~\eqref{eq:Ieedense} suppresses the information exponentially, producing a rapid drop of efficiency at large excess under heavy loading.
\end{remark}

\subsection{Readout with a finite threshold}
\label{sec:threshderivs}

Retaining a general threshold $a$ in Eq.~\eqref{eq:pthresh} provides a model of non-ideal readout, in which imbalances smaller than $a$ molecules are reported as balanced. Differentiating Eq.~\eqref{eq:pthresh} through the chain rule, and using $\partial t_\pm/\partial\lD = -1/\sqrt{\lS}$ together with $\partial t_\pm /\partial\lS = -t_\pm/(2\lS)$, gives
\begin{align}
    \frac{\partial p_+}{\partial\lD} = \frac{\phi(t_+)}{\sqrt{\lS}},
    \qquad
    \frac{\partial p_-}{\partial\lD} = -\frac{\phi(t_-)}{\sqrt{\lS}},
    \qquad
    \frac{\partial p_0}{\partial\lD} = \frac{\phi(t_-) - \phi(t_+)}{\sqrt{\lS}},
    \label{eq:dbD}
\end{align}
and
\begin{align}
    \frac{\partial p_+}{\partial\lS} = \frac{t_+\phi(t_+)}{2\lS},
    \qquad
    \frac{\partial p_-}{\partial\lS} = -\frac{t_-\phi(t_-)}{2\lS},
    \qquad
    \frac{\partial p_0}{\partial\lS} = \frac{t_-\phi(t_-) - t_+\phi(t_+)}{2\lS}.
    \label{eq:dbS}
\end{align}
Substitution of Eqs.~\eqref{eq:dbD} and \eqref{eq:dbS} into Eq.~\eqref{eq:FIgeneral} gives the information matrix for the thresholded readout within the normal approximation. 

\subsection{Maximising information per molecule}
\label{sec:normthresh}

At zero excess the efficiency that follows from the information matrix of Section~\ref{sec:threshderivs} takes a particularly simple form. Setting $\lD = 0$ in Eq.~\eqref{eq:tpm} gives $t_\pm = \pm t$ with
\begin{align}
    t = \frac{\ac}{\sqrt{\lS}} = \frac{a - 1/2}{\sqrt{\lS}},
    \label{eq:tdef}
\end{align}
by Eq.~\eqref{eq:acdef}. Symmetry gives $p_+ = p_- = 1-\Phi(t)$, whilst Eq.~\eqref{eq:dbD} gives $\partial p_0/\partial\lD = 0$ and $\partial p_\pm/\partial\lD = \pm\phi(t)/\sqrt{\lS}$. Only the two signed classes therefore contribute to Eq.~\eqref{eq:FIgeneral}, whence
\begin{align}
    I_{DD} = \frac{2\phi^2(t)}{\lS\left[1-\Phi(t)\right]},
    \qquad
    I_{\ee\ee} = \lS^2 I_{DD} = \frac{2\lS\,\phi^2(t)}{1-\Phi(t)}.
\end{align}
The expression for $I_{DD}$ is the heavy loading limit of the exact zero-excess form of Eq.~\eqref{eq:IDDzero}, recovered on replacing $P(a-1)+P(a)$ by $2\phi(t)/\sqrt{\lS}$ and $1-p_0$ by $2\left[1-\Phi(t)\right]$. Dividing by the reference value of $\lS$ as per Eq.~\eqref{eq:effdef} at $\ee = 0$ leaves
\begin{align}
    \eta(t) = \frac{2\phi^2(t)}{1-\Phi(t)},
    \label{eq:etat}
\end{align}
in which the threshold $a_c$ and the loading $\lS$ appear only through $t$.

\begin{proposition}[Threshold independent ceiling]
\label{prop:ceiling}
The efficiency of Eq.~\eqref{eq:etat} is maximised at
\begin{align}
    t^\star = 0.6120,
    \qquad
    \eta_{\max} = \eta(t^\star) = 0.8098,
    \label{eq:tstar}
\end{align}
independently of the readout threshold. The threshold fixes only the loading at which the maximum is attained,
\begin{align}
    \lS^{\mathrm{m}} = \frac{(a-1/2)^2}{t^{\star2}} = 2.67\,(a-1/2)^2,
    \qquad
    \nw = \frac{N}{\lS^{\mathrm{m}}},
    \label{eq:matched}
\end{align}
and hence the number of partitions required for a given quantity of material.
\end{proposition}

\begin{proof}
The right hand side of Eq.~\eqref{eq:etat} depends on $a$ and $\lS$ only through $t$. The stationary points can be found by differentiating and setting $\eta'(t) = 0$ which yields the condition $2\phi'(t)\left[1-\Phi(t)\right] + \phi^2(t) = 0$. Upon substitution of $\phi'(t) = -t\phi(t)$ this condition reduces to $\phi(t) = 2t\left[1-\Phi(t)\right]$, whose unique positive root is $t^\star = 0.6120$ and at which $\eta$ takes the value $0.8098$. The second assertion inverts Eq.~\eqref{eq:tdef} at $t = t^\star$, and the partition count follows from $\nw = N/\lS$.
\end{proof}

\noindent Equation~\eqref{eq:matched} solves $t = t^\star$ for the loading that suits a given threshold. Solving the same condition for the threshold that suits a given loading instead gives
\begin{align}
    a^{\mathrm{m}} = \tfrac{1}{2} + t^\star\sqrt{\lS} = \tfrac{1}{2} + 0.612\sqrt{\lS}.
    \label{eq:aopt}
\end{align}
 Proposition~\ref{prop:ceiling} is subject however to two restrictions. Firstly, the normal approximation requires $\lS^{\mathrm{m}}\gg1$, which holds for $a\geq2$ by Eq.~\eqref{eq:matched}. Secondly, the derivation assumes zero enantiomeric excess. Substituting $t$ of Eq.~\eqref{eq:tdef} and the displacement $\varepsilon = \lD/\sqrt{\lS} = \ee\sqrt{\lS}$ of Eq.~\eqref{eq:binary} into Eq.~\eqref{eq:tpm} rewrites the two boundaries as $t_\pm = \pm t - \varepsilon$, such that the excess enters only through $\varepsilon$. Equation~\eqref{eq:tstar}, although derived at $\varepsilon = 0$, remains a good approximation for a sample of non-zero excess provided $\varepsilon \ll 1$, which at the matched loading of Eq.~\eqref{eq:matched} requires
\begin{align}
    \ee \;\ll\; \frac{t^\star}{a-1/2} \approx \frac{0.61}{a-1/2}.
    \label{eq:tracecond}
\end{align}
Coarser readout therefore is seen to confine the threshold independent result to smaller enantiomeric excess. 

\begin{figure}[t!]
    \centering
    \includegraphics[width=1\linewidth]{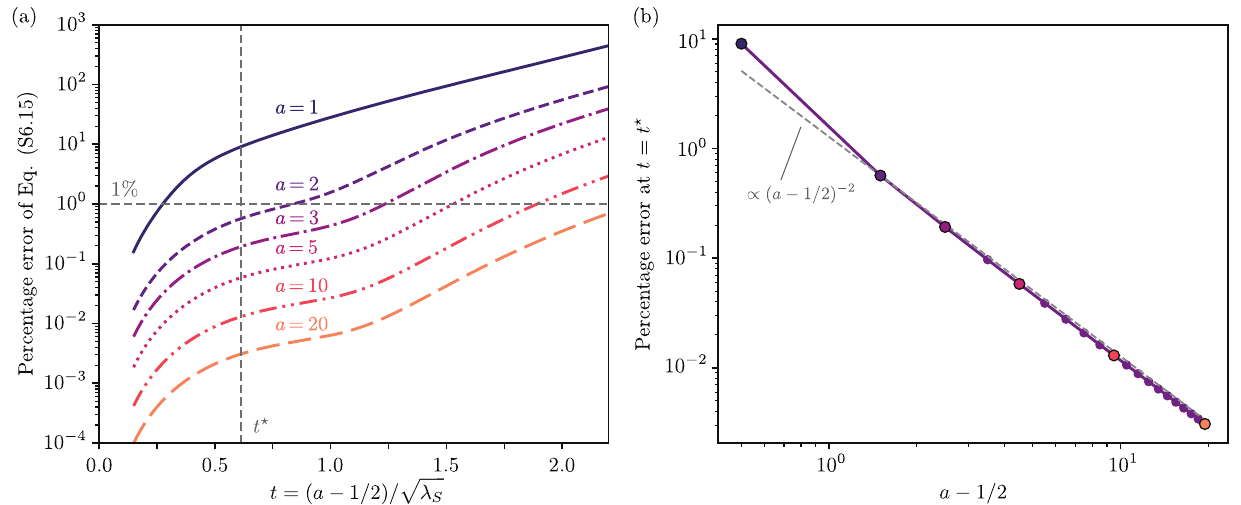}
    \caption{Accuracy of the normal approximation at finite readout threshold. (a) Percentage departure \(100|\eta_{\mathrm{exact}}/\eta_{\mathrm{normal}}-1|\), comparing the exact zero-excess efficiency in Eq.~\eqref{eq:effclosed} with Eq.~\eqref{eq:etat}, against \(t=(a-\tfrac12)/\sqrt{\lambda_S}\), for \(a=1,2,3,5,10,20\). The grey vertical and horizontal dashed lines mark $t^\star=0.6120$ and a 1\% departure respectively. (b) Percentage departures at \(t=t^\star\) plotted against \(a-\tfrac12\). The grey dashed line is proportional to \((a-1/2)^{-2}\).}
    \label{fig:figS4-normal}
\end{figure}

To quantify whether the matched loading of Eq.~\eqref{eq:matched} is large enough for the normal approximation to hold, Figure~\ref{fig:figS4-normal} compares Eq.~\eqref{eq:etat} with the exact zero-excess efficiency of Eq.~\eqref{eq:effclosed}. The exact efficiency is seen to exceed the normal approximation throughout the plotted range, implying the predicted maximum efficiency \(\eta_{\max}\approx0.8098\) is a conservative value. At \(t=t^\star\), the percentage departure is below \(1\%\) for \(a\geq2\), and falls below \(0.1\%\) from \(a=5\). In contrast, \(a=1\) gives a \(9.03\%\) departure because \(t=t^\star\) corresponds to \(\lambda_S\simeq0.67\) which falls outside the heavy-loading regime. The error scaling is further plotted in Figure~\ref{fig:figS4-normal}(b), exhibiting a $(a-1/2)^{-2}$ dependence. 

\begin{figure}[t!]
    \centering
    \includegraphics[width=1\linewidth]{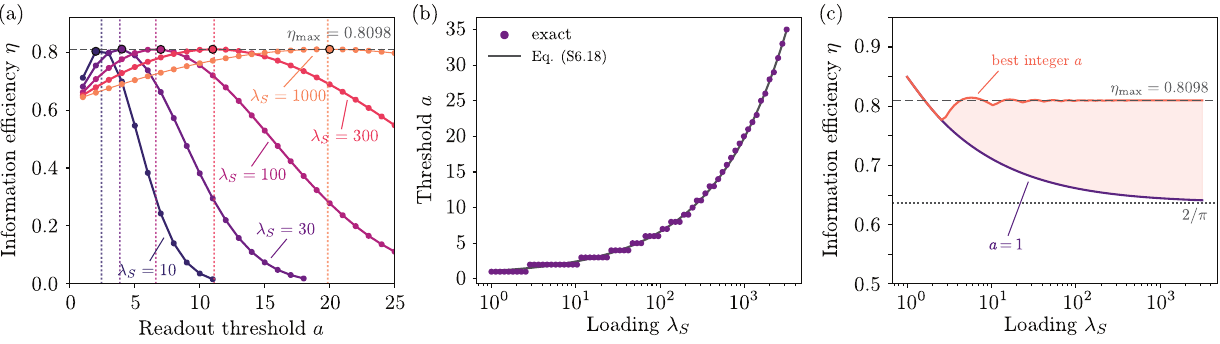}
    \caption{Choosing the readout threshold at fixed loading. Information efficiencies are evaluated at zero excess using the exact expression in Eq.~\eqref{eq:effclosed}. (a) Efficiency against integer threshold at \(\lambda_S=10,30,100,300\) and 1000. Filled circles mark the integer thresholds that maximise the exact efficiency at each loading. Vertical dotted lines show the threshold from Eq.~\eqref{eq:aopt}, \(a^{\mathrm{m}}=\tfrac12+0.6120\sqrt{\lambda_S}\), and the horizontal dashed line marks the normal-approximation maximum \(\eta=0.8098\). (b) Integer threshold maximising the exact efficiency against loading (filled circles), compared with Eq.~\eqref{eq:aopt} (solid line). (c) Efficiency at \(a=1\) and at the integer threshold that maximises the exact efficiency at each loading. The shaded region shows the difference between these efficiencies. Horizontal dashed and dotted reference lines mark $\eta_{max}$ and $2/\pi.$}
    \label{fig:figS5-threshold}
\end{figure}

The threshold $a^{\mathrm{m}}$ of Eq.~\eqref{eq:aopt} is tested against the exact efficiency of Eq.~\eqref{eq:effclosed} as shown in Figure~\ref{fig:figS5-threshold}. Note the loading and the number of wells were held fixed in this comparison, such that a higher efficiency directly lowers the variance bound $(1-e^2)/(\nw\lS\eta)$. Figure~\ref{fig:figS5-threshold}(a) specifically plots the information efficiency versus threshold $a$ showing a  broad peaked distribution. At $\lS = 100$, for instance, the efficiency is maximised at $a = 7$, whilst $a = 6$ and $a = 8$ lie within 1\% and approximately 1.1\% of this maximum respectively. The optimum is moreover predicted reliably by Eq.~\eqref{eq:aopt}, as shown in Figure~\ref{fig:figS5-threshold}(b), in that the integer threshold which maximises the efficiency differs from $a^{\mathrm{m}}$ by at most 0.49 across the  loadings considered. Rounding $a^{\mathrm{m}}$ to the nearest integer thus selects the optimal threshold at every loading. At these integer thresholds the maximum efficiency lies within approximately 0.85\% of $\eta_{\max} = 0.8098$ at $\lS = 10$, and within 0.1\% at the larger loadings of Figure~\ref{fig:figS5-threshold}(a). Figure~\ref{fig:figS5-threshold}(c) compares the efficiency at the optimal threshold (solid orange curve) with that at $a = 1$ (solid purple curve). The latter falls towards the limit $2/\pi$ of Eq.~\eqref{eq:efflarge} under heavy loading, whereas adjusting the threshold with the loading keeps the efficiency close to $\eta_{\max}$. At $\lS = 100$, in particular, raising the threshold from $a = 1$ to $a = 7$ increases the efficiency from approximately 0.6614 to 0.8093, reducing the bound on the standard deviation of the excess by 9.6\% at fixed $\nw$, a reduction which grows to 10.8\% at $\lS = 1000$. A larger threshold can, moreover, be imposed during data processing without requiring a change to the detector or to the number of wells.

The analysis above considers measurement of only the chiral channel, whereas simultaneous measurement of the achiral channel increases the effective information at the matched loadings of Eq.~\eqref{eq:matched}, marked by circles in Figure~\ref{fig:figS1-gain}(d), by approximately 0.17\% and 1.0\% for $a = 1$ and 2 respectively, and negligibly for $a = 5$. At the smaller of these loadings the achiral channel is accordingly of value primarily in supplying the estimate of $\lS$ given by Eq.~\eqref{eq:lShatX}, as required by the corrected estimator of Eq.~\eqref{eq:debias}. The achiral channel can, however, only supply such an estimate when empty wells are sufficiently numerous, which restricts its use to small loadings.

\subsection{Maximising information per well}
\label{sec:optimalload}
\label{sec:analyticopt}

The loading $\lS$ is under the control of the experimenter, through dilution, and the question arises as to how heavily the assay should be loaded. Different optimality metrics can however be identified. An experimenter may, for example, seek to maximise the efficiency $\eta$ of Eq.~\eqref{eq:effdef} so as to extract the most information per molecule. In this case the optimal loading depends on the resolution of the readout. Specifically, for single molecule readout, i.e. $a=1$, the assay should be loaded as lightly as practicable, as per Eq.~\eqref{eq:efflimit}. In contrast, for $a\geq2$, dilution drives the efficiency to zero as $\lS^{a-1}$ as described by Eq.~\eqref{eq:effdiluteA} and the optimum sits at the finite loading matched to the threshold in Section~\ref{sec:normthresh}. Alternatively, it may be preferable to maximise the per well information $\bar I_{\ee\ee}$, so as to extract the most information from fixed hardware. This section considers this second objective.

We assume that $\lS$ is known, or adequately determined by the achiral channel, and work in the regime where the normal approximation of Section~\ref{sec:dense} applies. We moreover consider the binary readout case requiring $a \ll \sqrt{\lS}$, where the threshold is not explicitly needed, as detailed in Section~\ref{sec:binary}. 
We begin by reparametrising Eq.~\eqref{eq:Ieedense} in terms of the enantiomeric excess, yielding the per well information
\begin{align}
    I_{\ee\ee} = \lS\, \gamma(\varepsilon),
    \qquad
    \gamma(\varepsilon) = \frac{\phi^2(\varepsilon)}{\Phi(\varepsilon)\left[1-\Phi(\varepsilon)\right]},
    \qquad \varepsilon = \ee\sqrt{\lS}.
    \label{eq:Ieeg}
\end{align}
The $\lS$ and $\varepsilon$ appearing in Eq.~\eqref{eq:Ieeg} are however not independent, and eliminating the loading through $\lS = \varepsilon^2/\ee^2$ gives
\begin{align}
    I_{\ee\ee} = \frac{h(\varepsilon)}{\ee^2},
    \qquad h(\varepsilon) = \varepsilon^2 \gamma(\varepsilon).
    \label{eq:hdef}
\end{align}
At fixed excess, varying the loading is equivalent to varying $\varepsilon$, so maximising Eq.~\eqref{eq:hdef} over $\lS$ reduces to maximising the parameter free function $h$ with respect to $\varepsilon$. Numerical solution of $h'(\varepsilon)=0$ gives
\begin{align}
    \varepsilon^\star = 1.575036, \qquad h(\varepsilon^\star) = 0.608418.
    \label{eq:epsstar}
\end{align}

\begin{proposition}[Design rules at optimal loading]
\label{prop:design}
In the normal regime with $\lS$ known, the loading maximising the per well information about the excess, the resulting information, and the attainable relative precision are respectively
\begin{align}
    \lS^{\mathrm{w}} = \frac{\varepsilon^{\star2}}{\ee^2} = \frac{2.481}{\ee^2},
    \qquad
    I^{\max}_{\ee\ee} = \frac{h(\varepsilon^\star)}{\ee^2} = \frac{0.608}{\ee^2},
    \qquad
    \frac{\sigma_\ee}{\ee} \;\geq\; \frac{1}{\sqrt{\nw\, h(\varepsilon^\star)}} = \frac{1.282}{\sqrt{\nw}}.
    \label{eq:design}
\end{align}
\end{proposition}

\begin{proof}
The first relation inverts $\varepsilon = \ee\sqrt{\lS}$ at the maximiser of Eq.~\eqref{eq:epsstar}, and the second substitutes that maximiser into Eq.~\eqref{eq:hdef}. For the third, the Cram\'er-Rao bound over $\nw$ independent wells gives $\sigma_\ee^2 \geq 1/(\nw I_{\ee\ee})$, and inserting the second relation yields $\sigma_\ee^2 \geq \ee^2/[\nw h(\varepsilon^\star)]$, in which the factors of $\ee$ cancel upon division.
\end{proof}

\noindent At optimal loading the attainable \emph{relative} precision on the excess is therefore set by only the well count, and is independent of the excess.

\begin{remark}[Consistency of the optimum with a finite threshold]
\label{rem:optthreshold}
The derivation leading to Proposition~\ref{prop:design} adopts the binary readout of Section~\ref{sec:binary}, which requires the balanced class to be negligible and therefore $\ac \ll \sqrt{\lS}$. The optimal loading fixes $\sqrt{\lS^{\mathrm{w}}} = \varepsilon^\star/\ee$ by Eq.~\eqref{eq:design}, so the requirement becomes a joint condition on the threshold and the excess,
\begin{align}
    \ac\,\ee \;\ll\; \varepsilon^\star.
    \label{eq:optthreshold}
\end{align}
Equation~\eqref{eq:optthreshold} plays the same role in this section as Eq.~\eqref{eq:tracecond} plays in Section~\ref{sec:normthresh}, in that a coarser readout confines the result to smaller excess.
\end{remark}

\begin{remark}[Information per well against information per molecule]
\label{rem:perwell}
The two objectives distinguished at the start of this section yield competing optimal criteria, such that the optimum of Proposition~\ref{prop:design} is not informationally efficient as defined in Section~\ref{sec:efficiency}. Maximising the per well information fixes $\varepsilon$ at $\varepsilon^\star$, for which the efficiency of Eq.~\eqref{eq:effdef} reads
\begin{align}
    \eta^{\mathrm{w}} = \left(1-\ee^2\right)\gamma(\varepsilon^\star)
    = \left(1-\ee^2\right)\frac{h(\varepsilon^\star)}{\varepsilon^{\star2}}
    = 0.2453\left(1-\ee^2\right).
    \label{eq:etaopt}
\end{align}
The optimally loaded assay, for all excesses falls well below the readout limit $2/\pi = 0.6366$ of Section~\ref{sec:dense}. At trace excess the efficiency is $\sim 39 \%$ of the limit. An assay loaded for maximum information per well accordingly extracts little from each molecule, making up for the loss through the number of molecules.
\end{remark}

\begin{figure}[t!]
    \centering
    \includegraphics[width=1\linewidth]{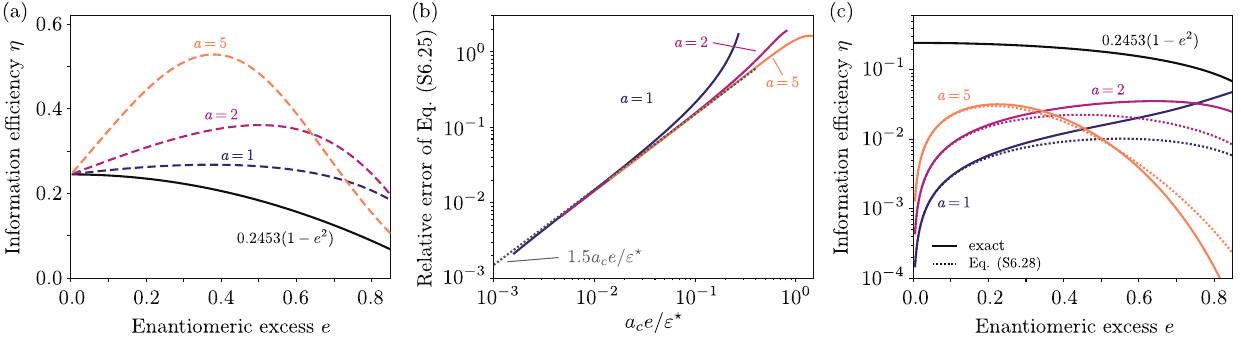}
    \caption{Information efficiency at the optimal loading of Proposition~\ref{prop:design}. The efficiency of the chiral readout is evaluated at the loading $\lambda_S^{\mathrm{w}}=(\varepsilon^\star)^2/e^2\simeq2.481/e^2$ for each excess, assuming $\varepsilon^\star=1.575036$, at thresholds $a=1$, 2 and 5. (a) Exact efficiency assuming a known loading (dashed lines), compared with the prediction $0.2453(1-e^2)$ of Eq.~\eqref{eq:etaopt} (solid black line). (b) Relative departure of the exact efficiency from Eq.~\eqref{eq:etaopt} against $q=a_ce/\varepsilon^\star$, where $a_c=a-\tfrac12$. (c) Information efficiency for the case when loading is unknown and treated as a nuisance parameter, calculated from the exact Skellam information (solid lines) and from the thresholded normal expression of Eq.~\eqref{eq:Ibarnuis} (dotted lines), together with Eq.~\eqref{eq:etaopt} (solid black line) as the reference for known loading. }
    \label{fig:figS6-optloading}
\end{figure}

Figure~\ref{fig:figS6-optloading}(a) evaluates the exact known-loading efficiency along the optimal loading of Proposition~\ref{prop:design}, and Figure~\ref{fig:figS6-optloading}(b) plots its departure from Eq.~\eqref{eq:etaopt} against $q = a_c e/\varepsilon^\star$ (see Remark~\ref{rem:optthreshold}). At small $q$, the curves approximately follow the dotted guide $1.5q$.

\begin{remark}[The loading limited regime]
\label{rem:loadlimited}
The optimum of Proposition~\ref{prop:design} is likely unattainable at sufficiently small excess. Notably, Eq.~\eqref{eq:design} fixes the optimal loading at $\lS^{\mathrm{w}} = \varepsilon^{\star2}/\ee^2$, which diverges as the excess vanishes, whereas any readout practically has a largest usable loading $\lS^{\max}$ set by its dynamic range. The assay is optimally loaded only for
\begin{align}
    \ee \;\geq\; \ee_{\min} = \frac{\varepsilon^\star}{\sqrt{\lS^{\max}}},
    \label{eq:emin}
\end{align}
and below that value the loading is pinned at $\lS^{\max}$, whereby $\varepsilon = \ee\sqrt{\lS^{\max}} < \varepsilon^\star$. The corresponding per well information is then $I_{\ee\ee} = \lS^{\max}\gamma(\varepsilon)$ by Eq.~\eqref{eq:Ieeg}, and $\gamma(\varepsilon) \to 2/\pi$ as the excess vanishes, such that the attainable standard deviation approaches
\begin{align}
    \sigma_\ee \;\geq\; \sqrt{\frac{\pi}{2\nw\lS^{\max}}},
\end{align}
which is constant, in contrast to the decay with excess given by Eq.~\eqref{eq:design}. 
\end{remark}

\begin{remark}[The nuisance parameter case]
\label{rem:nuisance}
Proposition~\ref{prop:design} takes $\lS$ to be known. Treating $\lS$ as a nuisance parameter replaces $I_{\ee\ee}$ by the Schur complement of Eq.~\eqref{eq:crlbnuisance}, which for the thresholded normal model of Section~\ref{sec:threshderivs} is available in closed form. Proposition~\ref{prop:Iee} gives $\det\FIM(\lS,\ee) = \Gamma^2/(p_+p_-p_0)$, and within this model Eqs.~\eqref{eq:dbD} and \eqref{eq:dbS} yield $\Gamma = -\ac\,\phi(t_+)\phi(t_-)/\lS$, whence
\begin{align}
    \bar I_{\ee\ee} = \frac{\det\FIM(\lS,\ee)}{\tilde I_{SS}}
    = \frac{\ac^{2}\,\phi^{2}(t_+)\,\phi^{2}(t_-)}{\lS^{2}\,p_+p_-p_0\,\tilde I_{SS}}.
    \label{eq:Ibarnuis}
\end{align}
We note two consequences of this equation. Firstly, the factor $\ac^{2}$ vanishes for a pure sign readout (i.e., the binary readout of Section~\ref{sec:binary}). Consequently $ \bar I_{\ee\ee}=0$ reflecting the rank reduction discussed in  Remark~\ref{rem:rank}. Since $p_0$ scales in proportion to $\ac$ the effective information itself decays to zero linearly in the threshold. Secondly, in contrast, at $\ee = 0$ the cross information term vanishes by Remark~\ref{rem:symmetry}, so that $\bar I_{\ee\ee} = I_{\ee\ee} = \lS\,\eta(t)$ where $\eta$ is given by Eq.~\eqref{eq:etat}. The loading then carries no optimum at all, in that $\eta(t) \to 2/\pi$ as $t \to 0$ and the information grows without bound with $\lS$. This divergence is the behaviour described by Eq.~\eqref{eq:design} which shows $\lS^{\mathrm{w}} \to \infty$ as the excess tends to zero.

Figure~\ref{fig:figS6-optloading}(c) shows the efficiency of Eq.~\eqref{eq:effdef}, computed from the effective information $\bar I_{\ee\ee}$ with the loading treated as a nuisance parameter, along the optimal loading of Proposition~\ref{prop:design}. At $e = 0.05$, approximately 0.6\% and 4.1\% of the corresponding exact known-loading information remains at $a = 1$ and 5, respectively. This loss reflects the near-degeneracy between excess and loading when the readout is binary (Remark~\ref{rem:rank}). Equation~\eqref{eq:Ibarnuis} describes the information retained through the finite unresolved class, with closer agreement as excess becomes smaller. Consistent with the factor $a_c^2$ in Eq.~\eqref{eq:Ibarnuis}, in the regime shown, a coarser threshold can retain a larger fraction of the known-loading information. Unlike the binary readout, whose probabilities depend only on $e\sqrt{\lambda_S}$, the unresolved-class probability also depends on $a_c/\sqrt{\lambda_S}$, providing additional information that helps separate loading from excess. The achiral occupancy channel provides negligible recovery at the heavy loadings relevant to $e \le 0.2$, since empty wells are extremely rare. The addition of the achiral channel measurement increases the retained fraction by less than 0.1\%.
\end{remark}

\subsection{Closed-form estimators in the normal regime}
\label{sec:optestimators}

The closed-form estimators of Sections~\ref{sec:simpleY} and \ref{sec:simpleXY} rest on the dilute approximation, and Section~\ref{sec:bias} shows that they acquire a bias as the loading grows. Neither of the optimal loadings derived above lies in the dilute regime, since the matched loading of Eq.~\eqref{eq:matched} is approximately six molecules per well already at $a=2$, and the per well optimum of Eq.~\eqref{eq:design} approximately $10^3$ molecules per well at $\ee=0.05$. This section shows that the normal approximation of Section~\ref{sec:heavyapprox} supplies closed-form estimators that hold throughout the normal regime, establishing first the estimators for an unknown and for a known loading, then the sensitivity of the latter to an error in the assumed loading, and finally the performance of both at the two optimal loadings, against the bounds of the preceding sections.

\paragraph{Inversion of the thresholded normal model.}\label{sec:inversion}
Within the normal approximation, the outcome probabilities of Eq.~\eqref{eq:pthresh} depend on the loading and the excess through the boundaries $t_\pm$ of Eq.~\eqref{eq:tpm}. Expressing $t_\pm$, and through them $\lS$ and $\ee$, in terms of $p_\pm$ therefore allows the parameters $(e,\lS)$ to be estimated directly from the observed fractions of positive and negative wells. Inverting Eq.~\eqref{eq:pthresh} through the quantile function $\Phi^{-1}$ gives $t_+ = \Phi^{-1}(1-p_+)$ and $t_- = \Phi^{-1}(p_-)$.
Writing the boundaries of Eq.~\eqref{eq:tpm} as $t_\pm = \pm t - \varepsilon$, where we recall $t = \ac/\sqrt{\lS}$ and $\varepsilon = \ee\sqrt{\lS}$, moreover gives
\begin{align}
    t = \frac{t_+ - t_-}{2},
    \qquad
    \varepsilon = -\frac{t_+ + t_-}{2}.
    \label{eq:invert}
\end{align}
The excess and the loading then follow from the definitions of $\varepsilon$ and $t$ according to $\ee = \varepsilon t/\ac$ and $\lS = \ac^2/t^2$. Replacing $p_\pm$ by the observed fractions $N_\pm/\nw$ of positive and negative wells, where $N_\pm$ are the counts of Section~\ref{sec:simpleY}, gives the estimates of the two boundaries
\begin{align}
    \hat t_+ = \Phi^{-1}\!\left(1-\frac{N_+}{\nw}\right),
    \qquad
    \hat t_- = \Phi^{-1}\!\left(\frac{N_-}{\nw}\right).
    \label{eq:that}
\end{align}

\begin{proposition}[Closed-form estimators in the normal regime]
\label{prop:normalest}
Within the normal approximation, and provided $N_+$, $N_-$ and $\nw - N_+ - N_-$ are all non-zero, the maximum likelihood estimators of the excess and the loading from the chiral readout, when the loading is unknown, are
\begin{align}
    \hat\ee_{\mathrm{u}} = \frac{\hat t_-^{\,2} - \hat t_+^{\,2}}{4\ac},
    \qquad
    \hlS = \frac{4\ac^2}{\left(\hat t_+ - \hat t_-\right)^2}.
    \label{eq:ehatm}
\end{align}
When the loading is known, the estimator
\begin{align}
    \hat\ee_{\mathrm{k}} = -\frac{\hat t_+ + \hat t_-}{2\sqrt{\lS}}
    \label{eq:ehatw}
\end{align}
is consistent, and its variance approaches the bound $1/(\nw I_{\ee\ee})$ of Eq.~\eqref{eq:Ieeg} in the binary readout regime, $\ac \ll \sqrt{\lS}$.
\end{proposition}

\begin{proof}
The counts $N_+$, $N_-$ and $\nw - N_+ - N_-$ follow a multinomial distribution, whereby the maximum likelihood estimators of $p_\pm$ are the sample frequencies $N_\pm/\nw$ \cite{agresti2013categorical}.
The loading and the excess enter the likelihood only through $p_\pm$, such that the counts are sufficient for $(\lS,\ee)$ and no information is lost by reducing the data to the counts. Equations~\eqref{eq:pthresh} and \eqref{eq:tpm}, provide a one to one mapping from $(\lS,\ee)$ to $(p_+,p_-)$ for $t>0$, so that, by the invariance of maximum likelihood estimation \cite{casella2002statistical}, the estimators $\hat t$ and $\hat\varepsilon$ follow from Eq.~\eqref{eq:invert} upon replacing $t_\pm$ by $\hat t_\pm$. The estimators of $\ee$ and $\lS$ similarly follow from $\ee = \varepsilon t/\ac$ and $\lS = \ac^2/t^2$. Requiring $N_+$, $N_-$ and $\nw - N_+ - N_-$ to be non-zero ensures that $\hat t_\pm$ are finite and that $\hat t_+ > \hat t_-$, such that $\hat t$ is positive. 

When the loading is known, $t = \ac/\sqrt{\lS}$ is fixed, whereas $\hat\ee_{\mathrm{k}}$ uses the loading only to convert $\hat\varepsilon = -(\hat t_+ + \hat t_-)/2$ into an estimate of the excess, and so estimates $\varepsilon$ as though $t$ were unknown. The estimator is therefore not the maximum likelihood estimator for a known loading, and approaches the bound only in the binary readout regime, in which the balanced class is negligible. As the frequencies $N_\pm/\nw$ converge to $p_\pm$ almost surely, $\hat\varepsilon$ converges to $\varepsilon$ and $\hat\ee_{\mathrm{k}} = \hat\varepsilon/\sqrt{\lS}$ to $\ee$. As $t$ decreases towards the binary readout regime, the fraction of balanced wells tends to zero, such that $1 - N_+/\nw$ approaches $N_-/\nw$ and $\hat t_+$ approaches $\hat t_-$. The estimator $\hat\ee_{\mathrm{k}}$ then tends to $\Phi^{-1}(N_+/\nw)/\sqrt{\lS}$, the maximum likelihood estimator for the binary law of Eq.~\eqref{eq:binary} \cite{casella2002statistical}, whose asymptotic variance, $1/[\nw\lS \gamma(\varepsilon)]$ by Eq.~\eqref{eq:FIbinary}, equals the bound $1/(\nw I_{\ee\ee})$ of Eq.~\eqref{eq:Ieeg}.
\end{proof}

\noindent As the maximum likelihood estimator of the normal model, $\hat\ee_{\mathrm{u}}$ asymptotically attains the bound $1/(\nw\bar I_{\ee\ee})$, in which $\bar I_{\ee\ee}$ is the effective information of that model given by Eq.~\eqref{eq:Ibarnuis}, and departs from the corresponding exact Skellam bound only through the accuracy of the normal approximation, examined in Figure~\ref{fig:figS4-normal}. The estimator $\hat\ee_{\mathrm{k}}$ requires neither the threshold nor the count of balanced wells, since $t$ cancels from the sum $\hat t_+ + \hat t_-$.

\begin{remark}[Maximum likelihood with the loading known]
When $\lS$ is known, $t$ is fixed and the likelihood of the three possible outcomes of the chiral readout depends only on the excess. The maximum likelihood estimator of $\ee$ is then the solution of 
\begin{align}
\frac{N_+}{p_+}\frac{\partial p_+}{\partial\lD} + \frac{N_-}{p_-}\frac{\partial p_-}{\partial\lD} + \frac{N_0}{p_0}\frac{\partial p_0}{\partial\lD} = 0, \label{eq:mlknown}
\end{align}
where $N_0 = \nw - N_+ - N_-$ and the derivatives are given by Eq.~\eqref{eq:dbD}. Equation~\eqref{eq:mlknown} however admits no closed-form solution for $t>0$. In the binary readout regime the balanced class is negligible, and the solution reduces to the maximum likelihood estimator of the binary law of Eq.~\eqref{eq:binary}, $\Phi^{-1}(N_+/\nw)/\sqrt{\lS}$, as discussed above. 
\end{remark}

\begin{remark}[Sensitivity to the assumed loading]
\label{rem:loaderror}
The estimator of Eq.~\eqref{eq:ehatw} scales as $\lS^{-1/2}$, so that using a loading of $(1+\delta)\lS$ in place of $\lS$ biases the estimate by the fraction $-\delta/2$ to first order. This bias does not depend on the well count, since a fixed factor $(1+\delta)^{-1/2}$ multiplies an estimator that converges to $\ee$. The standard deviation of $\hat\ee_{\mathrm{k}}$, in contrast, falls as $\nw^{-1/2}$, as the variance approaches $1/(\nw I_{\ee\ee})$ by Proposition~\ref{prop:normalest}, such that the bias dominates once $|\delta|/2$ exceeds the relative standard deviation. At the optimal loading of Proposition~\ref{prop:design} the relative standard deviation is $1.282/\sqrt{\nw}$ by Eq.~\eqref{eq:design}, whence the loading must be known to within approximately $2.6/\sqrt{\nw}$ in relative terms, i.e. to about 2.6\% for $\nw = 10^4$. Remark~\ref{rem:nuisance} shows that the chiral readout cannot supply the loading at $\lS^{\mathrm{w}}$, and the achiral channel affords little information at such loadings, so that the loading has to be determined independently of the assay.
\end{remark}

\paragraph{Performance at the optimal loadings.}\label{sec:optperformance}

The estimators of Proposition~\ref{prop:normalest} were assessed by Monte Carlo simulation at $\ee = 0.05$, using $10^6$ realisations at each of nine well counts from $10^2$ to $10^6$. The results are shown in Figure~5(b) of the main text and listed in Table~\ref{tab:optestimators}. Each simulated assay was generated by drawing the numbers of positive, negative and balanced wells from a multinomial distribution of $\nw$ trials, using the outcome probabilities $p_+$, $p_-$ and $p_0$ evaluated from the Skellam law of Eq.~\eqref{eq:skellam}. As the wells are independent and identically distributed, the counts drawn in this manner possess the same distribution as those obtained by simulating each well individually. The estimator $\hat\ee_{\mathrm{u}}$, which does not require the loading, was assessed at the matched loadings of Eq.~\eqref{eq:matched} for $a = 2$, 3 and 5. For $a = 1$ the matched loading lies at $\lS^{\mathrm{m}} \approx 0.67$ which falls outside the normal approximation, and the estimators of Sections~\ref{sec:simpleY} and \ref{sec:simpleXY} should instead be used. The estimator $\hat\ee_{\mathrm{k}}$, which requires knowledge of the loading, was assessed at the per well optimum $\lS^{\mathrm{w}} = 992.3$ of Eq.~\eqref{eq:design} for $a = 1$, 2, 3 and 5. Departures from the assumed binary readout regime, as quantified by $t = \ac\ee/\varepsilon^\star$, are the only route by which the threshold affects $\hat\ee_{\mathrm{k}}$. At $\ee = 0.05$, $t$ increases from 0.016 at $a = 1$ to 0.14 at $a = 5$. 

Each closed-form estimator was compared with numerical maximum likelihood estimation based on the exact Skellam probability law. For an unknown loading, the two independent outcome probabilities of the chiral readout, $p_+$ and $p_-$, determine the two unknowns $\lS$ and $\ee$ uniquely. As in the proof of Proposition~\ref{prop:normalest}, the exact maximum likelihood estimate is then found by solving $p_\pm(\lS,\ee) = N_\pm/\nw$, here using the exact Skellam probabilities and Newton iteration started from Eq.~\eqref{eq:ehatm}. For a known loading, the exact maximum likelihood estimate of $\ee$ is the solution of Eq.~\eqref{eq:mlknown} when the exact Skellam probabilities and derivatives replace those of the normal approximation, found here by Fisher scoring started from Eq.~\eqref{eq:ehatw}. The mean squared error of each estimator is divided by the Cram\'er-Rao bound for $\nw$ wells of the chiral readout, evaluated from the exact Skellam law at the true loading and excess. For an unknown loading this bound is $1/(\nw\bar I_{\ee\ee})$, where $\bar I_{\ee\ee}$ is the effective information of Eq.~\eqref{eq:crlbnuisance}, and for a known loading it is $1/(\nw I_{\ee\ee})$.

\begin{table}[!htb]
    \centering
    \begin{tabular}{llccccc}
        \toprule
        Loading & Estimator & $\nw = 10^2$ & $10^3$ & $10^4$ & $10^5$ & $10^6$ \\
        \midrule
        $\lS^{\mathrm{m}}$, $a=2$ & $\hat\ee_{\mathrm{u}}$ & 1.179 & 1.094 & 1.190 & 2.228 & 12.64 \\
         & ML & 1.082 & 1.008 & 1.002 & 1.000 & 0.998 \\
        $\lS^{\mathrm{m}}$, $a=3$ & $\hat\ee_{\mathrm{u}}$ & 1.136 & 1.046 & 1.072 & 1.410 & 4.827 \\
         & ML & 1.095 & 1.010 & 1.003 & 0.999 & 1.000 \\
        $\lS^{\mathrm{m}}$, $a=5$ & $\hat\ee_{\mathrm{u}}$ & 1.160 & 1.030 & 1.029 & 1.139 & 2.256 \\
         & ML & 1.137 & 1.013 & 1.001 & 1.000 & 1.002 \\
        $\lS^{\mathrm{w}}$, $a=1$ & $\hat\ee_{\mathrm{k}}$ & 1.219 & 1.030 & 1.012 & 1.017 & 1.070 \\
         & ML & 1.202 & 1.020 & 1.003 & 1.002 & 1.000 \\
         & $\hat\ee_{\mathrm{k}}$, loading $+2\%$ & 1.175 & 1.041 & 1.531 & 6.634 & 57.72 \\
        $\lS^{\mathrm{w}}$, $a=2$ & $\hat\ee_{\mathrm{k}}$ & 1.219 & 1.044 & 1.026 & 1.027 & 1.089 \\
         & ML & 1.177 & 1.019 & 1.002 & 0.998 & 1.003 \\
        $\lS^{\mathrm{w}}$, $a=3$ & $\hat\ee_{\mathrm{k}}$ & 1.218 & 1.060 & 1.041 & 1.044 & 1.105 \\
         & ML & 1.151 & 1.016 & 1.001 & 0.999 & 1.001 \\
        $\lS^{\mathrm{w}}$, $a=5$ & $\hat\ee_{\mathrm{k}}$ & 1.210 & 1.102 & 1.077 & 1.082 & 1.146 \\
         & ML & 1.100 & 1.016 & 1.000 & 0.999 & 0.998 \\
        \bottomrule
    \end{tabular}
    \caption{Ratio of the mean squared error of different estimators to the Cram\'er-Rao lower bound found from $10^6$ simulated assays with $\nw$ wells and assuming $\ee = 0.05$. For the matched loadings $\lS^{\mathrm{m}}$ of Eq.~\eqref{eq:matched}, $\hat\ee_{\mathrm{u}}$ is compared with the bound $1/(\nw\bar I_{\ee\ee})$. At the per well optimum $\lS^{\mathrm{w}} = 992.3$ of Eq.~\eqref{eq:design}, $\hat\ee_{\mathrm{k}}$ is compared with $1/(\nw I_{\ee\ee})$. The row marked `loading $+2\%$' gives $\hat\ee_{\mathrm{k}}$ evaluated using a loading 2\% above the true value. ML denotes the exact maximum likelihood estimate, for an unknown loading at $\lS^{\mathrm{m}}$ and a known loading at $\lS^{\mathrm{w}}$. All bounds are evaluated from the exact Skellam law at the true loading and excess.}
    \label{tab:optestimators}
\end{table}

At the matched loadings, $\lambda_S^\mathrm{m}$, the Cram\'er-Rao lower bound depends appreciably on the excess. The efficiencies of Eq.~\eqref{eq:effdef} at $\ee = 0.05$, computed from the exact Skellam law, are 0.786, 0.730 and 0.583 for $a = 2$, 3 and 5 when the loading is unknown, against 0.811, 0.804 and 0.789 when it is known. At zero excess the efficiency is approximately 0.81 in both cases, such that most of the reduction seen at $\ee=0.05$ arises from an unknown loading. For $a \geq 3$ the mean squared error of $\hat\ee_{\mathrm{u}}$ exceeds the Cram\'er-Rao bound by at most 8\% from $10^3$ to $10^4$ wells, and for $a = 2$ by at most 19\%. As the well count grows, the bias of $\hat\ee_{\mathrm{u}}$ approaches a constant arising from the normal approximation, approximately 3.1\%, 1.1\% and 0.4\% of the excess for $a = 2$, 3 and 5, which decreases roughly in proportion to $1/\lS^{\mathrm{m}}$. This bias does not decrease with the well count, whereas the Cram\'er-Rao bound falls as $\nw^{-1}$, such that the ratio of the mean squared error to the bound grows once the standard deviation becomes comparable with the bias, reaching about 2.2 at $10^5$ wells for $a = 2$ and at $10^6$ wells for $a = 5$. The exact maximum likelihood estimate carries no such bias, and the mean squared error of that estimate remains within 1.5\% of the bound for $\nw \geq 10^3$ at all three thresholds.

At the per well optimum, $\lambda_S^\mathrm{w}$, the mean squared error of $\hat\ee_{\mathrm{k}}$ exceeds the Cram\'er-Rao bound for a known loading by approximately 1\%, 3\%, 4\% and 8\% at $10^4$ wells for $a = 1$, 2, 3 and 5, growing roughly in proportion to $t$, whereas the mean square error of the maximum likelihood estimator using the exact probability law remains within 2\% of the bound for $\nw \geq 10^3$ at every threshold. The residual bias of the normal approximation, about 0.03\% of the excess at $a = 1$, raises the ratios for $\hat\ee_{\mathrm{k}}$ by a further 6--7\% at $10^6$ wells. A loading overestimated by 2\% produces a relative bias of approximately 1\%, as predicted by Remark~\ref{rem:loaderror}, which dominates the error beyond approximately $10^4$ wells. At the smallest well count, $\nw = 10^2$, the mean squared errors of all the estimators exceed the bound by between 8\% and 22\%, reflecting the fact that the estimators attain the bound only asymptotically.

\section{Subsampling}
\label{sec:subsample}

A practical assay rarely loads the entire sample, taking instead an aliquot of volume fraction $r_s$, possibly repeated across $n_r$ replicates. Each molecule enters a given aliquot independently with probability $r_s$, which is a thinning of the source population.

\subsection{Thinning as a reduction of the loading}

\begin{proposition}[Thinning]
\label{prop:thinning}
Let the source counts be Poisson with means $\nw\lambda_{L,R}$, where $\lambda_{L,R}$ here denote the mean well occupancies before thinning, and let each molecule enter the aliquot independently with probability $r_s$. The per well counts in the aliquot are then exactly independent Poisson variables with means $r_s\lambda_{L,R}$, independently across wells and enantiomers.
\end{proposition}

\begin{proof}
Composition of two independent thinnings is a thinning. A molecule reaches well $i$ of the aliquot with probability $r_s/\nw$, independently of all others, and the Poisson splitting theorem applied to a Poisson population of mean $\nw\lambda_L$ gives independent Poisson counts of mean $\nw\lambda_L \cdot r_s/\nw = r_s\lambda_L$ in each well. The argument applies unchanged to the second enantiomer, and the two are independent since the source populations are themselves independent.
\end{proof}

The marginal likelihood of the assay data under subsampling is accordingly the unsubsampled likelihood evaluated at the reduced rates $r_s\lambda_{L,R}$. Writing $\FIM^{(1)}$ for the per well information matrix of the unsubsampled assay, the chain rule with $\partial(r_s\lS)/\partial\lS = r_s$ gives $I_{SS} = r_s^2 I^{(1)}_{SS}(r_s\lS, e)$ for the total rate.

\begin{proposition}[Invariance of the excess information]
\label{prop:invariance}
The excess is invariant under thinning, in that $r_s\lD/(r_s\lS) = e$. The effective information of Eq.~\eqref{eq:crlbnuisance} accordingly satisfies
\begin{align}
    \bar I_{ee}(\lS, e;\, r_s) \;=\; \bar I_{ee}^{(1)}(r_s\lS,\, e),
    \label{eq:invariance}
\end{align}
so that subsampling acts on the estimation of enantiomeric excess solely through a reduction of the effective loading from $\lS$ to $r_s\lS$.
\end{proposition}

\begin{proof}
Thinning carries the source parameters to the aliquot parameters through the map $T(\lS,\ee) = (r_s\lS, \ee)$, whose Jacobian matrix is
\begin{align}
    \mathbf{M} = \frac{\partial T}{\partial(\lS,\ee)} = \mathrm{diag}(r_s, 1).
\end{align}
By Proposition~\ref{prop:thinning} the data depend on the source parameters only through $T$, so the chain rule applied to the log-likelihood gives the source information as $\FIM = \mathbf{M}^{T}\FIM'\mathbf{M}$, in which $\FIM'$ is the information matrix evaluated at the aliquot parameters. The components of $\FIM$ are accordingly $I_{ee} = I'_{ee}$, $I_{Se} = r_s I'_{Se}$ and $\tilde I_{SS} = r_s^2\tilde I'_{SS}$. The Schur complement of Eq.~\eqref{eq:crlbnuisance} is then
\begin{align}
    \bar I_{ee} = I'_{ee} - \frac{r_s^2 I'^2_{Se}}{r_s^2 \tilde I'_{SS}} = \bar I'_{ee},
\end{align}
the factors of $r_s$ cancelling identically.
\end{proof}

Neither Proposition~\ref{prop:thinning} nor Proposition~\ref{prop:invariance} refers to the readout, such that Eq.~\eqref{eq:invariance} holds for all $a$.

\begin{remark}[Excess of the aliquot]
\label{rem:aliquot}
The composition of the aliquot is random, and the excess of the aliquot departs from that of the stock by an amount of order $N^{-1/2}$. Estimating the excess of the particular aliquot in hand, rather than of the stock, is therefore a different problem, to which Bayesian bounds such as the van Trees inequality \cite{VanTrees_2001} apply. We do not pursue it here, since the quantity of interest in this work is the excess of the stock.
\end{remark}

\section{Readout by enantioselective labelling}
\label{sec:twocolour}

The analysis of Section~\ref{sec:fisher} applies to any readout that assigns each well to one of a finite set of outcomes. As an alternative to the chiral readout, suppose that the two enantiomers are labelled with fluorophores of different colour, and that the signal of each colour is thresholded for occupancy, as in a conventional digital assay. Each well then yields the pair of binary readouts
\begin{align}
    X_i^L = \begin{cases} 0, & N_i^L = 0,\\ 1, & N_i^L > 0,\end{cases}
    \qquad
    X_i^R = \begin{cases} 0, & N_i^R = 0,\\ 1, & N_i^R > 0,\end{cases}
    \label{eq:twocolour}
\end{align}
which, by the independence of $N_i^L$ and $N_i^R$ under Eq.~\eqref{eq:poisson}, are independent Bernoulli variables with $P(X_i^L = 0) = e^{-\lL}$ and $P(X_i^R = 0) = e^{-\lR}$.

\begin{proposition}[Efficiency of a two-colour readout]
\label{prop:twocolour}
For the readout of Eq.~\eqref{eq:twocolour}, the efficiency of Eq.~\eqref{eq:effdef} is
\begin{align}
    \eta(\lS,\ee) = \frac{2f_Lf_R}{(1+\ee)f_L+(1-\ee)f_R},
    \qquad
    f_{L,R} = \frac{\lambda_{L,R}}{e^{\lambda_{L,R}}-1},
    \label{eq:etatwocolour}
\end{align}
which reduces at zero excess to $\eta(\lS,0) = (\lS/2)/(e^{\lS/2}-1)$.
\end{proposition}

\begin{proof}
By Eq.~\eqref{eq:FIgeneral}, a binary outcome of probability $p = e^{-\lambda}$ carries per well information $(\partial p/\partial\lambda)^2/[p(1-p)] = 1/(e^{\lambda}-1)$ about $\lambda$. The two readouts are independent, so the per well information matrix in $(\lL,\lR)$ is diagonal, with elements $d_{L,R} = f_{L,R}/\lambda_{L,R}$, which differ from the per well elements of Eq.~\eqref{eq:IfullLR} by the factors $f_{L,R}$. Transforming with the Jacobian of Eq.~\eqref{eq:Jcompose} gives
\begin{align}
    I_{SS} = \frac{(1+\ee)^2 d_L + (1-\ee)^2 d_R}{4},
    \qquad
    I_{\ee\ee} = \frac{\lS^2\left(d_L + d_R\right)}{4},
    \qquad
    I_{S\ee} = \frac{\lS\left[(1+\ee) d_L - (1-\ee) d_R\right]}{4},
\end{align}
and the Schur complement of Eq.~\eqref{eq:crlbnuisance} simplifies to
\begin{align}
    \bar I_{\ee\ee} = I_{\ee\ee} - \frac{I_{S\ee}^2}{I_{SS}} = \frac{\lS^2 d_L d_R}{(1+\ee)^2 d_L + (1-\ee)^2 d_R}.
\end{align}
Substituting $d_{L,R} = 2f_{L,R}/[\lS(1\pm\ee)]$ and dividing by $\lS/(1-\ee^2)$ gives Eq.~\eqref{eq:etatwocolour}. At zero excess $f_L = f_R = f(\lS/2)$, from which the reduced form follows.
\end{proof}

The factor $f(\lambda)$ tends to unity as $\lambda \to 0$, such that the efficiency of Eq.~\eqref{eq:etatwocolour} tends to unity in the dilute limit, as for the chiral readout at $a = 1$, whereas $f(\lambda)$ falls exponentially at heavy loading. At zero excess the per well effective information is $\bar I_{\ee\ee} = \lS f(\lS/2) = 2x^2/(e^x-1)$, where $x = \lS/2$, which is maximised when $2(e^x-1) = xe^x$, i.e. at $x \approx 1.594$ molecules of each enantiomer per well. This behaviour contrasts with that of the chiral readout, for which the per well information for a known loading grows with the loading up to the optimum of Proposition~\ref{prop:design}. The maximum likelihood estimators of the two rates are $\hat\lambda_{L,R} = -\ln(N^{L,R}_0/\nw)$, where $N^{L,R}_0$ are the numbers of empty wells for each colour, in direct analogy with Eq.~\eqref{eq:lShatX}. The estimator of the excess follows by invariance of the MLE as above.

Labelling may, in practice, be incomplete. If each molecule is labelled independently, with probability $q_L$ for a left handed molecule and $q_R$ for a right handed one, Proposition~\ref{prop:thinning} applies to each enantiomer separately, and the labelled counts are independent Poisson variables with means $q_L\lL$ and $q_R\lR$. The estimator of the excess then converges to $(q_L\lL - q_R\lR)/(q_L\lL + q_R\lR)$, which equals $\ee$ at every excess only if $q_L = q_R$. Imperfectly efficient labelling in this case affects the estimation of the excess solely through an effective reduction of the loading, as in Proposition~\ref{prop:invariance}.

\section{Additive readout noise}
\label{sec:noise}

The analysis of the preceding sections assumes that both thresholds are sharp, such that each well is assigned to its outcome class without error. Noise on the measured absorbances can, in practice, cause the imbalance of wells to be misclassified. In this section we introduce a simple model of additive readout noise, derive the resulting outcome probabilities and Fisher information, and consider in turn the effect of the noise on the efficiency at heavy loading, on the per well optimum of Section~\ref{sec:optimalload}, and on the closed-form estimators of the dilute limit. Quantities modified by the noise are marked throughout by a tilde, whilst their noiseless counterparts are written as in the preceding sections.

\subsection{Noise model}
\label{sec:noisemodel}

Suppose that the absorbances of Eqs.~\eqref{eq:absorbance0} and \eqref{eq:absorbance} are measured with an additive error, such that the measured values are $\tilde A_i^{\mathrm{lcp}} = A_i^{\mathrm{lcp}} + \xi_i^{\mathrm{lcp}}$ and $\tilde A_i^{\mathrm{rcp}} = A_i^{\mathrm{rcp}} + \xi_i^{\mathrm{rcp}}$. We assume the errors are normally distributed with zero mean and variance $\sigma_A^2$ and are independent of polarisation. Noise is also assumed to be independent of well contents and between wells. Normalising the sum and difference of the measured absorbances by the corresponding single molecule signals gives
\begin{align}
    \frac{\tilde A_i^{\mathrm{lcp}} + \tilde A_i^{\mathrm{rcp}}}{2\kappa\sigma_0} = S_i + \mu_i,
    \qquad
    \frac{\tilde A_i^{\mathrm{lcp}} - \tilde A_i^{\mathrm{rcp}}}{\kappa\Delta\sigma} = D_i + \nu_i,
    \label{eq:noisysumdiff}
\end{align}
where $\mu_i$ and $\nu_i$ are independent normal random variables of zero mean, with variances
\begin{align}
    \Var(\nu_i) = \sigma_n^2 = \frac{2\sigma_A^2}{(\kappa\Delta\sigma)^2},
    \qquad
    \Var(\mu_i) = \frac{g^2}{4}\,\sigma_n^2.
    \label{eq:sigman}
\end{align}
Expressed in numbers of molecules, the noise on the occupancy is accordingly smaller than the noise on the imbalance by a factor of $|g|/2$. The achiral readout can therefore be taken to remain free of error at any noise level for which the chiral readout is usable, and only the chiral readout is treated as noisy in what follows. A systematic offset of the CD baseline, as may arise from imperfect subtraction of a background signal, can moreover be included by allowing the mean of $\nu_i$ to be non-zero, specifically $\mathbb{E}[\nu_i] = \nu_0$. The noise parameters $\sigma_n$ and $\nu_0$ are taken to be known throughout, as may be achieved, for instance, from the CD measured on empty wells, which consists of noise alone.

Comparison of the measured imbalance $D_i + \nu_i$ with the thresholds $\pm\ac$ yields the noisy chiral readout
\begin{align}
    Y_i = \begin{cases}
        +1, & D_i + \nu_i \geq \ac,\\
        0, & |D_i + \nu_i| < \ac,\\
        -1, & D_i + \nu_i \leq -\ac,
    \end{cases}
    \label{eq:Ynoisy}
\end{align}
in which the thresholds are placed midway between neighbouring integers, at $\ac = a - \tfrac{1}{2}$, such that Eq.~\eqref{eq:Ynoisy} reduces to Eq.~\eqref{eq:Ya} as $\sigma_n \to 0$ for any offset satisfying $|\nu_0| < \tfrac{1}{2}$. We note that $\ac$ here coincides with the continuity correction of Eq.~\eqref{eq:acdef}. 

\subsection{Outcome probabilities and information}
\label{sec:noiseprob}
Noise alters the probability that a given imbalance is assigned to each outcome class, such that the outcome probabilities and the Fisher information derived in Section~\ref{sec:fisher} must be revisited. Conditional on $D_i = k$, the noisy readout returns $Y_i = \pm1$ with probabilities
\begin{align}
    w_+(k) = \Phi\!\left(\frac{k + \nu_0 - \ac}{\sigma_n}\right),
    \qquad
    w_-(k) = \Phi\!\left(\frac{-k - \nu_0 - \ac}{\sigma_n}\right),
    \label{eq:wpm}
\end{align}
where $\Phi$ is the standard normal cumulative distribution function of Eq.~\eqref{eq:normalfns}. Averaging over the Skellam law of Eq.~\eqref{eq:skellam} then gives, for any loading, the outcome probabilities
\begin{align}
    p_\pm = \sum_{k} P(k)\,w_\pm(k),
    \qquad
    p_0 = 1 - p_+ - p_-.
    \label{eq:pnoisy}
\end{align}
Differentiating Eq.~\eqref{eq:pnoisy} term by term using Lemma~\ref{lem:shift} gives 
\begin{align}
\partial p_\pm/\partial\lL = \sum_k\left[P(k-1)-P(k)\right]w_\pm(k),
\end{align}
whereupon replacing $k$ by $k+1$ in the sum involving $P(k-1)$, and proceeding likewise for $\lR$ with $k$ replaced by $k-1$, yields
\begin{align}
    \frac{\partial p_\pm}{\partial \lL} = \sum_k P(k)\left[w_\pm(k+1) - w_\pm(k)\right],
    \qquad
    \frac{\partial p_\pm}{\partial \lR} = \sum_k P(k)\left[w_\pm(k-1) - w_\pm(k)\right].
    \label{eq:dnoisy}
\end{align}
The sum and difference coordinates of Eq.~\eqref{eq:SDe} give $\partial/\partial\lD = \tfrac{1}{2}\left(\partial/\partial\lL - \partial/\partial\lR\right)$, such that Eq.~\eqref{eq:dnoisy} yields $\partial p_\pm/\partial\lD = \pm\tfrac{1}{2}\rho_\pm$, in which
\begin{align}
    \rho_+ = \sum_k P(k)\left[w_+(k+1) - w_+(k-1)\right],
    \qquad
    \rho_- = \sum_k P(k)\left[w_-(k-1) - w_-(k+1)\right].
    \label{eq:rhonoisy}
\end{align}
For $|\nu_0| < \tfrac{1}{2}$, the weight $w_+(k)$ of Eq.~\eqref{eq:wpm} tends, as $\sigma_n \to 0$, to unity for $k \geq a$ and to zero for $k \leq a-1$, since $k + \nu_0 - \ac$ is then positive or negative respectively. The bracket in the expression for $\rho_+$ in Eq.~\eqref{eq:rhonoisy} accordingly equals unity for $k = a-1$ and $k = a$, and is zero otherwise, such that $\rho_+ \to P(a-1) + P(a)$. An identical argument gives $\rho_- \to P(1-a) + P(-a)$, recovering the boundary probabilities of Eq.~\eqref{eq:rho}. 
In the presence of noise, each boundary probability must thus be replaced by a weighted sum over the imbalances lying near the corresponding threshold. The derivation of Eq.~\eqref{eq:Ieeclosed} in Proposition~\ref{prop:Iee} uses only the derivatives with respect to $\lD$, such that Eq.~\eqref{eq:Ieeclosed} continues to give the information about the excess for a known loading once $\rho_\pm$ are taken from Eq.~\eqref{eq:rhonoisy}. Likewise, the effective information of Eq.~\eqref{eq:crlbnuisance} follows from Eq.~\eqref{eq:FIgeneral} using, in addition, the derivatives at fixed excess
\begin{align}
    \frac{\partial p_\pm}{\partial\lS} = \frac{1}{2}\sum_k P(k)\left[(1+e)\,w_\pm(k+1) + (1-e)\,w_\pm(k-1) - 2w_\pm(k)\right].
    \label{eq:dpdSnoisy}
\end{align}
For symmetric noise, $\nu_0 = 0$, the interchange symmetry underlying Remark~\ref{rem:symmetry} is preserved, since $w_+(k) = w_-(-k)$, such that $I_{Se} = 0$ at zero excess and $\bar I_{ee} = I_{ee}$. Setting $\rho_+ = \rho_-$ and $p_+ = p_- = (1-p_0)/2$ in Eq.~\eqref{eq:Ieeclosed} then gives the efficiency at zero excess
\begin{align}
    \tilde\eta(\lS, 0) = \frac{\lS\rho_+^2}{1 - p_0},
    \label{eq:effnoisy}
\end{align}
which generalises Eq.~\eqref{eq:effclosed} to a noisy readout.

An empty well necessarily has $D_i = 0$, and but yields $Y_i = \pm1$ with probability $w_\pm(0)$, whereby the outcomes $(X_i, Y_i) = (0,\pm1)$, which have zero probability in Eq.~\eqref{eq:joint}, now occur with probabilities $e^{-\lS}w_\pm(0)$. Assigning every well for which $X_i = 0$ to the empty class, irrespective of its chiral readout, removes these outcomes, and we refer to this procedure as gating the chiral readout by the achiral readout. The gated joint readout possesses the four outcomes of Eq.~\eqref{eq:joint}, with probabilities
\begin{align}
    p_{00} = e^{-\lS},
    \qquad
    p_{1\pm} = p_\pm - e^{-\lS}w_\pm(0),
    \qquad
    p_{10} = 1 - p_{00} - p_{1+} - p_{1-}.
    \label{eq:pgated}
\end{align}

\subsection{Heavy loading}
\label{sec:noiseheavy}

Under heavy loading the imbalance follows the normal law of Eq.~\eqref{eq:normalD}, such that for symmetric noise the measured imbalance, as a sum of two independent normal random variables, obeys
\begin{align}
    D_i + \nu_i \sim \mathcal{N}\!\left(\lD,\, \lS + \sigma_n^2\right).
    \label{eq:normalDnoisy}
\end{align}
The noise thus adds to the variance of the imbalance, and the outcome probabilities are given by Eq.~\eqref{eq:pthresh} once $\sqrt{\lS}$ is replaced by $\sqrt{\lS + \sigma_n^2}$ in Eq.~\eqref{eq:tpm}.

\begin{proposition}[Efficiency with additive noise]
\label{prop:noiseheavy}
At zero excess, the efficiency of the thresholded normal model with symmetric noise is
\begin{align}
    \tilde\eta(\lS, 0) = \frac{\lS}{\lS + \sigma_n^2}\,\eta(\tilde t),
    \qquad
    \tilde t = \frac{\ac}{\sqrt{\lS + \sigma_n^2}},
    \label{eq:etanoisy}
\end{align}
where $\eta(t)$ is defined in Eq.~\eqref{eq:etat}.
\end{proposition}

\begin{proof}
At $\lD = 0$ the boundaries of the balanced class, $\tilde t_\pm = (\pm\ac - \lD)/\sqrt{\lS + \sigma_n^2}$, lie at $\pm\tilde t$. Moreover, the derivatives of Eq.~\eqref{eq:dbD} become $\partial p_\pm/\partial\lD = \pm\phi(\tilde t)/\sqrt{\lS + \sigma_n^2}$ and $\partial p_0/\partial\lD = 0$. Equation~\eqref{eq:FIgeneral} then gives
\begin{align}
    I_{DD} = \frac{2\phi^2(\tilde t)}{\left(\lS + \sigma_n^2\right)\left[1 - \Phi(\tilde t)\right]},
\end{align}
and $I_{ee} = \lS^2 I_{DD}$ by Eq.~\eqref{eq:Iee}. The cross term $I_{Se}$ is zero at zero excess by the symmetry noted above Eq.~\eqref{eq:effnoisy}, so that $\bar I_{ee} = I_{ee}$, and division by $\lS$ according to Eq.~\eqref{eq:effdef} gives Eq.~\eqref{eq:etanoisy}.
\end{proof}

\begin{proposition}[Optimal threshold and loading with noise]
\label{prop:noisematched}
Let $\beta = \sigma_n/\ac$ denote the noise relative to the threshold.
\begin{enumerate}[label=(\roman*)]
    \item At a given loading, Eq.~\eqref{eq:etanoisy} is greatest for $\ac = t^\star\sqrt{\lS + \sigma_n^2}$, at which value
    \begin{align}
        \tilde\eta = \frac{\lS}{\lS + \sigma_n^2}\,\eta_{\max}.
        \label{eq:etafixedload}
    \end{align}
    \item At a given threshold, the maximum of Eq.~\eqref{eq:etanoisy} over the loading, $\tilde\eta_{\max}$, depends on the noise only through $\beta$. This maximum satisfies $\tilde\eta_{\max} < \eta_{\max}$ for every $\beta > 0$, and
    \begin{align}
        \tilde\eta_{\max} = \left(1 - t^{\star2}\beta^2\right)\eta_{\max} + O(\beta^4)
        = 0.8098\left(1 - 0.3745\,\beta^2\right) + O(\beta^4).
        \label{eq:etamaxbeta}
    \end{align}
\end{enumerate}
\end{proposition}

\begin{proof}
At a given loading the prefactor of Eq.~\eqref{eq:etanoisy} is fixed and the threshold enters only through $\tilde t$, such that Proposition~\ref{prop:ceiling} gives part (i). For part (ii), eliminating the loading through $\lS + \sigma_n^2 = \ac^2/\tilde t^2$ reduces the prefactor of Eq.~\eqref{eq:etanoisy} to $1 - \beta^2\tilde t^2$, such that
\begin{align}
    \tilde\eta = \left(1 - \beta^2\tilde t^2\right)\eta(\tilde t),
    \qquad 0 < \tilde t < \beta^{-1},
    \label{eq:etabeta}
\end{align}
in which the loading enters only through $\tilde t$ and the noise only through $\beta$.  The bounds on $\tilde t$ correspond to $\lS \to \infty$ and $\lS \to 0$ respectively. For $\beta > 0$ the prefactor $1 - \beta^2\tilde t^2$ is less than unity at every admissible $\tilde t$, whilst $\eta(\tilde t) \leq \eta_{\max}$ by Proposition~\ref{prop:ceiling}, such that $\tilde\eta_{\max} < \eta_{\max}$. The derivative of $\eta$ is zero at $t^\star$, so that the maximiser of Eq.~\eqref{eq:etabeta} lies at $\tilde t = t^\star + O(\beta^2)$, and the maximum differs from the value of Eq.~\eqref{eq:etabeta} at $\tilde t = t^\star$ by a quantity of order $\beta^4$. Evaluation at $\tilde t = t^\star$ then gives Eq.~\eqref{eq:etamaxbeta}, with $t^{\star2} = 0.3745$ from Eq.~\eqref{eq:tstar}.
\end{proof}

\noindent Without noise, the efficiency depends on the threshold and the loading only through $t$, such that the two optimisations of Proposition~\ref{prop:noisematched} coincide, both setting $t = t^\star$ as in Eqs.~\eqref{eq:matched} and \eqref{eq:aopt}. The presence of readout noise however separates them, because the loading enters Eq.~\eqref{eq:etanoisy} both through $\tilde t$ and through the scaling prefactor, whereas the threshold enters only through $\tilde t$. 

Values of $\tilde\eta_{\max}$ and the corresponding matched loading are given in Table~\ref{tab:noise}, together with those obtained from the exact efficiency of Eq.~\eqref{eq:effnoisy}. The loss of efficiency is modest whilst the noise remains small compared with the threshold, amounting to approximately 1.4\% at $\beta = 0.2$, although the matched loading grows rapidly as $\beta$ approaches unity. Exact and approximate values agree closely, particularly at $a = 5$. 

\begin{table}[!htb]
    \centering
    \begin{tabular}{ccccccc}
        \toprule
         & \multicolumn{2}{c}{normal approximation} & \multicolumn{2}{c}{exact, $a = 2$} & \multicolumn{2}{c}{exact, $a = 5$} \\
        \cmidrule(lr){2-3}\cmidrule(lr){4-5}\cmidrule(lr){6-7}
        $\beta$ & $\tilde\eta_{\max}$ & $\tilde\lambda_S^{\mathrm{m}}/\ac^2$ & $\tilde\eta_{\max}$ & $\tilde\lambda_S^{\mathrm{m}}/\ac^2$ & $\tilde\eta_{\max}$ & $\tilde\lambda_S^{\mathrm{m}}/\ac^2$ \\
        \midrule
        0   & 0.8098 & 2.670 & 0.8145 & 2.552 & 0.8103 & 2.658 \\
        0.1 & 0.8068 & 2.746 & 0.8144 & 2.555 & 0.8063 & 2.760 \\
        0.2 & 0.7984 & 2.986 & 0.8018 & 2.878 & 0.7977 & 3.009 \\
        0.5 & 0.7564 & 5.093 & 0.7524 & 5.444 & 0.7560 & 5.131 \\
        1   & 0.6990 & 17.72 & 0.6978 & 18.49 & 0.6989 & 17.80 \\
        \bottomrule
    \end{tabular}
    \caption{Maximum information efficiency at zero excess, $\tilde\eta_{\max}$, and the corresponding matched loading $\tilde\lambda_S^{\mathrm{m}}$, in units of $\ac^2$, for symmetric additive readout noise of standard deviation $\sigma_n$, against $\beta = \sigma_n/\ac$. Values are given in the normal approximation, from Eq.~\eqref{eq:etabeta}, and from the exact efficiency of Eq.~\eqref{eq:effnoisy} at $a = 2$ and 5.}
    \label{tab:noise}
\end{table}

\subsection{Per well optimum}
\label{sec:noiseperwell}

In the binary readout regime of Section~\ref{sec:binary}, Eq.~\eqref{eq:normalDnoisy} gives $p_+ = \Phi(\tilde\varepsilon)$, where
\begin{align}
    \tilde\varepsilon = \frac{\lD}{\sqrt{\lS + \sigma_n^2}} = \frac{e\lS}{\sqrt{\lS + \sigma_n^2}}
    \label{eq:epsnoisy}
\end{align}
measures the mean imbalance in units of the standard deviation of the measured imbalance. Equation~\eqref{eq:FIbinary}, together with $\partial\tilde\varepsilon/\partial e = \tilde\varepsilon/e$ at fixed loading, gives the per well information for a known loading as
\begin{align}
    I_{ee} = \gamma(\tilde\varepsilon)\left(\frac{\tilde\varepsilon}{e}\right)^{2} = \frac{h(\tilde\varepsilon)}{e^2},
    \label{eq:Ieenoisy}
\end{align}
where $\gamma$ and $h$ are defined in Eqs.~\eqref{eq:Ieeg} and \eqref{eq:hdef}.

\begin{proposition}[Per well optimum with noise]
\label{prop:noiseperwell}
In the normal regime with $\lS$ known, additive noise leaves the maximum per well information unchanged at $I^{\max}_{ee} = h(\varepsilon^\star)/e^2$, and with it the relative precision of Eq.~\eqref{eq:design}. The loading at which the maximum is attained, however, is shifted to
\begin{align}
    \lS^{\mathrm{w}}(\sigma_n) = \frac{\varepsilon^{\star2}}{2e^2}\left[1 + \sqrt{1 + \frac{4e^2\sigma_n^2}{\varepsilon^{\star2}}}\,\right]
    = \frac{\varepsilon^{\star2}}{e^2} + \sigma_n^2 + O\!\left(\frac{e^2\sigma_n^4}{\varepsilon^{\star2}}\right).
    \label{eq:lwnoisy}
\end{align}
\end{proposition}

\begin{proof}
Equation~\eqref{eq:Ieenoisy} has the form of Eq.~\eqref{eq:hdef}, albeit with $\tilde\varepsilon$ in place of $\varepsilon$. By Eq.~\eqref{eq:epsnoisy}, $\tilde\varepsilon$ increases monotonically and without bound with the loading, so that every value of $\tilde\varepsilon$ is attained at exactly one loading, and the maximum over the loading is $h(\varepsilon^\star)/e^2$, attained at $\tilde\varepsilon = \varepsilon^\star$. Squaring this condition gives $e^2\lS^2 - \varepsilon^{\star2}\lS - \varepsilon^{\star2}\sigma_n^2 = 0$, whose positive root is Eq.~\eqref{eq:lwnoisy}. The expansion follows for $e\sigma_n \ll \varepsilon^\star$.
\end{proof}

\noindent Noise can therefore be compensated for by using a larger loading, of approximately $\sigma_n^2$ additional molecules per well, which is small compared with $\lS^{\mathrm{w}}$ provided $e\sigma_n \ll \varepsilon^\star$. At $e = 0.05$, for instance, noise of $\sigma_n = 10$ raises the optimal loading from 992.3 to 1083.8. A largest usable loading $\lS^{\max}$, as in Remark~\ref{rem:loadlimited}, correspondingly confines the optimum to
\begin{align}
    e \;\geq\; e_{\min} = \frac{\varepsilon^\star\sqrt{\lS^{\max} + \sigma_n^2}}{\lS^{\max}},
    \label{eq:eminnoisy}
\end{align}
which reduces to Eq.~\eqref{eq:emin} as $\sigma_n \to 0$.

\subsection{Misclassification in the dilute regime}
\label{sec:noisedilute}

In the dilute regime most wells are empty, and each empty well returns a signed outcome with probability $w_+(0) + w_-(0)$ by Eq.~\eqref{eq:wpm}. A signed outcome from an occupied well, by comparison, occurs with a probability of order $\lS$, such that misclassified empty wells can dominate the signed classes even when the noise is weak. At $a = 1$ and $\nu_0 = 0$, for instance, the probability of misclassifying an empty well, $2\Phi\left(-1/(2\sigma_n)\right)$, becomes comparable with $\lS = 0.1$ at $\sigma_n \approx 0.3$.

Empty wells are identified without error by the achiral readout, and the chiral readout of an empty well contains no information about the excess. Discarding the chiral readout of every well for which $X_i = 0$ therefore allows misclassified empty wells to be removed at no cost in information. For the chiral readout estimator of Eq.~\eqref{eq:ehatY} at $a = 1$, this gating amounts to replacing $N_\pm$ by the counts $N_{1\pm}$ of signed outcomes from occupied wells, giving
\begin{align}
    \hat e_Y^{\,\mathrm{g}} = \frac{N_{1+} - N_{1-}}{N_{1+} + N_{1-}},
    \label{eq:ehatgated}
\end{align}
which reduces to Eq.~\eqref{eq:ehatY} without noise, whereas the joint readout estimator of Eq.~\eqref{eq:ehatXY} uses only $N_{1\pm}$ and $N_{10}$, and so is gated by construction. The asymptotic bias of each estimator follows as in Section~\ref{sec:bias}, on replacing every sample frequency by the corresponding probability of Eq.~\eqref{eq:pnoisy} or Eq.~\eqref{eq:pgated}.
\begin{figure}[t!]
    \centering
    \includegraphics[width=\linewidth]{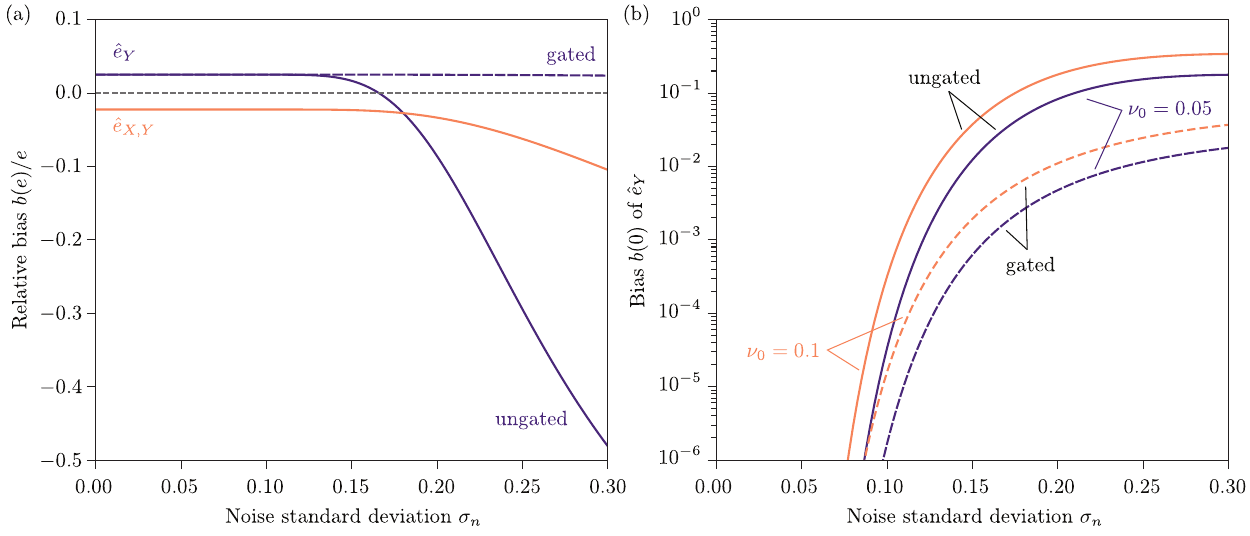}
    \caption{Effect of additive readout noise on the closed-form estimators of the dilute limit at $a = 1$ and $\lS = 0.1$. All results are almost sure limits, obtained by replacing observed frequencies with the exact probabilities of Eqs.~\eqref{eq:pnoisy} and \eqref{eq:pgated}. (a) Relative bias at $e = 0.05$ for symmetric noise, $\nu_0 = 0$, of the chiral readout estimator of Eq.~\eqref{eq:ehatY} without (solid purple) and with (dashed purple) gating by the achiral readout, and of the joint readout estimator of Eq.~\eqref{eq:ehatXY} (orange). (b) Bias of the chiral readout estimator at zero excess for baseline offsets $\nu_0 = 0.05$ and $0.10$, without (solid) and with (dashed) gating. The noise standard deviation $\sigma_n$ and the offset $\nu_0$ are expressed in units of the CD signal of a single molecule, $\kappa\Delta\sigma$.}
    \label{fig:figS7-noise}
\end{figure}

The relative bias of $\hat e_Y$, $\hat e_Y^{\,\mathrm{g}}$ and $\hat e_{X,Y}$ at $\lS = 0.1$ and $e = 0.05$ is plotted in Figure~\ref{fig:figS7-noise}(a) for symmetric noise. Misclassified empty wells are counted equally in $N_+$ and $N_-$, such that $\hat e_Y$ is biased towards zero, whereas the bias of $\hat e_Y^{\,\mathrm{g}}$ remains at the noiseless value of Eq.~\eqref{eq:biasY} over the plotted range, and $\hat e_{X,Y}$ is affected only through the rarer misclassification of occupied wells. In the presence of a baseline offset, misclassification of empty wells is more likely in one direction than the other, such that $\hat e_Y$ is biased even at zero excess, as shown in Figure~\ref{fig:figS7-noise}(b), whilst the bias after gating is smaller by approximately an order of magnitude or more. Gating the chiral readout by the achiral readout is accordingly advisable in the dilute regime, whereas at heavy loading empty wells are rare and gating is of little benefit.

\printbibliography